\documentclass[11pt,reqno]{amsart}
\usepackage[a4paper,textwidth=154mm,textheight=228mm,centering,headheight=14pt,headsep=15pt]{geometry}
\usepackage{amsmath,amssymb,mathtools,booktabs,array,microtype,xurl}
\usepackage[colorlinks=true,linkcolor=black,citecolor=black,urlcolor=black,bookmarksnumbered=true]{hyperref}
\newtheorem{theorem}{Theorem}[section]
\newtheorem{lemma}[theorem]{Lemma}
\newtheorem{proposition}[theorem]{Proposition}
\newtheorem{corollary}[theorem]{Corollary}
\theoremstyle{definition}

\newtheorem{assumption}[theorem]{Assumption}
\theoremstyle{remark}\newtheorem{remark}[theorem]{Remark}
\numberwithin{equation}{section}
\newcommand{\R}{\mathbb R}\newcommand{\C}{\mathbb C}
\newcommand{\e}{\mathrm e}\newcommand{\ii}{\mathrm i}\newcommand{\dd}{\mathrm d}
\newcommand{\norm}[1]{\left\lVert#1\right\rVert}
\newcommand{\src}[2]{\hyperref[lean:#1:#2]{\textup{[L\ref*{lean:#1:#2}]}}}
\newcounter{leanentry}
\newcommand{\leanentry}[2]{\refstepcounter{leanentry}\label{lean:#1:#2}\noindent\makebox[2.65em][l]{\textup{L\theleanentry}}\nolinkurl{#1}\enspace$\cdot$\enspace\nolinkurl{#2}\par}
\renewcommand{\Re}{\operatorname{Re}}\renewcommand{\Im}{\operatorname{Im}}
\hypersetup{pdftitle={Threshold amplitudes and twilight times for half-line tunnelling},pdfauthor={Tinglong Feng}}
\allowdisplaybreaks[2]
\title[Threshold amplitudes and twilight times]{Threshold amplitudes and twilight times\\ for half-line tunnelling}
\author{Tinglong Feng}
\makeatletter
\g@addto@macro\@setauthors{%
  \begingroup\trivlist\centering\footnotesize\@topsep6\p@\relax\item\relax
  Institute of Science and Technology Austria (ISTA), Am Campus 1, 3400 Klosterneuburg, Austria\\
  \textit{Email address}: \texttt{tinglong.feng@ista.ac.at}%
  \endtrivlist\endgroup}
\makeatother
\date{}
\begin{document}
\begin{abstract}
We study the late time at which the envelope of a resonance equals that of the leading continuum-threshold term. For a regular square-root threshold, under a one-time integrability condition on the tail, we characterize when the branch amplitude has a nonzero $t^{-3/2}$ coefficient. If $S\to\infty$ and $\Gamma=\exp(-2S+o(S))$, the late envelope crossing satisfies $\Gamma t_\times/S\to10$ if and only if $\log(A/d_0)=2S+o(S)$, where $A$ and $d_0$ are the pole and threshold weights. On the Dirichlet half-line we consider a barrier $q^2U$ with zero potential in the well and exterior. For nonnegative $U$ piecewise continuous on a finite partition with positive integral on every subinterval of the barrier, we derive the width law from the potential. For the normalized boxed mode and capped ground state we prove that the pole and threshold terms approximate the exact evolution in the well uniformly on $8S\le\Gamma t\le12S$. This interval contains their late crossing. We specialize the result to the square barrier, and compute the envelope crossings for a rectangular barrier with an exterior offset and for a displaced P\"oschl--Teller barrier. In the last model the survival amplitude uses the full energy spectrum, while the spatial threshold limit uses a local energy window on the classically allowed left well. Finally we treat the mean number in the well for fixed occupations $w_n\ge0$ of the box modes with $w_1>0$ and $\sum_nn^6w_n<\infty$, which include filled orbitals and Fermi--Dirac occupations. The pole and threshold terms of the individual modes approximate it with a relative error that tends to zero uniformly on the same interval, and in lifetime units $\Gamma t$ its late crossing differs from that of the boxed mode by $-\log(W/w_1)+o(1)$, where $W=\sum_nw_n/n^2$. The companion Lean~4 project formalizes these results.
\end{abstract}
\maketitle
\tableofcontents

\section*{Introduction}
A simple resonance of energy $z_*=E_R-\ii\Gamma/2$ contributes an amplitude proportional to $\e^{-\ii z_*t}$. A continuous spectrum extending down to a regular half-line threshold contributes a power law at late times. The term \emph{twilight time} in \cite{FMT} refers to the late time at which the two envelopes are equal. Determining this time requires both the width of the resonance and the size of the threshold contribution for the preparation and observable being measured.

We use units $\hbar=2m=1$ except when restoring physical units in the square-barrier formula. The squared norm of the wave function in the well is the well probability. Its square root is the amplitude norm used to define the envelopes. A second observable, the scalar survival amplitude, pairs the evolved state against the entire initial state. We distinguish the limit $t\to\infty$ at a fixed barrier from the limit $S\to\infty$ along a family of barriers. Near a moving crossing, an estimate uniform in the barrier and in time is needed to approximate the actual wave function.

\subsection*{Main results}
\begin{enumerate}
\item \emph{Threshold criterion} (Theorem~\ref{thm:ray}). Under the one-time tail integrability hypothesis, if the branch density near a regular threshold is $\sqrt y\,b(y)$ with $b$ continuous, the branch amplitude is $C t^{-3/2}+o(t^{-3/2})$ with $C=(\sqrt\pi/2)b(0)$. For rank-one densities, $C\ne0$ if and only if both the source overlap and the observed mode are nonzero at the threshold. Lemma~\ref{lem:strip} gives the rotated coefficient for an integrable Fourier density admitting the specified strip deformation.
\item \emph{Action criterion} (Theorem~\ref{thm:action}). If $\log(1/\Gamma)/S\to2$, then the late envelope crossing satisfies $X/S\to10$ in lifetime units $X=\Gamma t$ if and only if $\log(A/d_0)/S\to2$, where $A$ and $d_0$ are the pole and threshold amplitudes.
\item \emph{General barrier profile} (Theorem~\ref{thm:profile}). For the barrier $q^2U$ on the half-line we construct the first outgoing pole $P_q$, prove $K_q^2\Gamma_q\to4p_1^3/a$ with an explicit transfer entry $K_q$ satisfying $\log K_q/S_q\to1$, and obtain $X_q/S_q\to10$ for source overlaps obeying the stated noncancellation and ratio conditions.
\item \emph{Exact unitary window} (Theorem~\ref{thm:unitary-window}). For the boxed sine mode and the released capped ground state, the pole term plus the first threshold term approximates the exact evolution in the well, with relative error tending to zero uniformly for $8S_q\le\Gamma_qt\le12S_q$. The window contains the crossing.
\item \emph{Applications} (Sections~\ref{sec:square}--\ref{sec:poschl}). The three models of \cite[Appendices~A--C]{FMT}: the square barrier, a rectangular barrier with an exterior energy offset, and a P\"oschl--Teller barrier displaced to $\log(cq)$. Section~\ref{sec:fermi} treats the mean number in the well for a fixed degenerate or thermal Fermi gas. The weighted unitary error is uniform on the twilight window and the limiting shift of the late crossing is $-\log(W/w_1)$.
\end{enumerate}

Section~\ref{sec:setting} fixes notation. Sections~\ref{sec:threshold} and~\ref{sec:balance} prove the two criteria for abstract inputs. The remaining sections compute these inputs from the potentials. Every step in the text is either proved there or taken from the cited literature. The references \textup{[L$n$]} are verification notes only. They identify declarations of the companion Lean~4 development \cite{Lean} that check the statement or estimate in question. Where the formal proof takes a different route, the text says so; this happens for the construction of the unitary group, the spectral representation of the evolution and the capped resolvent of Application~B.

\section{Setting and notation}\label{sec:setting}
\subsection{Half-line Schr\"odinger operators}
Let $\mathcal C$ be the set of restrictions to $[0,\infty)$ of functions $g\in C_c^\infty(\R)$ with $g(0)=0$; the values $g'(0)$ are arbitrary. Let $H_0$ be the closure in $L^2(0,\infty)$ of $-\dd^2/\dd x^2$ on $\mathcal C$. Integration by parts shows that this operator is symmetric and nonnegative on $\mathcal C$. Its closure is self-adjoint: for $g\in\mathcal C$ the explicit Green solution of $-u''+u=g$ with $u(0)=0$ is smooth and square integrable with its derivatives, and cut-off approximation places it in $D(H_0)$, so the range of $H_0+1$ contains the dense set $\mathcal C$. The range is closed because $\norm{(H_0+1)u}\ge\norm u$, so it is all of $L^2(0,\infty)$, and $H_0$ is self-adjoint \cite[Lemma~2.3]{Teschl}. By Lemma~\ref{lem:domain} below, $D(H_0)=\{u\in H^2(0,\infty):u(0)=0\}$ and $H_0u=-u''$, so $H_0$ is the Dirichlet Laplacian of \cite[Section~9.1]{Teschl}. For a real $V\in L^\infty(0,\infty)$ let $M_V$ be multiplication by $V$ and define $H_V=H_0+M_V$ on $D(H_0)$. Since $M_V$ is bounded and symmetric, $H_V$ is self-adjoint by the Kato--Rellich theorem \cite[Theorem~V.4.3]{Kato}, and $H_V$ is the closure of its restriction to $\mathcal C$ because the graph norms of $H_0$ and $H_V$ are equivalent. If $V\ge0$ almost everywhere, integration by parts gives $\langle u,H_Vu\rangle=\int_0^\infty(|u'|^2+V|u|^2)\,\dd x\ge0$ for $u\in\mathcal C$. Graph closure extends the inequality to $D(H_V)$, so $\sigma(H_V)\subset[0,\infty)$ by Lemma~\ref{lem:spectral-bottom}. These statements are formalized (\src{PaperGreen}{hamiltonian_eq_closure}, \src{PaperGreen}{hamiltonian_selfAdjoint}, \src{PaperGreen}{hamiltonian_nonnegative}, \src{SobolevDomain}{hamiltonian_domain_eq}).

Let $\e^{-\ii tH_V}$ be the unitary group given by the functional calculus \cite[Section~VIII.3]{RS1}. By Stone's theorem \cite[Theorem~VIII.7]{RS1} it is strongly continuous,
\[
 \frac{\dd}{\dd t}\,\e^{-\ii t H_V}u=\e^{-\ii t H_V}(-\ii H_Vu),\qquad u\in D(H_V),
\]
and every vector whose orbit is differentiable at $t=0$ lies in $D(H_V)$. Two strongly continuous unitary groups with the same generator coincide: for $u\in D(H_V)$ the orbit $U_1(-t)U_2(t)u$ has derivative zero, and $D(H_V)$ is dense. The formal development constructs the group without the spectral theorem, as the strong limit of the bounded Yosida evolutions, and proves the group law, unitarity and the generator property directly (\src{MovingUnitaryGroup}{integerYosidaFlow_tendsto}, \src{PaperUnitaryGroup}{unitary_time_add}, \src{PaperUnitaryGroup}{unitary_time}, \src{PaperUnitaryGroup}{unitary_generator_graph}, \src{PaperDirichletFamily}{hamiltonian_eq}). By uniqueness of the generated group, it is the group $\e^{-\ii tH_V}$ above.

\subsection{Green kernel and spectral density}
Suppose in addition that $V=0$ almost everywhere on $(R,\infty)$ for some $R>0$. Choose a representative vanishing there, extend it by zero to the negative half-line and put $Q(x)=\int_0^x V(t)\,\dd t$. The columns $s_z,c_z$ have initial data $(0,1),(1,0)$ for $(u,u')$. To construct them for a measurable potential, put $r=u'-Qu$. The continuous first-order system
\[
 u'=Qu+r,\qquad r'=-(Q^2+z)u-Qr
\]
has a unique solution for each pair of initial data. Indeed, write it as $Y'=A_z(x)Y$ with $Y=(u,r)$ and a continuous coefficient matrix $A_z$, and let $K$ bound $\norm{A_z(x)}$ for $|x|\le X$ and $|z|\le Z$. The Picard iterates for $Y(x)=Y(0)+\int_0^xA_zY$ differ successively by at most $|Y(0)|(K|x|)^n/n!$, so they converge uniformly for $|x|\le X$ and $|z|\le Z$; Gronwall's inequality gives uniqueness. Each iterate is entire in $z$, so the limit is entire in $z$ at each $x$ \cite[Section~VII.2]{Conway}. Thus $u$ and $u'=Qu+r$ are entire in $z$, $u'$ is absolutely continuous, and $u''=(V-z)u$ almost everywhere. Conversely, every $C^1$ function $u$ with absolutely continuous derivative and $u''=(V-z)u$ almost everywhere gives a solution $(u,u'-Qu)$ of the system. The determinant of two columns in $(u,r)$ coordinates equals that in $(u,u')$ coordinates and is constant since the system has trace zero. See \src{PaperMeasurablePrimitive}{ae_hasDerivAt_primitive}, \src{PaperMeasurableTransfer}{State.schrodinger_ae}, \src{PaperAnalyticTransfer}{column_entire} and \src{PaperMeasurableTransfer}{column_det}. With $z=p^2$ define
\[
 F(p)=s_z'(R)-\ii p s_z(R),\qquad H(p)=\ii p c_z(R)-c_z'(R),
 \qquad f(p,x)=F(p)c_z(x)+H(p)s_z(x).
\]
The identity $c_zs_z'-c_z's_z=1$ gives $f(p,R)=1$, $f'(p,R)=\ii p$, hence $f(p,x)=\exp(\ii p(x-R))$ for $x\ge R$. In this exit normalization $F(p)=f(p,0)$ and
\begin{equation}\label{eq:wronskian}
 f(p,x)s_{p^2}'(x)-f'(p,x)s_{p^2}(x)=F(p).
\end{equation}
Here \eqref{eq:wronskian} holds because the Wronskian is constant and equals $f(p,0)s_{p^2}'(0)=F(p)$ at $x=0$. The exit data, exterior wave and Wronskian are verified in \src{PaperMeasurableGreen}{jost_data}, \src{PaperMeasurableGreen}{jost_exterior} and \src{PaperMeasurableGreen}{jost_wronskian}.
The outgoing kernel, away from zeros of $F$, is
\begin{equation}\label{eq:green}
 G(p;x,y)=\frac{s_{p^2}(\min(x,y))f(p,\max(x,y))}{F(p)}.
\end{equation}
At each fixed $x,y$ this quotient is meromorphic in $p$, since $s_{p^2}$, $f(p,\cdot)$ and $F$ are entire in $p$ (\src{PaperAnalyticTransfer}{ordered_kernel_meromorphic}); a zero of $F$ may be removable at an individual pair $x,y$. A zero $P$ of $F$ with $\Re P>0>\Im P$ is an \emph{outgoing pole}, and $\Gamma=-2\Im(P^2)>0$ is its \emph{width}.

\begin{lemma}[Green kernel of the resolvent]\label{lem:resolvent}
Let $\Im p>0$.
\begin{enumerate}
\item[(i)] If $p^2\notin\R$, or if $V\ge0$ almost everywhere, then $F(p)\ne0$.
\item[(ii)] If $F(p)\ne0$, then $|G(p;x,y)|\le C_p\,\e^{-\Im p\,|x-y|}$ for $x,y\ge0$, the point $p^2$ belongs to the resolvent set of $H_V$, and for every $g\in L^2(0,\infty)$
\[
 \big((H_V-p^2)^{-1}g\big)(x)=\int_0^\infty G(p;x,y)\,g(y)\,\dd y\qquad\text{for almost every }x>0 .
\]
\end{enumerate}
\end{lemma}
\begin{proof}
For $x\ge R$ every solution is a combination of $\e^{\pm\ii p(x-R)}$, and $f(p,x)=\e^{\ii p(x-R)}$. Hence, with a constant $C$ depending on $p$, $|s_{p^2}(x)|\le C\e^{x\Im p}$ and $|f(p,x)|\le C\e^{-x\Im p}$ for all $x\ge0$.

(i) Suppose $F(p)=0$. Then $f(p,\cdot)$ vanishes at $0$, so $s_{p^2}$ is a nonzero multiple of it. Thus $s_{p^2}$ decays exponentially together with its derivative, $s_{p^2}''=(V-p^2)s_{p^2}\in L^2$, and $s_{p^2}(0)=0$. Hence $s_{p^2}\in D(H_V)$ and $H_Vs_{p^2}=p^2s_{p^2}$. A self-adjoint operator has only real eigenvalues, so $p^2\in\R$. If $V\ge0$, then $\sigma(H_V)\subset[0,\infty)$ gives $p^2\ge0$, which is impossible for $\Im p>0$ (\src{PaperPhysicalResolvent}{jost_upper_ne_zero}).

(ii) The two bounds above give $|G(p;x,y)|\le C^2|F(p)|^{-1}\e^{-\Im p\,(\max(x,y)-\min(x,y))}$ (\src{PaperMeasurableKernelBound}{kernel_exponential_bound}). Since $\int_0^\infty\e^{-\Im p|x-y|}\,\dd y\le2/\Im p$ for every $x$, Schur's test shows that the integral operator $\mathcal G_p$ with kernel $G(p;\cdot,\cdot)$ is bounded on $L^2(0,\infty)$. Let $g$ be continuous with compact support in $[0,\infty)$, and put $u=\mathcal G_pg$, that is,
\[
 u(x)=\frac{1}{F(p)}\left[f(p,x)\int_0^x s_{p^2}g\,\dd y
                  +s_{p^2}(x)\int_x^\infty f(p,y)g(y)\,\dd y\right].
\]
The two variable-endpoint terms cancel in $u'$, so $u'$ is given by the same formula with $f,s_{p^2}$ replaced by their derivatives. It is absolutely continuous, and by \eqref{eq:wronskian} $u''=(V-p^2)u-g$ almost everywhere. Moreover $u(0)=0$, and beyond the supports of $g$ and $V$ the function $u$ is a multiple of $f(p,\cdot)$, so $u$ and $u'$ decay exponentially. For $\phi\in\mathcal C$ two integrations by parts, without boundary terms, give $\langle(H_V-\bar p^{\,2})\phi,u\rangle=\langle\phi,g\rangle$. Since $\mathcal C$ is a core, this identity holds for all $\phi\in D(H_V)$. Hence $u\in D(H_V^*)=D(H_V)$ and $(H_V-p^2)u=g$. By density of such $g$, boundedness of $\mathcal G_p$ and closedness of $H_V$, the operator $\mathcal G_p$ maps $L^2$ into $D(H_V)$ with $(H_V-p^2)\mathcal G_p=I$. Finally, $p^2$ is not an eigenvalue: an eigenvector is a multiple of $s_{p^2}$, square integrability forces it to be a multiple of $f(p,\cdot)$, and then $F(p)=0$. Thus $H_V-p^2$ is a bijection of $D(H_V)$ onto $L^2$ with inverse $\mathcal G_p$.

The formal statements are \src{PaperMeasurableResolvent}{measurable_kernel_graph}, \src{PaperPhysicalResolvent}{jost_nonreal_ne_zero}, \src{PaperPhysicalResolvent}{measurable_resolvent_kernel}, \src{PaperSignedResolvent}{signed_negative_resolvent_kernel}, \src{PaperSignedResolvent}{physical_inverse_iff} and \src{PaperNegativeResolvent}{negative_resolvent_kernel}; the last three also treat purely imaginary $p$, where a potential of either sign may have eigenvalues. The identity for every $g\in L^2(0,\infty)$ and every $p$ with $\Im p>0$ and $F(p)\ne0$, including $p=\ii\tau$, is \src{PaperResolventL2}{measurable_resolvent_kernel_L2}. Its proof is the density argument: by the kernel bound each row $G(p;x,\cdot)$ is square integrable, so the kernel integrals of continuous compactly supported $g_n\to g$ converge at every $x$, while $(H_V-p^2)^{-1}g_n\to(H_V-p^2)^{-1}g$ in $L^2$ and hence almost everywhere along a subsequence (\src{PaperKernelDensity}{kernel_rep_of_dense}).
\end{proof}

\begin{lemma}[Jump of the Green kernel]\label{lem:jump}
For $p>0$, $F(p)F(-p)\ne0$ and for all $x,y\ge0$
\[
 \frac{G(p;x,y)-G(-p;x,y)}{2\pi\ii}=\frac{p}{\pi}\,\frac{s_{p^2}(x)s_{p^2}(y)}{F(p)F(-p)} .
\]
\end{lemma}
\begin{proof}
The real Cauchy data and real potential imply $F(-p)=\overline{F(p)}$. Expanding the transfer entries and using $c_z(R)s_z'(R)-c_z'(R)s_z(R)=1$ gives
\[
 H(p)F(-p)-H(-p)F(p)=2\ii p .
\]
Thus $F(\pm p)$ cannot vanish for real $p\ne0$ (\src{PaperKernelBoundary}{jost_real_ne_zero}). Inserting $f/F=c_z+(H/F)s_z$ in \eqref{eq:green} and subtracting proves the formula in either spatial order. The construction from the potential, including the nonvanishing denominator, is \src{PaperMeasurableTransfer}{measurable_jump} and \src{PaperGreenAlgebra}{pair_nonzero}; \src{PaperGreen}{finite_profile_jump} gives its piecewise-continuous specialization.
\end{proof}
\emph{Boundary values.} For $E\in\R$ and $\eta>0$ let $p_\pm(E,\eta)$ be the roots with positive imaginary part of $p^2=E\pm\ii\eta$; these are the physical momenta of the resolvent at $E\pm\ii\eta$. As $\eta\downarrow0$ they converge, uniformly for $E$ in compact sets, to $\pm\sqrt E$ if $E>0$, to $0$ if $E=0$, and both to $\ii\sqrt{|E|}$ if $E<0$. If $V\ge0$, then $F$ has no zero in the closed upper half-plane except possibly at $p=0$: there is none with $\Im p>0$ by Lemma~\ref{lem:resolvent}(i), and none on the real axis away from zero by Lemma~\ref{lem:jump}. If moreover $F(0)\ne0$, then $G(p;x,y)$ is jointly continuous in $(p,x,y)$ on $\{\Im p\ge0\}\times[0,\infty)^2$. The kernels at $E\pm\ii\eta$ then converge to $G(\pm\sqrt E;x,y)$ for $E>0$, and their difference tends to zero for $E\le0$. The pointwise boundary limit is \src{PaperKernelBoundary}{physical_boundary_jump}, and its integral over compact positive-energy intervals against continuous compactly supported tests is \src{PaperLocalStone}{compact_energy_stone}. The next lemma turns such boundary values into the time evolution.

\begin{lemma}[Spectral representation from boundary values]\label{lem:stone}
Let $H$ be a self-adjoint operator on a complex Hilbert space, let $U(t)=\e^{-\ii tH}$ be the unitary group generated by $H$, and let $\phi,\psi$ be two vectors. For $E\in\R$ and $\eta>0$ put
\[
 J_\eta(E)=\big\langle\phi,\big[(H-E-\ii\eta)^{-1}-(H-E+\ii\eta)^{-1}\big]\psi\big\rangle .
\]
Let $\eta_j\downarrow0$. If the functions $J_{\eta_j}$ are bounded on each bounded set uniformly in $j$ and converge pointwise to a function $J_0\in L^1(\R)$, then for every $t\in\R$
\[
 \langle\phi,U(t)\psi\rangle=\frac1{2\pi\ii}\int_{\R}\e^{-\ii Et}J_0(E)\,\dd E .
\]
\end{lemma}
\begin{proof}
By the spectral theorem \cite[Section~VIII.3]{RS1} there is a complex Borel measure $\mu$ on $\R$ with $|\mu|(\R)\le\norm\phi\norm\psi$ and $\langle\phi,h(H)\psi\rangle=\int h\,\dd\mu$ for every bounded Borel function $h$. With $h(\lambda)=(\lambda-E\mp\ii\eta)^{-1}$,
\[
 J_\eta(E)=\int\Big(\frac1{\lambda-E-\ii\eta}-\frac1{\lambda-E+\ii\eta}\Big)\dd\mu(\lambda)=2\pi\ii\int P_\eta(\lambda-E)\,\dd\mu(\lambda),
\]
where $P_\eta(x)=\eta/(\pi(x^2+\eta^2))$ is the Poisson kernel.
Let $\chi$ be continuous with compact support. Fubini's theorem gives $\int\chi J_\eta\,\dd E=2\pi\ii\int(P_\eta*\chi)\,\dd\mu$. Along $\eta=\eta_j$ the left side tends to $\int\chi J_0\,\dd E$ by dominated convergence on the support of $\chi$. On the right, $P_\eta*\chi\to\chi$ uniformly, since $\chi$ is uniformly continuous and $P_\eta$ is an approximate identity, and $|P_\eta*\chi|\le\max|\chi|$. Hence $\int\chi\,\dd\mu=(2\pi\ii)^{-1}\int\chi J_0\,\dd E$ for all such $\chi$. Both sides are integrals against finite complex Borel measures, so $\dd\mu=(2\pi\ii)^{-1}J_0\,\dd E$ by the uniqueness part of the Riesz representation theorem. The choice $h(\lambda)=\e^{-\ii t\lambda}$ proves the formula. The formal proof inverts instead the Fourier transform of the damped orbit $\e^{-\eta|t|}\langle\phi,\e^{-\ii tH}\psi\rangle$, which is $-\ii J_\eta$, and lets $\eta\downarrow0$ after a frequency cut-off. It is proved for every closed self-adjoint operator on a complex Hilbert space, every sequence $\eta_j\downarrow0$ and every strongly continuous unitary group whose derivative on $D(H)$ is $-\ii H$, which is $\e^{-\ii tH}$ by the uniqueness in Section~\ref{sec:setting} (\src{AbstractStone}{fourierInv_dampedMatrixElement}, \src{AbstractStone}{evolution_eq_boundary_jump}). The groups of the operators $H_V$ are instances (\src{MovingUnitaryDampedStone}{fourierInv_dampedEvolutionMatrixElement}, \src{MovingUnitaryStoneBoundary}{evolution_eq_boundary_jump}).
\end{proof}
For a preparation $\psi$ the source transform is $J(E)=\int_0^\infty s_E(y)\psi(y)\,\dd y$. For the preparations of Section~\ref{sec:profile}, Proposition~\ref{prop:green-rep} combines Lemmas~\ref{lem:resolvent}--\ref{lem:stone} into the Fourier representation of the exact evolution in the well.

\subsection{Envelopes and the twilight crossing}
For one observable let $A>0$ be the modulus or norm of the pole amplitude and $d_0>0$ that of the coefficient of $t^{-3/2}$ in the threshold amplitude. In lifetime units $X=\Gamma t$, the \emph{late envelope crossing} is the solution with $X>3$ of
\begin{equation}\label{eq:crossing}
 A\e^{-X/2}=d_0(\Gamma/X)^{3/2}.
\end{equation}
The restriction $X>3$ selects the crossing on the branch where the threshold envelope decays more slowly than the pole envelope. The oscillatory phases do not enter this definition. They are retained when reconstructing a physical wave function or a probability, as in Theorem~\ref{thm:unitary-window}.

\subsection{The operator domain and the bottom of the spectrum}\label{sec:domain}
The Sobolev space $H^2(0,\infty)$ consists of the $u\in L^2(0,\infty)$ with a representative such that $u$ and $u'$ are absolutely continuous on $[0,\infty)$ and $u',u''\in L^2(0,\infty)$ \cite[Section~2.7]{Teschl}. Such a representative is unique: two functions continuous on $[0,\infty)$ that agree almost everywhere agree on $(0,\infty)$ and, by continuity, at $0$. The boundary value $u(0)$ is its value at $0$. Equivalently, $H^2(0,\infty)$ is the set of $u\in L^2(0,\infty)$ whose weak derivatives $u'$ and $u''$, tested against $C_c^\infty(0,\infty)$, lie in $L^2(0,\infty)$ \cite[Theorem~8.2]{Brezis}. For one direction, a primitive $c+\int_0^xg$ with $g\in L^2$ has weak derivative $g$ \cite[Lemma~8.2]{Brezis}. For the other, if $u\in L^2$ has weak derivative $g\in L^2$, then $u-\int_0^xg$ has weak derivative $0$, hence is almost everywhere constant \cite[Lemma~8.1]{Brezis}. Applied to $u$ and to $u'$, this identifies the two descriptions (\src{SobolevWeak}{IsPrimitive.hasWeakDeriv}, \src{SobolevWeak}{eq_const_of_hasWeakDeriv_zero}, \src{SobolevWeak}{hasWeakDeriv_rep}, \src{SobolevWeak}{h2weak_eq}).

\begin{lemma}[The Dirichlet domain]\label{lem:domain}
For every real $V\in L^\infty(0,\infty)$, $D(H_V)=\{u\in H^2(0,\infty):u(0)=0\}$ and $H_Vu=-u''+Vu$ for $u\in D(H_V)$.
\end{lemma}
\begin{proof}
Since $D(H_V)=D(H_0)$ and $H_V=H_0+M_V$, it suffices to take $V=0$. Two facts are used. First, for $f\in\mathcal C$ one integration by parts gives
\begin{equation}\label{eq:interpolation}
 \norm{f'}^2=\langle f,-f''\rangle\le\norm f\,\norm{f''},
\end{equation}
since the boundary term vanishes at $0$ because $f(0)=0$. Second, if $g\in L^1(0,R)$ for every $R>0$ and $\Phi\in C^1(\R)$ has compact support, then Fubini's theorem on the triangle $0<t\le x$ gives
\begin{equation}\label{eq:primitive-parts}
 \int_0^\infty\Phi'(x)\int_0^xg(t)\,\dd t\,\dd x=-\int_0^\infty\Phi(t)g(t)\,\dd t
\end{equation}
\cite[Problem~2.30]{Teschl}. No condition on $\Phi(0)$ is needed, since the primitive vanishes at $0$.

\emph{Inclusion $D(H_0)\subset H^2$.} Let $u\in D(H_0)$ and choose $u_n\in\mathcal C$ with $u_n\to u$ and $-u_n''\to H_0u$ in $L^2$. By \eqref{eq:interpolation} applied to $u_n-u_m$, the sequence $(u_n')$ is Cauchy in $L^2$; let $v$ be its limit and put $w=-H_0u$. Pairing with the indicator of $(0,x]$ shows that
\[
 u_n(x)=\int_0^xu_n'\to\int_0^xv,\qquad u_n'(x)-u_n'(0)=\int_0^xu_n''\to\int_0^xw\qquad(x\ge0).
\]
Along a subsequence $u_n'\to v$ almost everywhere. At one point where this holds, the second limit shows that $u_n'(0)$ converges to some $d$, and then $v(x)=d+\int_0^xw$ for almost every $x$. Along a further subsequence $u_n\to u$ almost everywhere, so $u(x)=\int_0^xv$ almost everywhere. Thus $U(x)=\int_0^x\big(d+\int_0^tw\big)\dd t$ represents $u$, $U$ and $U'$ are absolutely continuous, $U''=w\in L^2$, $U'=v\in L^2$ and $U(0)=0$. Hence $u\in H^2(0,\infty)$, $u(0)=0$ and $H_0u=-u''$.

\emph{Inclusion $\{u\in H^2:u(0)=0\}\subset D(H_0)$.} Let $u$ be such a function, so that $u(x)=\int_0^xu'$ and $u'(x)=u'(0)+\int_0^xu''$. Let $\phi\in\mathcal C$. Apply \eqref{eq:primitive-parts} with $\Phi=\bar\phi'$ and $g=u'$, and then with $\Phi=\bar\phi$ and $g=u''$. Using also $\int_0^\infty\bar\phi'\,\dd x=-\bar\phi(0)=0$, this gives
\[
 \int_0^\infty\bar\phi''u\,\dd x=-\int_0^\infty\bar\phi'u'\,\dd x=\int_0^\infty\bar\phi\,u''\,\dd x .
\]
Hence $\langle H_0\phi,u\rangle=\langle\phi,-u''\rangle$ for $\phi\in\mathcal C$, and by graph closure for all $\phi\in D(H_0)$. Therefore $u\in D(H_0^*)$ and $H_0^*u=-u''$. Since $H_0$ is self-adjoint, $u\in D(H_0)$ and $H_0u=-u''$. This is the maximality of self-adjoint operators \cite[Corollary~2.2]{Teschl}. Verified in \src{SobolevDomain}{integral_deriv_mul_primitive}, \src{SobolevDomain}{core_interpolation}, \src{SobolevDomain}{rep_of_free_closure}, \src{SobolevDomain}{free_graph_of_rep}, \src{SobolevDomain}{H2Rep.boundary_unique}, \src{SobolevDomain}{hamiltonian_graph_iff}, \src{SobolevDomain}{hamiltonian_domain_eq} and, with weak derivatives, \src{SobolevWeak}{hamiltonian_domain_eq_weak}.
\end{proof}

\begin{lemma}[The bottom of the spectrum]\label{lem:spectral-bottom}
Let $A$ be a self-adjoint operator on a complex Hilbert space with $\Re\langle u,Au\rangle\ge e\norm u^2$ for all $u\in D(A)$. Then $\sigma(A)\subset[e,\infty)$. If moreover $A\psi=e\psi$ for some $\psi\ne0$ in $D(A)$, then $e=\min\sigma(A)$.
\end{lemma}
\begin{proof}
Let $z\in\C$ with $\Im z\ne0$ or with $z$ real and $z<e$. Then $\norm{(A-z)u}\ge\delta\norm u$ on $D(A)$, with $\delta=|\Im z|$ in the first case and $\delta=e-z$ in the second. The first bound follows from $\Im\langle u,(A-z)u\rangle=-\Im z\,\norm u^2$, the second from $\norm{(A-z)u}\norm u\ge\Re\langle u,(A-z)u\rangle\ge(e-z)\norm u^2$. The same bound holds for $\bar z$. Hence $A-z$ is injective, its range is closed because $A$ is closed, and the orthogonal complement of its range is the kernel of $A^*-\bar z=A-\bar z$, which is zero. So $A-z$ maps $D(A)$ onto the whole space with inverse bounded by $\delta^{-1}$, and $z\notin\sigma(A)$. An eigenvector shows that $A-e$ is not injective, so $e\in\sigma(A)$. This is the case of \cite[Theorems~2.19 and~2.20]{Teschl} used here. Verified in \src{OperatorSpectrum}{mem_opResolventSet_of_shiftBound}, \src{OperatorSpectrum}{opSpectrum_im}, \src{OperatorSpectrum}{opSpectrum_ge}, \src{OperatorSpectrum}{opSpectrum_min} and \src{OperatorSpectrum}{opSpectrum_isLeast}.
\end{proof}

\section{A nonzero leading term at a regular threshold}\label{sec:threshold}
Let $\mathcal H$ be a complex Banach space. The letter $g$ denotes the branch contribution, and $b$ its density after removing the square root and the time exponential. The threshold energy is initially zero. All vector-valued integrals below are Bochner integrals.
\begin{theorem}[Whole-ray threshold criterion]\label{thm:ray}
Suppose $b:[0,\infty)\to\mathcal H$ is continuous on $[0,\delta]$ for some $\delta>0$. Suppose the weighted function $\e^{-t_0y}\sqrt y\,b(y)$ is strongly measurable and integrable on $(\delta,\infty)$ for some $t_0\in\R$. Then, for $t\ge t_0$,
\[
 g(t)=\int_0^\infty \e^{-ty}\sqrt y\,b(y)\,\dd y
\]
exists and satisfies
\begin{equation}\label{eq:watson}
 t^{3/2}g(t)\longrightarrow C=\frac{\sqrt\pi}{2}\,b(0)\qquad(t\to\infty).
\end{equation}
In particular, suppose the threshold amplitude has the rank-one factorization
\[
 b(y)=\frac{\e^{-3\pi\ii/4}}{\pi}\,
       \frac{J(y)}{F_+(y)F_-(y)}\,u(y)
\]
at $y=0$, where $J,F_+,F_-$ are scalar and $u$ is $\mathcal H$-valued. A factorization on any neighbourhood of the endpoint in particular suffices. If $F_+(0)F_-(0)\ne0$, then
\begin{equation}\label{eq:nonzero}
 C\ne0\quad\Longleftrightarrow\quad J(0)\ne0\ \text{ and }\ u(0)\ne0 .
\end{equation}
\end{theorem}
\begin{proof}
\emph{Existence.} On $[0,\delta]$ the integrand is continuous, hence bounded and integrable. On $(\delta,\infty)$ and for $t\ge t_0$,
\[
 \norm{\e^{-ty}\sqrt y\,b(y)}=\e^{-(t-t_0)y}\norm{\e^{-t_0y}\sqrt y\,b(y)}\le \e^{-(t-t_0)\delta}\norm{\e^{-t_0y}\sqrt y\,b(y)},
\]
so the integrand is integrable on the whole ray for every such $t$ \src{PaperCriteria}{whole_ray_integrable}. Put $M_0=\int_\delta^\infty\e^{-t_0 y}\sqrt y\,\norm{b(y)}\,\dd y$. The same inequality gives
\[
 t^{3/2}\Big\lVert\int_\delta^\infty \e^{-ty}\sqrt y\,b(y)\,\dd y\Big\rVert\le t^{3/2}\e^{-(t-t_0)\delta}M_0\longrightarrow0 .
\]
\emph{The finite segment.} For $t>0$ the substitution $v=ty$ gives
\[
 t^{3/2}\int_0^\delta \e^{-ty}\sqrt y\,b(y)\,\dd y
   =\int_0^\infty\e^{-v}\sqrt v\,\mathbf 1_{[0,t\delta]}(v)\,b(v/t)\,\dd v .
\]
Put $M=\max_{0\le y\le\delta}\|b(y)\|$, which is finite by continuity on a compact interval. For fixed $v\ge0$ the integrand converges to $\e^{-v}\sqrt v\,b(0)$ as $t\to\infty$, since $v\le t\delta$ eventually and $b$ is continuous at $0$. Its norm is bounded by $M\e^{-v}\sqrt v$, which is integrable. Dominated convergence and $\int_0^\infty\e^{-v}\sqrt v\,\dd v=\Gamma(3/2)=\sqrt\pi/2$ prove \eqref{eq:watson}.

\emph{The criterion.} Under the factorization, $C=\frac{\sqrt\pi}{2}\frac{\e^{-3\pi\ii/4}}{\pi}\frac{J(0)}{F_+(0)F_-(0)}\,u(0)$. The scalar factor in front of $J(0)u(0)$ is nonzero, and a scalar multiple $\lambda u(0)$ vanishes if and only if $\lambda=0$ or $u(0)=0$. This proves \eqref{eq:nonzero}. The combined assertion for the original density $b$ is \src{PaperThresholdSupplement}{local_rank_one_threshold}.
\end{proof}

Here $J(0)$ is the overlap of the source with the regular zero-energy solution, $u(0)$ is the observed zero-energy mode, and $F_\pm(0)$ are Jost boundary factors. Regularity of the denominator alone does not exclude $C=0$: the preparation can cancel the overlap. For instance, let $v>0$ be continuous on $[0,1]$, put $h(x)=x(1-x)$ and $c=\int_0^1 xvh\,\dd x/\int_0^1 vh\,\dd x\in(0,1)$. Then $\psi(x)=h(x)(x-c)$ is a nontrivial Dirichlet preparation on $(0,1)$ with
\[
 \int_0^1 v\psi\,\dd x=\int_0^1 xvh\,\dd x-c\int_0^1 vh\,\dd x=0 .
\]
Verified in \src{OrthogonalPreparation}{ABCFormal.exists_boxed_zero_overlap} and \src{PaperCriteria}{overlap_barycenter_mem}.

The next lemma relates a threshold expansion to a Fourier integral over the entire continuous spectrum. It is convenient for the projected observables in the applications.
\begin{lemma}[Fourier integral on a finite-depth strip]\label{lem:strip}
Let $h>0$ and let $\rho$ be complex-valued and continuous on the closed half-strip $\Sigma=\{x+\ii y:x\ge0,\ -h\le y\le0\}$ and holomorphic in its interior. Assume $|\rho(x+\ii y)|\le M(x)$ on $\Sigma$, where $M\in L^1(0,\infty)$ and $M(x)\to0$ as $x\to\infty$. On the left edge assume $\rho(-\ii s)=\sqrt s\,F(s)$ with $F$ continuous on $[0,h]$. Then
\begin{equation}\label{eq:strip}
 t^{3/2}\int_0^\infty \e^{-\ii Et}\rho(E)\,\dd E
       \longrightarrow -\ii\frac{\sqrt\pi}{2}F(0)\qquad(t\to\infty).
\end{equation}
For the left-edge hypothesis it suffices that $\rho(-\ii s)=\sqrt{-\ii s}\,D(-\ii s)$ for $0\le s\le\varepsilon\le h$, where $\varepsilon>0$, the square root is principal, and $D(-\ii s)\to D(0)$ as $s\downarrow0$. The limit is then $\e^{-3\pi\ii/4}(\sqrt\pi/2)D(0)$.
\end{lemma}
\begin{proof}
Fix $t\ge0$ and $R>0$, and let $Q_R$ be the rectangle with vertices $0,R,R-\ii h,-\ii h$. The function $\phi(z)=\e^{-\ii zt}\rho(z)$ is continuous on $Q_R$ and holomorphic in its interior, so its integral over $\partial Q_R$ vanishes. Indeed, the integral over the boundary of each closed rectangle inside the interior vanishes by Cauchy's theorem \cite[Section~IV.5]{Conway}, and for the rectangles obtained by moving each side of $Q_R$ inwards by $\varepsilon$ these integrals converge to the integral over $\partial Q_R$ as $\varepsilon\downarrow0$, because $\phi$ is uniformly continuous on $Q_R$. Parametrizing the four sides gives
\[
 \int_0^R\e^{-\ii Et}\rho(E)\,\dd E
 =-\ii\int_0^h\e^{-st}\sqrt s F(s)\,\dd s
   +\e^{-ht}\int_0^R\e^{-\ii xt}\rho(x-\ii h)\,\dd x
   +\int_{-h}^{0}\ii\,\phi(R+\ii y)\,\dd y .
\]
On the left side $z=-\ii s$ and $\dd z=-\ii\,\dd s$; on the lower side $|\e^{-\ii(x-\ii h)t}|=\e^{-ht}$. On the right side $|\e^{-\ii(R+\ii y)t}|=\e^{yt}\le1$, so the last term has modulus at most $hM(R)\to0$ as $R\to\infty$. Since $|\rho(E)|\le M(E)$ and $|\rho(x-\ii h)|\le M(x)$ with $M$ integrable, the integrals on the two horizontal sides converge absolutely as $R\to\infty$. Hence
\[
 \int_0^\infty\e^{-\ii Et}\rho(E)\,\dd E
 =-\ii\int_0^h\e^{-st}\sqrt s F(s)\,\dd s
   +\e^{-ht}\int_0^\infty\e^{-\ii xt}\rho(x-\ii h)\,\dd x .
\]
After multiplication by $t^{3/2}$, the second term is bounded by $t^{3/2}\e^{-ht}\norm{M}_{L^1}\to0$. The finite-segment part of the proof of Theorem~\ref{thm:ray}, applied to $F$ on $[0,h]$, gives \eqref{eq:strip}. For the last assertion set $F(s)=\rho(-\ii s)/\sqrt{s}$ for $0<s\le h$. This quotient is continuous there. On $(0,\varepsilon]$ it equals $\e^{-\pi\ii/4}D(-\ii s)$, so extending it by $F(0)=\e^{-\pi\ii/4}D(0)$ gives a continuous multiplier on the entire edge. The downward orientation supplies the remaining factor $-\ii$. See \src{StripFourier}{fullFourier_strip_endpoint} and \src{PaperThresholdSupplement}{strip_local_sqrt_endpoint}.
\end{proof}
If the spectrum starts at $E_{\rm th}$, the substitution $E=E_{\rm th}+\epsilon$ multiplies the time amplitude by $\e^{-\ii E_{\rm th}t}$. Hence \eqref{eq:strip} applies after removing this phase, for any real $E_{\rm th}$ \src{PaperThresholdSupplement}{fourier_from_threshold}. The strip depth and the majorant in Lemma~\ref{lem:strip} may depend on the fixed potential.

\section{The action criterion for the late crossing}\label{sec:balance}
Put $H(x)=x-3\log x$ for $x>0$. It is the function obtained by taking logarithms in \eqref{eq:crossing}.
\begin{lemma}[The balance function]\label{lem:balance}
$H$ is continuous and strictly increasing on $[3,\infty)$, with $H(3)=3-3\log3$ and $H(x)\to\infty$. For $D>H(3)$ let $\mathcal L(D)\in(3,\infty)$ be the unique solution of $H(X)=D$, and put $\mathcal L(D)=3$ for $D\le H(3)$.
\begin{enumerate}
\item[(a)] Let $A,d_0,\Gamma>0$ and $D=2\log(A/d_0)+3\log(1/\Gamma)$. A number $X>3$ solves \eqref{eq:crossing} if and only if $D>H(3)$ and $X=\mathcal L(D)$.
\item[(b)] $\mathcal L(D)/D\to1$ and $\mathcal L(D)-D-3\log D\to0$ as $D\to\infty$.
\end{enumerate}
\end{lemma}
\begin{proof}
$H'(x)=1-3/x>0$ for $x>3$, which gives the monotonicity, and $H(x)\ge x/2$ for large $x$. (a) For $X>0$ the logarithm of \eqref{eq:crossing} is $\log A-X/2=\log d_0+\tfrac32\log\Gamma-\tfrac32\log X$, which is equivalent to $H(X)=D$. On $(3,\infty)$, $H$ is a bijection onto $(H(3),\infty)$. (b) For $D>H(3)$ put $X=\mathcal L(D)$. Then $X=D+3\log X\ge D$, so $X\to\infty$ as $D\to\infty$, and $D/X=1-3\log X/X\to1$ (\src{Action}{lateRoot_ratio}). Consequently $\mathcal L(D)-D-3\log D=3\log(X/D)\to0$. Verified in \src{PaperCriteria}{late_envelope_iff} and \src{Action}{lateRoot_refined}.
\end{proof}
In the formal development, $\mathcal L(D)$ is \texttt{lateRoot} and $D$ is \texttt{balanceData}$(A,d_0,\Gamma)$.
\begin{theorem}[Action criterion]\label{thm:action}
Let $S\to\infty$ along a filter, and let $A,d_0,\Gamma$ be eventually strictly positive. Put $D=2\log(A/d_0)+3\log(1/\Gamma)$ and $X=\mathcal L(D)$. Suppose
\begin{equation}\label{eq:widthcost}
 \frac{\log(1/\Gamma)}{S}\longrightarrow 2.
\end{equation}
Then
\begin{equation}\label{eq:ten}
 \frac{X}{S}\longrightarrow10
 \quad\Longleftrightarrow\quad
 \frac{\log(A/d_0)}{S}\longrightarrow2.
\end{equation}
Equivalently, the right-hand limit holds if and only if there is a family of late solutions of \eqref{eq:crossing} defined for all sufficiently large parameters whose ratio to $S$ tends to $10$. Every such family eventually equals $X$. More generally, if $\log(A/d_0)/S\to b$ and $\log(1/\Gamma)/S\to v$ with $2b+3v>0$, that solution exists eventually and $X/S\to 2b+3v$.
\end{theorem}
\begin{proof}
We have $D/S=2\log(A/d_0)/S+3\log(1/\Gamma)/S$. Suppose first $\log(A/d_0)/S\to b$ and $\log(1/\Gamma)/S\to v$ with $k=2b+3v>0$. Then $D/S\to k$, so $D\to\infty$ and eventually $D>H(3)$. By Lemma~\ref{lem:balance}(a), $X$ is then the late solution, and by (b) $X/S=(X/D)(D/S)\to k$. With $b=v=2$ this is the implication from right to left in \eqref{eq:ten}.

Conversely, suppose $X/S\to10$. Then $X\to\infty$, so eventually $X>3$. Since $\mathcal L(D)=3$ whenever $D\le H(3)$, this forces $D>H(3)$ and $H(X)=D$. Hence $D/S=X/S-3\log X/S=(X/S)(1-3\log X/X)\to10$, and
\[
 \frac{\log(A/d_0)}{S}=\frac12\Big(\frac DS-3\frac{\log(1/\Gamma)}{S}\Big)\longrightarrow\frac{10-6}2=2 .
\]
On the late branch Lemma~\ref{lem:balance}(b) also gives
\begin{equation}\label{eq:rootrefine}
 X=D+3\log D+o(1)\qquad(D\to\infty).
\end{equation}
For a family of physical roots, Lemma~\ref{lem:balance}(a) identifies that family eventually with $X$. Conversely the canonical root eventually solves the equation under the stated positive-action limit. See \src{Action}{coefficient_ten_iff}, \src{Action}{coefficient_of_two_actions}, \src{Action}{eventually_unique_envelope} and \src{PaperThresholdSupplement}{exists_crossing_ten_iff}.
\end{proof}
\begin{corollary}[Matching threshold and resonance actions]\label{cor:matching}
Suppose $\Gamma=w\e^{-2S}$ and $d_0/A=p\e^{-2T}$ with positive prefactors satisfying $\log w=o(S)$ and $\log p=o(S)$. Then $X/S\to10$ if and only if $T/S\to1$. More generally $T/S\to r\ge0$ implies $X/S\to6+4r$.
\end{corollary}
\begin{proof}
Here $\log(1/\Gamma)/S=2-(\log w)/S\to2$ and $\log(A/d_0)/S=2T/S-(\log p)/S$. Hence $\log(A/d_0)/S\to2$ if and only if $T/S\to1$, and Theorem~\ref{thm:action} gives the equivalence; no limit of $T/S$ is assumed in advance. If $T/S\to r\ge0$ then $b=2r$, $v=2$ and $2b+3v=4r+6>0$. Verified in \src{ProfileUniversality}{action_matching_iff}.
\end{proof}
For a family of regular thresholds apply Theorem~\ref{thm:ray} at each parameter $i$, obtaining $C_i=(\sqrt\pi/2)b_i(0)$. The intervals $[0,\delta_i]$ and reference times $t_{0,i}$ may vary with $i$. If $J_i(0)$ and $u_i(0)$ are eventually nonzero, then $d_{0,i}=\norm{C_i}$ is eventually positive. With $A_i,\Gamma_i>0$ eventually, Theorem~\ref{thm:action} applies to these physical weights. The joint statement is \src{PaperThresholdSupplement}{family_local_threshold_crossing}. The time limit defining $C_i$ is taken at fixed $i$; uniformity on a moving time interval requires the estimates in Section~\ref{sec:window}. The next section verifies the width input \eqref{eq:widthcost} directly from the potential.

\section{A fixed barrier of general shape}\label{sec:profile}
\begin{assumption}[Barrier profile]\label{ass:profile}
Fix $a,d>0$. The profile $U:[0,d]\to[0,\infty)$ is bounded, and there is a partition $0=x_0<x_1<\dots<x_m=d$ such that on each $[x_{i-1},x_i)$ the function $U$ agrees with a function $U_i$ continuous on $[x_{i-1},x_i]$. Moreover $\int_s^tU>0$ for $0\le s<t\le d$.
\end{assumption}
Extending each $U_i$ constantly beyond its endpoints and gluing successive pieces at the partition points gives the right-continuous representative used in the transfer equations, as in \src{PaperCriteriaProfile}{finiteProfile_of_cells}. At $d$ take the prescribed value $U(d)$ and extend it constantly to the right. The resulting representative agrees pointwise with $U$ on $[0,d]$. Its action integrals agree with those of $U$, and multiplication by its translated, truncated profile gives the potential $V_q$ below \src{PaperProfileRealization}{barrier_of_cells}. Turning points and zeros of $U$ are allowed, provided they do not fill an interval. For $q>0$ let $H_q$ be the Dirichlet operator on $(0,\infty)$ with potential $V_q(x)=q^2U(x-a)$ for $a\le x\le a+d$ and $V_q=0$ elsewhere. The well is $(0,a)$. Write
\[
 p_1=\frac\pi a,\qquad S_q=q\int_0^d\sqrt{U(x)}\,\dd x,\qquad m_p(x)=\frac{\sin(px)}p,\quad m_0(x)=x .
\]
$S_q>0$ by the mass condition. The source transform of a well preparation $\psi$ is $J(p)=\int_0^a m_p(y)\psi(y)\,\dd y$. We write $J_q$ when the preparation varies with $q$.

\subsection{Transfer through the barrier}
In the barrier coordinate $\xi=x-a\in[0,d]$, let $n_{q,z}$ and $\sigma_{q,z}$ be the solutions of $-y''+q^2Uy=zy$ with $(n,n')(0)=(1,0)$ and $(\sigma,\sigma')(0)=(0,1)$. Since $U$ is only piecewise continuous, solutions are $C^1$ functions satisfying the equation on each open cell, equivalently the associated Volterra integral equation. The transfer matrix
\[
 T_q(z)=\begin{pmatrix}A&B\\C&D\end{pmatrix}=\begin{pmatrix}n_{q,z}(d)&\sigma_{q,z}(d)\\ n_{q,z}'(d)&\sigma_{q,z}'(d)\end{pmatrix}
\]
maps value and derivative at $x=a$ to value and derivative at $x=a+d$ for every solution. It is entire in $z$, satisfies $\det T_q(z)=1$ because the Wronskian is constant, and $T_q(\bar z)=\overline{T_q(z)}$ because the coefficients are real. At zero energy put
\[
 c_q=n_{q,0},\qquad v_q=c_q',\qquad K_q=v_q(d)=C(0).
\]
\begin{lemma}\label{lem:zero-energy}
$c_q\ge1$ and $v_q\ge0$ are nondecreasing on $[0,d]$, and for $0\le u\le t\le d$
\begin{equation}\label{eq:twice}
 c_q(t)\ge c_q(u)\Big[1+q^2\int_u^t(t-x)U(x)\,\dd x\Big].
\end{equation}
\end{lemma}
\begin{proof}
Let $x_*$ be the supremum of the $x\le d$ with $c_q>0$ on $[0,x]$. On $[0,x_*)$ we have $v_q'=q^2Uc_q\ge0$, so $v_q\ge v_q(0)=0$ and $c_q$ is nondecreasing, whence $c_q\ge1$ there. By continuity $c_q(x_*)\ge1$, so $x_*=d$, and the same argument gives the monotonicity of $c_q$ and $v_q$ on all of $[0,d]$. Taylor's formula with integral remainder gives $c_q(t)=c_q(u)+v_q(u)(t-u)+q^2\int_u^t(t-x)U(x)c_q(x)\,\dd x$, and $v_q(u)\ge0$, $c_q(x)\ge c_q(u)$ give \eqref{eq:twice}. See \src{ProfileTransferGrowth}{positive_monotone} and \src{PaperCriteriaProfile}{column_growth_weighted}.
\end{proof}

\subsection{The zero-energy action}
The following estimate is a two-sided WKB bound that tolerates turning points.
\begin{lemma}[Cell estimate]\label{lem:cell}
Let $\alpha<\beta$, let $h\ge0$ be continuous on $[\alpha,\beta]$, and for $q>0$ let $y_q,v_q$ be continuous on $[\alpha,\beta]$ with $y_q>0$, $v_q\ge0$, and $y_q'=v_q$, $v_q'=q^2h^2y_q$ on $(\alpha,\beta)$ (right derivatives suffice). For every $\varepsilon>0$ there is $C$ such that for all $q>0$
\[
 \left|\left[\log\Big(y_q+\frac{v_q}q\Big)\right]_{\alpha}^{\beta}-q\int_\alpha^\beta h\right|\le C+3q\varepsilon(\beta-\alpha).
\]
\end{lemma}
\begin{proof}
By the Weierstrass approximation theorem choose a polynomial $k_0$ with $|k_0-h|\le\varepsilon$ on $[\alpha,\beta]$ and put $k=k_0+2\varepsilon$. Then $h+\varepsilon\le k\le h+3\varepsilon$, in particular $k\ge\varepsilon$. Let $M=\max|k'|$ and $W=ky_q+v_q/q>0$. Since $W'=k'y_q+kv_q+qh^2y_q$, a direct computation gives
\[
 (\log W)'-qh=\frac{k'y_q+q(k-h)\,(v_q/q-hy_q)}{W}.
\]
Now $0\le v_q/q\le W$ and $0\le hy_q\le ky_q\le W$, so $|v_q/q-hy_q|\le W$; also $|k'y_q|\le M y_q\le (M/\varepsilon)W$ because $W\ge\varepsilon y_q$. Hence $|(\log W)'-qh|\le M/\varepsilon+3q\varepsilon$, and integration over $[\alpha,\beta]$ bounds $\big|[\log W]_\alpha^\beta-q\int_\alpha^\beta h\big|$ by $(M/\varepsilon+3q\varepsilon)(\beta-\alpha)$. Finally, for $\kappa>0$, $y>0$ and $v\ge0$ one has $|\log(\kappa y+v)-\log(y+v)|\le|\log\kappa|$, since $\kappa y+v$ lies between $\min(1,\kappa)(y+v)$ and $\max(1,\kappa)(y+v)$. Applied with $\kappa=k(\alpha)$ and $\kappa=k(\beta)$, this replaces $W$ by $y_q+v_q/q$ at the endpoints at the cost $|\log k(\alpha)|+|\log k(\beta)|$, independently of $q$. Verified in \src{ProfileAction}{cell_estimate}.
\end{proof}

\begin{proposition}[Action of the transfer entry]\label{prop:action-K}
$c_q(d)/K_q\to0$, $K_q\to\infty$ and
\[
 \frac{\log K_q}{q}\longrightarrow\int_0^d\sqrt{U(x)}\,\dd x,\qquad\text{so}\qquad \frac{\log K_q}{S_q}\longrightarrow1 .
\]
\end{proposition}
\begin{proof}
Apply Lemma~\ref{lem:cell} on each cell $[x_{i-1},x_i]$ with $h=\sqrt{U_i}$, $y_q=c_q$ and $v_q$ the derivative; on the open cell $U=U_i$, and the hypotheses hold by Lemma~\ref{lem:zero-energy}. The quantities $\log(c_q+v_q/q)$ telescope across the partition, and $\log(c_q(0)+v_q(0)/q)=\log1=0$. Summing the $m$ estimates gives
\[
 \Big|\log\Big(c_q(d)+\frac{K_q}q\Big)-q\int_0^d\sqrt U\Big|\le C_\varepsilon+3q\varepsilon d .
\]
Dividing by $q$ and letting $q\to\infty$ and then $\varepsilon\downarrow0$ gives $q^{-1}\log(c_q(d)+K_q/q)\to\int_0^d\sqrt U$.

For $0<\delta<d$, monotonicity gives $c_q(d)-c_q(d-\delta)\le\delta K_q$ and $K_q\ge v_q(d)-v_q(d-\delta)=q^2\int_{d-\delta}^dUc_q\ge q^2c_q(d-\delta)\int_{d-\delta}^dU$. Hence
\[
 \frac{c_q(d)}{K_q}\le\delta+\frac{1}{q^2\int_{d-\delta}^{d}U},\qquad K_q\ge q^2\int_{d-\delta}^dU .
\]
Letting $q\to\infty$ and then $\delta\downarrow0$ gives $c_q(d)/K_q\to0$ and $K_q\to\infty$ (\src{ProfileTerminal}{terminal_inverse_impedance}, \src{ProfileModel}{K_top}). For large $q$ we therefore have $K_q/q\le c_q(d)+K_q/q\le2K_q$, so $(\log K_q-\log q)/q$ and $(\log K_q+\log 2)/q$ bracket $q^{-1}\log(c_q(d)+K_q/q)$, and the limit of $\log K_q/q$ follows. Verified in \src{ProfileTerminal}{slope_profile_action} and its supporting estimates; the limit of $\log K_q/S_q$ is \src{ProfileModel}{log_transfer}.
\end{proof}

\begin{lemma}[Bounded energies]\label{lem:bounded-energy}
For every $M>0$, uniformly for $|z|\le M$,
\[
 \frac{n_{q,z}(d)}{K_q}\to0,\qquad\frac{n_{q,z}'(d)}{K_q}\to1,\qquad \frac{\sigma_{q,z}(d)}{K_q}\to0,\qquad\frac{\sigma_{q,z}'(d)}{K_q}\to0 .
\]
\end{lemma}
\begin{proof}
Write $n=n_{q,z}$, $c=c_q$ and $r=n/c$. Then $(c^2r')'=-zc^2r$ with $r(0)=1$, $r'(0)=0$, so
\[
 r'(t)=-z\int_0^t\Big(\frac{c(u)}{c(t)}\Big)^2r(u)\,\dd u .
\]
Since $c$ is nondecreasing, $|r'(t)|\le M\norm r_\infty t$, and with
\[
 m_q=\int_0^d\int_0^t\Big(\frac{c(u)}{c(t)}\Big)^2\dd u\,\dd t
\]
we get $\norm{r-1}_\infty\le Mm_q\norm r_\infty$. By \eqref{eq:twice} and the mass condition, $c(u)/c(t)\to0$ for $u<t$; the integrand is bounded by $1$, so $m_q\to0$ by dominated convergence. Hence $\norm r_\infty\le(1-Mm_q)^{-1}$ for large $q$ and $r\to1$ uniformly on $[0,d]$ and $|z|\le M$, while $|r'(d)|\le Md\norm r_\infty$ stays bounded. From $n=cr$ and $n'=vr+cr'$ we obtain $n(d)/K_q=(c(d)/K_q)r(d)\to0$ and $n'(d)/K_q=r(d)+(c(d)/K_q)r'(d)\to1$, using Proposition~\ref{prop:action-K}.

For large $q$, $|n|\ge c/2\ge1/2$ on $[0,d]$, and reduction of order gives $\sigma(x)=n(x)\int_0^xn(u)^{-2}\,\dd u$. Here $\int_0^dn^{-2}\to0$ by dominated convergence, since $|n(u)|^{-2}\le4c(u)^{-2}\le4$ and $c(u)\ge1+q^2\int_0^u(u-x)U\to\infty$ for $u>0$. Therefore $\sigma(d)/K_q=(n(d)/K_q)\int_0^dn^{-2}\to0$ and $\sigma'(d)/K_q=(n'(d)/K_q)\int_0^dn^{-2}+1/(K_qn(d))\to0$. The bounded-energy and companion-column estimates are \src{ProfileEnergyLimits}{uniform_energy} and \src{ProfileEnergyCompanion}{four_paths}.
\end{proof}
\begin{proposition}[Transfer asymptotics]\label{prop:transfer}
Locally uniformly in $p\in\C$,
\[
 \frac{T_q(p^2)}{K_q}\longrightarrow\begin{pmatrix}0&0\\1&0\end{pmatrix}.
\]
\end{proposition}
\begin{proof}
On a compact set of momenta, $|p^2|$ is bounded; apply Lemma~\ref{lem:bounded-energy}. Verified in \src{ProfilePropagation}{actual_asymptotic}.
\end{proof}

\subsection{The first pole and its width}
For $p\in\C$ define the barrier-exit data and the wall function
\[
 \begin{pmatrix}Y_q(p)\\ Z_q(p)\end{pmatrix}=T_q(p^2)\begin{pmatrix}\sin(ap)\\ p\cos(ap)\end{pmatrix},\qquad L_q(p)=Z_q(p)-\ii pY_q(p).
\]
$(Y_q,Z_q)$ are the value and derivative at $x=a+d$ of the solution equal to $\sin(px)$ in the well. Beyond the barrier a solution is a multiple of $\e^{\ii px}$ exactly when its logarithmic derivative is $\ii p$. Normalizing the Jost solution by $f(p,a+d)=1$, \eqref{eq:wronskian} evaluated at $x=a+d$ gives $F_q(p)=L_q(p)/p$ for $p\ne0$. Thus outgoing poles are the zeros of $L_q$ in the lower half-plane. The next statement isolates what is used about $T_q$.
\begin{theorem}[Pole and width from transfer data]\label{thm:abstract-width}
Let $T_q(p^2)$ be entire in $p$, unimodular and real in the sense above, let $K_q\to\infty$, and suppose $T_q(p^2)/K_q\to\left(\begin{smallmatrix}0&0\\1&0\end{smallmatrix}\right)$ locally uniformly on an open set $\mathcal J\ni p_1$. Then:
\begin{enumerate}
\item[(i)] $L_q/K_q\to\sin(ap)$ locally uniformly on $\mathcal J$.
\item[(ii)] There is $r>0$ such that for all large $q$, $L_q$ has exactly one zero $P_q$ in $|p-p_1|<r$; it is simple, and $P_q\to p_1$.
\item[(iii)] $K_q^2\Gamma_q\to c_*:=4p_1^3/a$, where $\Gamma_q=-2\Im P_q^2$. In particular $\Im P_q<0$ eventually.
\end{enumerate}
\end{theorem}
\begin{proof}
(i) By definition $L_q/K_q=(C/K_q)\sin(ap)+(D/K_q)p\cos(ap)-\ii p[(A/K_q)\sin(ap)+(B/K_q)p\cos(ap)]$, and the four quotients converge locally uniformly to $1,0,0,0$ (\src{ProfilePole}{normalizedWall_uniform}).

(ii) The limit $\sin(ap)$ has a simple zero at $p_1$. Choose $r>0$ such that the closed disk of radius $r$ about $p_1$ lies in $\mathcal J$ and contains no other zero of $\sin(ap)$. By (i) and Hurwitz's theorem \cite[Section~VII.2]{Conway}, for large $q$ the holomorphic function $L_q/K_q$ has exactly one zero in this disk, counted with multiplicity. Repeating the argument with smaller radii gives $P_q\to p_1$. Verified in \src{ProfilePole}{select_first}.

(iii) We use two exact identities at a zero $p=P_q$, where $Z=\ii pY$. First, unimodularity gives
\begin{equation}\label{eq:amplitude}
 (\ii pA-C)\,Y=A(\ii pY)-CY=AZ-CY=(AD-BC)\,p\cos(ap)=p\cos(ap).
\end{equation}
Second, reality gives $Y_q(\bar p)=\overline{Y_q(p)}$ and $Z_q(\bar p)=\overline{Z_q(p)}$, hence
\begin{equation}\label{eq:reflected}
 L_q(\bar p)=\overline{Z_q(p)}-\ii\bar p\,\overline{Y_q(p)}=-2\ii\bar p\,\overline{Y_q(p)} .
\end{equation}
Along $p=P_q\to p_1$ we have $(\ii pA-C)/K_q\to-1$ and $\cos(aP_q)\to-1$, so \eqref{eq:amplitude} gives $K_qY_q(P_q)\to p_1$. In particular $Y_q(P_q)\ne0$, and \eqref{eq:reflected} shows $L_q(\overline{P_q})\ne0$, so $P_q\ne\overline{P_q}$ for large $q$.

Next we need the divided difference of $L_q/K_q$ between the two exponentially close points $P_q$ and $\overline{P_q}$. If $F_q\to f$ locally uniformly on $\mathcal J$ with $F_q$ holomorphic, and $P_q,Q_q\to p\in\mathcal J$ with $P_q\ne Q_q$, then
\begin{equation}\label{eq:secant}
 \frac{F_q(P_q)-F_q(Q_q)}{P_q-Q_q}=\frac1{2\pi\ii}\oint_{|w-p|=2\rho}\frac{F_q(w)\,\dd w}{(w-P_q)(w-Q_q)}\longrightarrow\frac1{2\pi\ii}\oint_{|w-p|=2\rho}\frac{f(w)\,\dd w}{(w-p)^2}=f'(p),
\end{equation}
where $\rho>0$ is such that the closed disk of radius $2\rho$ about $p$ lies in $\mathcal J$, and $q$ is large enough that $|P_q-p|,|Q_q-p|<\rho$. No rate of convergence is needed (\src{ProfilePole}{secant_limit}). Applied to $L_q/K_q$, with $\frac{\dd}{\dd p}\sin(ap)=a\cos(ap)=-a$ at $p_1$, and using $L_q(P_q)=0$:
\[
 K_q^2(\overline{P_q}-P_q)=\frac{K_q\,L_q(\overline{P_q})}{\big(L_q(\overline{P_q})-L_q(P_q)\big)/\big((\overline{P_q}-P_q)K_q\big)}
 =\frac{-2\ii\,\overline{P_q}\;\overline{K_qY_q(P_q)}}{(\cdots)}\longrightarrow\frac{-2\ii p_1^2}{-a}=\frac{2\ii p_1^2}{a}.
\]
Since $\overline{P_q}-P_q=-2\ii\Im P_q$, this says $K_q^2\Im P_q\to-p_1^2/a$, and $\Gamma_q=-4\Re P_q\Im P_q$ gives $K_q^2\Gamma_q\to4p_1^3/a$. Verified in \src{ProfilePole}{width_limit}; the pole with $\Re P_q>0>\Im P_q$, its uniqueness and its width are combined in \src{ProfilePole}{physical_first_pole}.
\end{proof}

\subsection{The profile theorem}
\begin{theorem}\label{thm:profile}
Under Assumption~\ref{ass:profile}, for $q$ sufficiently large there is a simple outgoing pole $P_q\to p_1$, unique in a fixed neighbourhood of $p_1$. Its width $\Gamma_q=-2\Im P_q^2$ satisfies
\[
 K_q^2\Gamma_q\longrightarrow c_*=\frac{4p_1^3}a,\qquad
 \frac{\log(1/\Gamma_q)}{S_q}\longrightarrow2 .
\]
For the well observable define the two envelope weights by
\begin{equation}\label{eq:profile-weights}
 d_q=\frac{\|x\|_{L^2(0,a)}}{2\sqrt\pi}
       \frac{|J_q(0)|}{F_q(0)^2},\qquad
 A_q=b_q|J_q(P_q)|,\qquad b_q\longrightarrow p_1\sqrt{2/a},
\end{equation}
with $b_q$ given in \eqref{eq:pole-factor} below. If $J_q(0)$ and $J_q(P_q)$ are eventually nonzero and $\lvert J_q(P_q)\rvert/\lvert J_q(0)\rvert\to j\in(0,\infty)$, the late envelope crossing satisfies $X_q/S_q\to10$. The same limit holds with $S_q$ replaced by
\[
 S_{R,q}=\int_0^d\sqrt{(q^2 U(x)-\Re P_q^2)_+}\,\dd x .
\]
\end{theorem}
\begin{proof}
\emph{Pole and width.} Proposition~\ref{prop:transfer} verifies the hypothesis of Theorem~\ref{thm:abstract-width} with $\mathcal J=\C$, which gives the pole and $K_q^2\Gamma_q\to c_*$ (\src{ProfileModel}{exists_ground_pole}). Then $\Gamma_q>0$ eventually and
\[
 \frac{\log(1/\Gamma_q)}{S_q}=2\frac{\log K_q}{S_q}-\frac{\log(K_q^2\Gamma_q)}{S_q}\longrightarrow2
\]
by Proposition~\ref{prop:action-K}.

\emph{Threshold weight.} By Lemma~\ref{lem:jump}, the density of the well amplitude with respect to $E=p^2$ is $\sqrt E\,B_q(x,E)$ with $B_q(x,0)=x\,J_q(0)/(\pi F_q(0)^2)$, since $s_0=m_0$ in the well and $F_q(-p)\to F_q(0)$. The finite-segment estimate in Theorem~\ref{thm:ray} gives the local threshold vector for a transform continuous along the cut. For abstract overlaps, take its value to define the envelope in \eqref{eq:profile-weights}. In either usage its formula is $D_q=\e^{-3\pi\ii/4}(\sqrt\pi/2)B_q(\cdot,0)$, whose norm in $L^2(0,a)$ is $d_q$. The zero-energy Jost value is $F_q(0)=\lim_{p\to0}L_q(p)/p=aK_q+\sigma_{q,0}'(d)$, because $(Y_q/p,Z_q/p)\to T_q(0)(a,1)^\top$; hence $F_q(0)/K_q\to a$ by Lemma~\ref{lem:bounded-energy}.

\emph{Pole weight.} Near $P_q$, $E-P_q^2=(p-P_q)(p+P_q)$, and $F_q(p)=F_q'(P_q)(p-P_q)+O((p-P_q)^2)$ with $F_q'(P_q)\ne0$. At the pole the outgoing solution vanishes at the wall and therefore equals $H^{\rm out}_q\,m_{P_q}$ in the well, where $H^{\rm out}_q=\partial_xf(P_q,0)$. The residue of \eqref{eq:green} in the energy variable is therefore $2P_qH^{\rm out}_qm_{P_q}(x)m_{P_q}(y)/F_q'(P_q)$, and with the clockwise orientation of the deformed contour the pole term of the well amplitude is $\e^{-\ii P_q^2t}R_q$ with
\begin{equation}\label{eq:pole-factor}
 R_q=\beta_q\,m_{P_q}\,J_q(P_q),\qquad \beta_q=-\frac{2P_qH^{\rm out}_q}{F_q'(P_q)},\qquad b_q=|\beta_q|\,\norm{m_{P_q}}_{L^2(0,a)} .
\end{equation}
Back-propagating $(f,f')(a+d)=(1,\ii P_q)$ through $T_q^{-1}=\left(\begin{smallmatrix}D&-B\\-C&A\end{smallmatrix}\right)$ gives $f'(a)=\ii P_qA-C$, and in the well $f'(a)=H^{\rm out}_q\cos(aP_q)$, so $H^{\rm out}_q/K_q\to1$. Also $F_q'(P_q)=L_q'(P_q)/P_q$ and $L_q'/K_q\to a\cos(ap)$ locally uniformly by Weierstrass's theorem \cite[Section~VII.2]{Conway}, so $F'_q(P_q)/K_q\to-a/p_1$. Hence $|\beta_q|\to2p_1^2/a$, and with $\norm{m_{p_1}}_{L^2(0,a)}=\sqrt{a/2}/p_1$ we get $b_q\to p_1\sqrt{2/a}$. Verified in \src{ProfileModel}{pole_weight_limit}.

\emph{Crossing.} By \eqref{eq:profile-weights},
\[
 \log\frac{A_q}{d_q}=\log b_q+\log\frac{|J_q(P_q)|}{|J_q(0)|}+\log\frac{2\sqrt\pi}{\norm x}+2\log K_q+2\log\frac{F_q(0)}{K_q}=2\log K_q+O(1),
\]
so $\log(A_q/d_q)/S_q\to2$ by Proposition~\ref{prop:action-K}, and Theorem~\ref{thm:action} gives $X_q/S_q\to10$.

\emph{The resonance action.} $E_q=\Re P_q^2\to p_1^2$ is eventually positive and bounded by some $E_+$. For $U(x)>0$, $0\le q\sqrt{U}-\sqrt{(q^2U-E_q)_+}\le\sqrt{E_q}$, and the left side tends to zero; where $U(x)=0$ both terms vanish. Dominated convergence gives $S_q-S_{R,q}\to0$, so $S_{R,q}/S_q\to1$. See \src{ProfileResonanceAction}{action_gap} and \src{ProfileModel}{source_twilight}. The construction from the given partition, with the action integrals of the original $U$ and the same pole as in Theorem~\ref{thm:unitary-window}, is \src{PaperProfileRealization}{unitary_twilight_of_cells}.
\end{proof}

For a general transform $J_q$, \eqref{eq:profile-weights} defines the envelopes. Identifying these weights with the coefficients of a full evolution requires a spectral representation for the given preparation. For $\psi\in L^1(0,a)$, continuity of $J$ shows that $\int_0^a y\psi(y)\,\dd y\ne0$ and $\int_0^a\sin(p_1 y)\psi(y)\,\dd y\ne0$ suffice. For a continuous nonnegative preparation positive somewhere in the open well, both integrals are positive. The corresponding results are \src{ProfileWellSource}{well_supported_twilight} and \src{ProfileWellSource}{positive_well_twilight}.

\subsection{Two normalized preparations}\label{sec:preparations}
Two normalized preparations admit sharper constants. Put $b=a+d$. The first preparation is the boxed sine mode
\[
 \psi_{\rm box}=\sqrt{2/a}\,\sin(p_1x)\mathbf 1_{(0,a)} .
\]
For the second, fix $v_c>0$ and continue the potential beyond the barrier by the constant $q^2v_c$: let $V_q^{\rm cap}=V_q$ on $(0,b)$ and $V_q^{\rm cap}=q^2v_c$ on $(b,\infty)$, with Dirichlet operator $H_q^{\rm cap}$. The \emph{capped ground state} $\psi_{\rm cap}$ is a normalized positive eigenfunction of $H_q^{\rm cap}$; it is released at time zero, i.e.\ evolved with $H_q$. We now construct it and compute its overlaps. Throughout, $n=n_{q,k^2}$ and $\sigma=\sigma_{q,k^2}$ denote the barrier columns at real energy $k^2$, and $h=h_q(k)=\sqrt{q^2v_c-k^2}$.

\begin{lemma}[The Robin solution on the barrier]\label{lem:robin}
Let $M>0$. For all sufficiently large $q$ and all $k\in[0,M]$:
\begin{enumerate}
\item[(i)] $c_q/2\le n\le2c_q$ on $[0,d]$, $n'(d)\ge K_q/2$, $\sigma\ge0$ and $\sigma'(d)>0$;
\item[(ii)] $N:=n'(d)+hn(d)>0$ and $L:=\sigma'(d)+h\sigma(d)>0$;
\item[(iii)] the solution $w=Ln-N\sigma$ satisfies $w'(d)+hw(d)=0$, $w(0)=L$, $w'(0)=-N$, and $w>0$ on $[0,d]$; more precisely
\begin{equation}\label{eq:w-formula}
 w(x)=n(x)\Big[\frac1{n(d)}+N\int_x^d\frac{\dd t}{n(t)^2}\Big].
\end{equation}
\end{enumerate}
\end{lemma}
\begin{proof}
(i) In the notation of the proof of Lemma~\ref{lem:bounded-energy}, $n=c_qr$ with $r\to1$ uniformly for $|k^2|\le M^2$, and $n'(d)/K_q\to1$. Reduction of order gives $\sigma=n\int_0^xn^{-2}\ge0$ and $\sigma'(d)=n'(d)\int_0^dn^{-2}+1/n(d)>0$. (ii) follows from (i). (iii) The Robin condition is $L(n'(d)+hn(d))-N(\sigma'(d)+h\sigma(d))=LN-NL=0$, and the values at $0$ are immediate. The Wronskian $n\sigma'-n'\sigma$ is constant and equal to $1$, so $(\sigma/n)'=n^{-2}$ and $(w/n)'=-Nn^{-2}$. At $x=d$, $w(d)=n(d)\sigma'(d)-n'(d)\sigma(d)=1$. Integrating $(w/n)'$ from $x$ to $d$ gives \eqref{eq:w-formula}, and positivity follows. See \src{PaperProfileRealization}{robin_column_bounds}, \src{ProfilePoleCap}{cap_endpoint} and \src{PaperCriteriaProfile}{robin_reduction}.
\end{proof}

\begin{proposition}[The capped ground state]\label{prop:cap-ground}
For all sufficiently large $q$ there is $k_q\in(0,p_1)$ with the following properties. Let $e_q=k_q^2$, $h_q=h_q(k_q)$, and define
\[
 \tilde\psi_q(x)=\begin{cases}\sin(k_qx)/k_q,&0\le x\le a,\\ \dfrac{\sin(k_qa)}{k_qL}\,w(x-a),&a\le x\le b,\\ \tilde\psi_q(b)\,\e^{-h_q(x-b)},&x\ge b,\end{cases}
\]
with $w$ and $L$ from Lemma~\ref{lem:robin} at $k=k_q$. Then $\tilde\psi_q$ is a positive $C^1$ eigenfunction of $H_q^{\rm cap}$ with eigenvalue $e_q$. It minimizes the Rayleigh quotient of $H^{\rm cap}_q$ over the nonzero vectors of the form domain $H^1_0(0,\infty)$, so $e_q=\min\sigma(H_q^{\rm cap})$. Moreover $k_q\to p_1$ and $h_q\to\infty$.
\end{proposition}
\begin{proof}
For $k\in[0,p_1]$ put $G(k)=N\sin(ka)/k+L\cos(ka)$, with $N,L$ from Lemma~\ref{lem:robin} at energy $k^2$; $G$ is continuous, $G(0)=Na+L>0$ and $G(p_1)=-L<0$. Let $k_q\in(0,p_1)$ be a zero of $G$. On $[0,a]$ the function $\sin(k_qx)/k_q$ is the regular solution in the well, positive on $(0,a]$. The barrier piece is a positive multiple of $w$, it takes the value $\sin(k_qa)/k_q$ at $x=a$, and its derivative there is $-(\sin(k_qa)/k_q)(N/L)=\cos(k_qa)$ because $G(k_q)=0$. At $x=b$ the Robin condition $w'(d)+hw(d)=0$ matches the exponential. Hence $\tilde\psi_q$ is $C^1$, positive and square integrable, and it solves the eigenvalue equation on each interval. Its derivative is absolutely continuous with $\tilde\psi_q''=(V_q^{\rm cap}-e_q)\tilde\psi_q\in L^2$, and $\tilde\psi_q(0)=0$. Therefore $\tilde\psi_q\in D(H_q^{\rm cap})$ and $H_q^{\rm cap}\tilde\psi_q=e_q\tilde\psi_q$ (\src{PaperGreenCap}{capped_eigenvector}).

\emph{Minimality.} The form domain is $\mathcal Q=H^1_0(0,\infty)$, the closure of $C_c^\infty(0,\infty)$ in the norm $(\norm{u'}^2+\norm u^2)^{1/2}$, with the form $\mathfrak q(u)=\int_0^\infty(|u'|^2+V_q^{\rm cap}|u|^2)\,\dd x$. It is continuous on $\mathcal Q$, contains $D(H^{\rm cap}_q)$, and satisfies $\mathfrak q(u)=\langle u,H_q^{\rm cap}u\rangle$ there, by integration by parts on the core $\mathcal C$ and graph closure. Let $\phi$ be real and $C^1$ with compact support in $(0,\infty)$, and write $\phi=\tilde\psi_qg$; then $g$ is $C^1$ with compact support, since $\tilde\psi_q>0$ on $(0,\infty)$. Expanding $|\phi'|^2=\tilde\psi_q'^2g^2+\tilde\psi_q'\tilde\psi_q(g^2)'+\tilde\psi_q^2g'^2$, integrating the middle term by parts and using $\tilde\psi_q''=(V_q^{\rm cap}-e_q)\tilde\psi_q$ on each cell gives Jacobi's identity
\[
 \int_0^\infty\big(|\phi'|^2+V_q^{\rm cap}\phi^2\big)\,\dd x-e_q\int_0^\infty\phi^2\,\dd x=\int_0^\infty\tilde\psi_q^2\,|g'|^2\,\dd x\ge0 .
\]
Applied to real and imaginary parts it gives $\mathfrak q(\phi)\ge e_q\norm\phi^2$ for complex $\phi$ of this kind, and by density and continuity for all $\phi\in\mathcal Q$. The eigenfunction belongs to $\mathcal Q$. Indeed, choose a smooth $\chi$ with $\chi=0$ on $(-\infty,1]$, $\chi(s)=s$ for $s\ge2$ and $0\le\chi'\le C$, and put $u_n=n^{-1}\chi(n\tilde\psi_q)$. Since $\tilde\psi_q$ is positive and continuous, vanishes at $0$ and tends to zero at infinity, $u_n$ is $C^1$ with compact support in $(0,\infty)$, hence in $\mathcal Q$. Moreover $u_n\to\tilde\psi_q$ and $u_n'=\chi'(n\tilde\psi_q)\tilde\psi_q'\to\tilde\psi_q'$ pointwise, with the majorants $C\tilde\psi_q$ and $C|\tilde\psi_q'|$, so $u_n\to\tilde\psi_q$ in $\mathcal Q$. Finally, integrating the eigenvalue equation against $\tilde\psi_q$ gives $\mathfrak q(\tilde\psi_q)=e_q\norm{\tilde\psi_q}^2$, because the boundary terms vanish at the wall and at infinity. Thus $\tilde\psi_q$ minimizes the Rayleigh quotient on $\mathcal Q$. It remains to pass from $\mathcal Q$ to $D(H_q^{\rm cap})$. Every $f\in\mathcal C$ lies in $\mathcal Q$. Indeed, choose a smooth $\rho$ with $\rho=0$ on $(-\infty,1]$, $\rho=1$ on $[2,\infty)$ and $0\le\rho\le1$. The functions $\rho(nx)f(x)$ are $C^1$ with compact support in $(0,\infty)$ and converge to $f$ in $\mathcal Q$, because $|f(x)|\le x\sup|f'|$ bounds $n\rho'(nx)f(x)$ by $2\sup|\rho'|\sup|f'|$ on $[1/n,2/n]$ and this term vanishes elsewhere. Hence the bound gives $\langle u,H_q^{\rm cap}u\rangle=\mathfrak q(u)\ge e_q\norm u^2$ for $u\in\mathcal C$, applied to the real and imaginary parts. Graph closure extends it to $D(H_q^{\rm cap})$. Lemma~\ref{lem:spectral-bottom} now gives $e_q=\min\sigma(H_q^{\rm cap})$. The formal counterparts are \src{ProfileCapVariational}{finite_profile_rayleigh_core}, \src{ProfilePoleCapExpectation}{physical_expectation}, \src{PaperCriteriaForm}{cap_rayleigh_form_domain}, \src{PaperCriteriaForm}{cap_rayleigh_complex_form_domain}, \src{PaperCriteriaDomain}{positive_mode_mem_dirichletFormDomain}, \src{PaperCriteriaDomain}{physical_form_minimizer}, \src{PaperSpectralMinimum}{vanishing_mem_dirichletFormDomain}, \src{PaperSpectralMinimum}{hamiltonian_form_lower_bound} and \src{PaperSpectralMinimum}{capped_ground_spectrum_min}.

\emph{Convergence.} Let $0<\varepsilon<p_1$. For $k\in[0,p_1-\varepsilon]$ we have $\sin(ka)/k\ge c_\varepsilon>0$, and
\[
 \frac LN\le\frac{\sigma'(d)}{n'(d)}+\frac{\sigma(d)}{n(d)}=\frac{\sigma'(d)}{n'(d)}+\int_0^d\frac{\dd t}{n(t)^2}\longrightarrow0
\]
uniformly in $k$, by Lemma~\ref{lem:bounded-energy} and $\int_0^dn^{-2}\le4\int_0^dc_q^{-2}\to0$. Hence $G/N>0$ on $[0,p_1-\varepsilon]$ for large $q$, so $k_q>p_1-\varepsilon$. Verified in \src{ProfileCapResult}{exists_capped_ground}; the root with $p_1/2<k_q<p_1$ is \src{ProfilePoleCapGround}{actual_ground}.
\end{proof}

\begin{lemma}[Mass of the capped state]\label{lem:cap-mass}
$\sup_{a\le x\le b}|\tilde\psi_q(x)|\to0$, $\tilde\psi_q(b)\to0$, and $\norm{\tilde\psi_q}_{L^2(0,\infty)}^2\to a/(2p_1^2)$. Consequently $\psi_{\rm cap}=\tilde\psi_q/\norm{\tilde\psi_q}\to\psi_{\rm box}$ in $L^2(0,\infty)$.
\end{lemma}
\begin{proof}
Since $\sin(k_qa)/k_q=-L\cos(k_qa)/N$, the barrier piece equals $-(\cos(k_qa)/N)\,w(x-a)$. By \eqref{eq:w-formula}, $c_q/2\le n\le2c_q$ and the monotonicity of $c_q$, for $0\le x\le d$
\[
 \frac{|w(x)|}N\le\frac{n(x)}{N\,n(d)}+n(x)\int_x^d\frac{\dd t}{n(t)^2}
 \le\frac4N+8\int_0^d\frac{\dd t}{c_q(t)}.
\]
Indeed $n(x)/n(d)\le4$ and $n(x)/n(t)^2\le8/c_q(t)$ for $x\le t$. For every $t>0$, \eqref{eq:twice} with $u=0$ gives $c_q(t)\to\infty$, while $0<c_q(t)^{-1}\le1$ on the entire interval. Dominated convergence therefore sends the integral to zero \src{ProfileCapMass}{inverse_integral}. Also $N\ge n'(d)\ge K_q/2\to\infty$. The right side is independent of $x$. This proves the first two claims. The well part of $\norm{\tilde\psi_q}^2$ tends to $\int_0^a\sin^2(p_1x)\,\dd x/p_1^2=a/(2p_1^2)$, the barrier part is at most $d\sup|\tilde\psi_q|^2\to0$, and the exterior part is $\tilde\psi_q(b)^2/(2h_q)\to0$. The normalized cap and boxed states have unit norm. Their inner product comes entirely from the well and tends to one by uniform convergence there, so their squared distance $2-2\Re\langle\psi_{\rm box},\psi_{\rm cap}\rangle$ tends to zero. The uniform barrier and mass limits are \src{ProfileCapMass}{uniform_barrier} and \src{ProfileCapTotalMass}{physical_cap_mass_limit}, and the norm convergence is \src{PaperCriteriaCap}{cappedVector_tendsto_boxedVector}.
\end{proof}

For a preparation $\psi$ let $J(z)=\int_0^\infty s_z(y)\psi(y)\,\dd y$, as a function of the energy $z$; here $s_z$ is the regular solution of $H_q$, so $s_z=\sin(\sqrt z\,x)/\sqrt z$ in the well. For $\psi_{\rm box}$ its composition with $p\mapsto p^2$ is the momentum transform used in Section~\ref{sec:profile}. We write $J(0)$ and $J(P_q^2)$ for the two overlaps that enter the weights \eqref{eq:profile-weights}.

\begin{proposition}[Overlaps and prefactors]\label{prop:overlaps}
For both preparations
\[
 |J(0)|\longrightarrow\frac{\sqrt{2a}}{p_1},\qquad |J(P_q^2)|\longrightarrow\frac{\sqrt{2a}}{2p_1},\qquad A_q\longrightarrow1,\qquad\frac{d_q}{\Gamma_q}\longrightarrow c_a:=\frac{a^5}{4\sqrt{6\pi}\,\pi^4}.
\]
Moreover, for the capped source $J_q(z)\to\sqrt{2a}/p_1$ as $q\to\infty$ and $z\to0$ jointly.
\end{proposition}
\begin{proof}
\emph{The boxed mode.} Directly, $J(0)=\sqrt{2/a}\int_0^ax\sin(p_1x)\,\dd x=\sqrt{2/a}\,a/p_1=\sqrt{2a}/p_1$. Since $\psi_{\rm box}$ is fixed and $J$ is entire, $J(P_q^2)\to J(p_1^2)=\sqrt{2/a}\int_0^a\sin^2(p_1x)\,\dd x/p_1=\sqrt{2a}/(2p_1)$.

\emph{An exact formula for the capped overlap.} Let $y=\tilde\psi_q$; on $[0,b]$ it is the regular solution at energy $e=e_q$. For $z\neq e$ the Lagrange identity on $[0,b]$ gives
\[
 (e-z)\int_0^bs_zy\,\dd x=-\big[s_zy'-ys_z'\big]_0^b=y(b)\,\Phi_z,\qquad \Phi_z:=h\,s_z(b)+s_z'(b),
\]
using $y'(b)=-hy(b)$. Beyond $b$, $s_z(x)=s_z(b)\cos(\sqrt z(x-b))+s_z'(b)\sin(\sqrt z(x-b))/\sqrt z$, and the elementary Laplace integrals give $\int_b^\infty s_zy\,\dd x=y(b)\Phi_z/(h^2+z)$ when $|\Im\sqrt z|<h$. Since $h^2+e=q^2v_c$,
\begin{equation}\label{eq:cap-overlap}
 \tilde J(z):=\int_0^\infty s_z\tilde\psi_q\,\dd x=\frac{q^2v_c\,y(b)\,\Phi_z}{(e-z)(h^2+z)} .
\end{equation}
The Robin condition gives $\Phi_e=0$, so the singularity at $z=e$ is removable. See \src{ProfileCap}{full_pairing}.

\emph{Normalization of $\Phi$.} With $(s_z,s_z')(a)=(\sin(\sqrt za)/\sqrt z,\cos(\sqrt za))$ and the transfer matrix,
\[
 \Phi_z=\big(C(z)+hA(z)\big)\frac{\sin(\sqrt z\,a)}{\sqrt z}+\big(D(z)+hB(z)\big)\cos(\sqrt z\,a).
\]
Put $K_q^{\rm cap}=K_q+h_qc_q(d)=C(0)+h_qA(0)$. By Lemma~\ref{lem:bounded-energy} and its proof, $C(z)/K_q\to1$, $A(z)/A(0)=r(d)\to1$, $D(z)/K_q\to0$ and $B(z)/A(0)=\int_0^dn^{-2}\,(1+o(1))\to0$, locally uniformly in $z$. Hence
\begin{equation}\label{eq:phi-limit}
 \Phi_z/K_q^{\rm cap}\longrightarrow g(z):=\frac{\sin(\sqrt z\,a)}{\sqrt z}\qquad\text{locally uniformly in }z\in\C .
\end{equation}
The function $g$ is entire, $g(0)=a$, and $g'(p_1^2)=-a/(2p_1^2)$.

\emph{The exit value.} Inverting the transfer matrix at energy $e$ and using $y'(b)=-hy(b)$ gives $y'(a)=-y(b)\big(C(e)+hA(e)\big)$. Since $y'(a)=\cos(k_qa)\to-1$ and $(C(e)+hA(e))/K_q^{\rm cap}\to1$, we obtain $y(b)K_q^{\rm cap}\to1$.

\emph{The two overlaps.} At $z=0$, \eqref{eq:cap-overlap} and \eqref{eq:phi-limit} give $\tilde J(0)=\frac{q^2v_c}{h^2}\cdot y(b)K_q^{\rm cap}\cdot\frac{\Phi_0/K_q^{\rm cap}}{e}\to a/p_1^2$, and the same computation with $z\to0$ jointly gives the last assertion of the proposition. At $z=P_q^2$, write $\Phi_{P_q^2}=\Phi_{P_q^2}-\Phi_e=(P_q^2-e)\,\Sigma_q$; both $e$ and $P_q^2$ tend to $p_1^2$, $P_q^2\ne e$ because $P_q^2$ is not real, and the secant argument \eqref{eq:secant} applied to $\Phi_z/K_q^{\rm cap}$ gives $\Sigma_q/K_q^{\rm cap}\to g'(p_1^2)$. Therefore
\[
 \tilde J(P_q^2)=-\frac{q^2v_c}{h^2+P_q^2}\;y(b)K_q^{\rm cap}\;\frac{\Sigma_q}{K_q^{\rm cap}}\longrightarrow-g'(p_1^2)=\frac a{2p_1^2}.
\]
Dividing by $\norm{\tilde\psi_q}\to\sqrt{a/(2p_1^2)}$ (Lemma~\ref{lem:cap-mass}) gives the stated limits of $|J(0)|$ and $|J(P_q^2)|$. The joint source limit at zero is \src{MovingCapEnergy}{moving_capEnergy_path}.

\emph{Prefactors.} By Theorem~\ref{thm:profile}, $A_q=b_q|J(P_q^2)|\to p_1\sqrt{2/a}\cdot\sqrt{2a}/(2p_1)=1$. With $\norm{x}_{L^2(0,a)}=\sqrt{a^3/3}$, $F_q(0)/K_q\to a$ and $K_q^2\Gamma_q\to c_*=4p_1^3/a$,
\[
 \frac{d_q}{\Gamma_q}=\frac{\norm x\,|J(0)|}{2\sqrt\pi\,(F_q(0)/K_q)^2\,K_q^2\Gamma_q}\longrightarrow\frac{\sqrt{a^3/3}\,\sqrt{2a}/p_1}{2\sqrt\pi\,a^2\,c_*}=\frac{a^5}{4\sqrt{6\pi}\,\pi^4}.
\]
These limits are verified in \src{ProfileCapStrength}{capped_prefactors} and \src{ProfileCapExact}{matched_prefactors}.
\end{proof}
For $Y_q=\log(1/\Gamma_q)$ the balance data are $2\log(A_q/d_q)+3Y_q=5Y_q-2\log c_a+o(1)$, and \eqref{eq:rootrefine} yields
\[
 X_q=5Y_q+3\log Y_q+3\log 5-2\log c_a+o(1)
\]
for both preparations. In particular their crossing times in lifetime units differ by $o(1)$, as in \src{ProfileCommon}{common_twilight}.

\section{The exact evolution on a moving window}\label{sec:window}
We keep Assumption~\ref{ass:profile} and the two preparations of Section~\ref{sec:preparations}. Let $u_q(t)$ be the restriction of $\e^{-\ii tH_q}\psi_q$ to the well, for $\psi_q\in\{\psi_{\rm box},\psi_{\rm cap}\}$. Throughout this section the Jost solution is normalized at the barrier exit, $f_q(p,x)=\e^{\ii p(x-b)}$ for $x\ge b$, so that $F_q(p)=L_q(p)/p$ as in Section~\ref{sec:profile}. For $z$ off the negative axis, $\sqrt z$ is the principal root, and we put
\begin{equation}\label{eq:density}
 B_q(x,z)=\frac{s_z(x)\,\mathcal J_q(z)}{\pi\,F_q(\sqrt z)F_q(-\sqrt z)},\qquad 0\le x\le a,
\end{equation}
Here the energy notation $\mathcal J_q(z)$ denotes the source of Section~\ref{sec:preparations} evaluated at momentum $p$ with $p^2=z$. The regular solution depends only on $z$. For the cap the integral defining the source converges when $|\Im p|<h_q$ and extends holomorphically to a neighbourhood of each energy on the contour. Write $R_q$ for the pole vector \eqref{eq:pole-factor}, $D_q=\e^{-3\pi\ii/4}(\sqrt\pi/2)B_q(\cdot,0)$ for the threshold vector, $d_q=\norm{D_q}_{L^2(0,a)}$, and
\[
 M_q(t)=\e^{-\ii P_q^2t}R_q+t^{-3/2}D_q,\qquad
 I_q=\{t:8S_q\le\Gamma_qt\le12S_q\}.
\]

\begin{theorem}\label{thm:unitary-window}
Let $U$ satisfy Assumption~\ref{ass:profile}. For both preparations the following hold.
\begin{enumerate}
\item[(i)] For all sufficiently large $q$ and all $t\in I_q$, $d_qt^{-3/2}>0$ and $\norm{M_q(t)}_{L^2(0,a)}>0$.
\item[(ii)] In the well norm,
\[
 \sup_{t\in I_q}\frac{\norm{u_q(t)-M_q(t)}}{d_q t^{-3/2}}\longrightarrow0,
 \qquad
 \sup_{t\in I_q}\frac{|\norm{u_q(t)}^2-\norm{M_q(t)}^2|}{\norm{M_q(t)}^2}
 \longrightarrow0.
\]
\item[(iii)] For all sufficiently large $q$, \eqref{eq:crossing} with $A=A_q$, $d_0=d_q$, $\Gamma=\Gamma_q$ has the unique late solution $X_q=\mathcal L\big(2\log(A_q/d_q)+3\log(1/\Gamma_q)\big)$; moreover $X_q/S_q\to10$, $X_q/S_{R,q}\to10$, and $X_q/\Gamma_q\in I_q$.
\end{enumerate}
\end{theorem}
The formal statement is \src{MovingTwilight}{exact_unitary_twilight}. The proof occupies the rest of this section.

\subsection{Jost bounds uniform in the height}
\begin{lemma}[Comparison with the zero-energy column]\label{lem:comparison}
Let $p\in\C\setminus\{0\}$ with $|\Im p|\le2$, and let $u$ solve $-u''+q^2Uu=p^2u$ on $[0,d]$. Put $A_0=|u(0)|+|u'(0)|/|p|$. Then for $0\le x\le d$
\[
 |u(x)|\le A_0\,\e^{2x}c_q(x),\qquad |u'(x)-\ii p\,u(x)|\le\e^{2d}\big(|u'(0)|+|p||u(0)|+A_0K_q\big).
\]
\end{lemma}
\begin{proof}
Variation of constants with respect to $u''+p^2u=q^2Uu$ gives
\[
 u(x)=u(0)\cos(px)+u'(0)\frac{\sin(px)}p+\int_0^x\frac{\sin(p(x-t))}{p}\,q^2U(t)u(t)\,\dd t .
\]
For $r\ge0$ we have $|\cos(pr)|\le\e^{2r}$, $|\sin(pr)/p|\le\e^{2r}/|p|$, and $|\sin(pr)/p|\le r\,\e^{2r}$ because $\sin w/w=\int_0^1\cos(w\tau)\,\dd\tau$. Hence $g(x)=\e^{-2x}|u(x)|$ satisfies $g(x)\le A_0+\int_0^x(x-t)q^2U(t)g(t)\,\dd t$, while $c_q(x)=1+\int_0^x(x-t)q^2U(t)c_q(t)\,\dd t$. Fix $\varepsilon>0$. If $g<(A_0+\varepsilon)c_q$ failed somewhere, at the first point $x_1$ of equality we would get $g(x_1)\le A_0+(A_0+\varepsilon)(c_q(x_1)-1)<(A_0+\varepsilon)c_q(x_1)$, a contradiction. Letting $\varepsilon\downarrow0$ proves the first bound. For the second, $w=u'-\ii pu$ satisfies $w'=-\ii pw+q^2Uu$, so
\[
 |w(x)|\le\e^{2x}|w(0)|+\int_0^x\e^{2(x-t)}q^2U(t)A_0\e^{2t}c_q(t)\,\dd t\le\e^{2d}\Big(|u'(0)|+|p||u(0)|+A_0\int_0^dq^2Uc_q\Big),
\]
and $\int_0^dq^2Uc_q=v_q(d)-v_q(0)=K_q$. The corresponding two estimates are \src{MovingHighVolterra}{wave_compare} and \src{PaperVolterra}{outgoing_compare_sharp}.
\end{proof}

\begin{lemma}[Jost bounds and flux]\label{lem:jost-bounds}
There is $C$ independent of $q$ such that, for $|\Im p|\le2$ and $p\ne0$,
\[
 |F_q(p)|\le C\Big(1+\frac{K_q}{|p|}\Big),\qquad|\partial_xf_q(p,0)|\le C\,(|p|+K_q),
\]
and for real $t\ne0$
\[
 |F_q(t)|\ge\Big[C\Big(1+\frac{K_q}{|t|}\Big)\Big]^{-1}.
\]
Moreover $F_q(p)\ne0$ whenever $\Im p\ge0$, and $F_q(0)=aK_q+\sigma_{q,0}'(d)>0$.
\end{lemma}
\begin{proof}
Applying Lemma~\ref{lem:comparison} to the two columns gives $|C-\ii pA|\le\e^{2d}(|p|+K_q)$ and $|D-\ii pB|\le\e^{2d}(1+K_q/|p|)$ for the transfer entries at energy $p^2$. Since $T_q^{-1}=\left(\begin{smallmatrix}D&-B\\-C&A\end{smallmatrix}\right)$, the outgoing solution has $(f,f')(a)=T_q^{-1}(1,\ii p)^\top=(D-\ii pB,\,-C+\ii pA)$. Propagating through the free well,
\[
 F_q(p)=f(a)\cos(pa)-f'(a)\frac{\sin(pa)}p,\qquad \partial_xf_q(p,0)=f(a)\,p\sin(pa)+f'(a)\cos(pa),
\]
and $|\cos(pa)|,|\sin(pa)|\le\e^{2a}$ give the upper bounds with $C=2\e^{2(a+d)}$. Any larger constant is admissible. For real $t\ne0$, $f_q(-t,\cdot)=\overline{f_q(t,\cdot)}$, and the Wronskian of $f_q(t,\cdot)$ and $f_q(-t,\cdot)$ equals $-2\ii t$ beyond the barrier. Evaluated at $x=0$ it gives $2|t|\le2|F_q(t)||\partial_xf_q(t,0)|\le2|F_q(t)|C(|t|+K_q)$, which is the flux bound; in particular $F_q(t)\ne0$. If $\Im p>0$ and $F_q(p)=0$, then $s_{p^2}$ is a multiple of $f_q(p,\cdot)$, which decays exponentially, so $p^2$ is an eigenvalue of the self-adjoint operator $H_q\ge0$; this forces $p^2\ge0$, impossible for $\Im p>0$. Finally $F_q(0)=\partial_xs_0(b)$, and $(s_0,s_0')(a)=(a,1)$ gives $s_0'(b)=aC(0)+D(0)=aK_q+\sigma_{q,0}'(d)>0$ (\src{ProfilePositiveThreshold}{threshold_wall_pos}). The upper bounds, the flux estimate and the absence of upper-half-plane zeros are \src{MovingHighFlux}{jost_slope_upper}, \src{MovingHighFlux}{jost_flux} and \src{MovingPhysicalSheet}{jost_physical_ne_zero}.
\end{proof}

\begin{lemma}[High energies]\label{lem:high-strip}
There are $M\ge1$ and $C'$ such that for all large $q$, all $z$ with $\Re z\ge M$ and $|\Im z|\le2\Gamma_q$,
\[
 |F_q(\pm\sqrt z)|\ge\Big[C'\Big(1+\frac{K_q}{\sqrt{\Re z}}\Big)\Big]^{-1}.
\]
\end{lemma}
\begin{proof}
Let $z=E+\ii\eta$ and $t=\sqrt E\ge\sqrt M\ge2$. Then $|\sqrt z-t|=|\eta|/|\sqrt z+t|\le|\eta|/t$. By Cauchy's estimate \cite[Section~IV.2]{Conway} on discs of radius $1$ and Lemma~\ref{lem:jost-bounds}, $|F_q'|\le C(1+2K_q/t)$ on the segment from $\pm t$ to $\pm\sqrt z$. Since $K_q^2\Gamma_q\to c_*$, eventually $|\eta|\le2\Gamma_q\le4c_*/K_q^2$, and
\[
 |F_q(\pm\sqrt z)-F_q(\pm t)|\le\frac{4c_*}{K_q^2t}\,C\Big(1+\frac{2K_q}t\Big)\le\frac12\Big[C\Big(1+\frac{K_q}t\Big)\Big]^{-1}
\]
as soon as $t^3\ge64C^2c_*$ and $K_q^2\ge64C^2c_*$, as one checks separately for $t\le K_q$ and $t\ge K_q$. The flux bound of Lemma~\ref{lem:jost-bounds} at $\pm t$ completes the proof with $C'=2C$ (\src{MovingHighStrip}{jost_strip}).
\end{proof}

\begin{lemma}[Bounded energies]\label{lem:compact-strip}
Let $M>0$. There are $c>0$ and $q_0$ such that for $q\ge q_0$ and $0\le\Re z\le M$:
\begin{enumerate}
\item[(i)] if $-2\Gamma_q\le\Im z\le0$, then $F_q(-\sqrt z)\ne0$ and $F_q(\sqrt z)=0$ implies $z=P_q^2$;
\item[(ii)] if $\Im z=-2\Gamma_q$, then $|F_q(\sqrt z)|\ge c/K_q$ and $|F_q(-\sqrt z)|\ge c/K_q$.
\end{enumerate}
\end{lemma}
\begin{proof}
Write $p=\sqrt z$. Since $L_q/K_q\to\sin(ap)$ locally uniformly and $L_q(0)=0$, Cauchy's integral formula gives $F_q(p)/K_q=L_q(p)/(pK_q)\to\sin(ap)/p$ locally uniformly; near $p=0$ the limit is close to $a$, so for some $\rho_0>0$ we have $|F_q(\pm p)|\ge aK_q/2$ when $|p|\le\rho_0$. For the remaining $z$ in the strip, $\arg z\in[-\pi/2,0]$ and $|\Im z|\le2\Gamma_q$, so $p$ lies within $C_1/K_q^2$ of the real segment $[\rho_0/2,\sqrt M+1]$. Only finitely many positive multiples of $p_1$ meet a fixed neighbourhood of this segment. Choose $r>0$ so small that $|a\cos(ap)-a(-1)^k|<a/4$ in each relevant disc and the discs $\mathcal D_k$ of radius $r$ about $kp_1$, $k\ge1$, are disjoint and avoid $[0,\rho_0/2]$. Off these discs $|\sin(ap)|$ is bounded below, so $|F_q(\pm p)|\ge mK_q$ for some $m>0$ and large $q$.

Inside $\mathcal D_k$, Hurwitz's theorem gives a unique simple zero $P^{(k)}_q$ of $L_q$, and the proof of Theorem~\ref{thm:abstract-width}(iii), with $p_1$ replaced by $kp_1$ and $\cos(akp_1)=(-1)^k$, gives $K_q^2\Im P_q^{(k)}\to-(kp_1)^2/a$. Hence $K_q^2\Im(P_q^{(k)})^2\to-2k^3p_1^3/a$, whereas $K_q^2\cdot2\Gamma_q\to8p_1^3/a$. For $k=1$ this gives $(P^{(1)}_q)^2=P_q^2$, with imaginary part $-\Gamma_q/2$. For $k\ge2$, $2k^3\ge16>8$, so $(P_q^{(k)})^2$ lies below the strip, at distance at least $c_2/K_q^2$ from its lower edge. This proves the first part of (i).

On the lower edge, the distance from $z$ to every $(P^{(k)}_q)^2$ is at least $c_3/K_q^2$; for $k=1$ it is at least $\tfrac32\Gamma_q$. Therefore $|p-P^{(k)}_q|\ge c_4/K_q^2$. The secant representation \eqref{eq:secant} gives $|L_q(p)|=|p-P_q^{(k)}|\,|(L_q(p)-L_q(P_q^{(k)}))/(p-P_q^{(k)})|\ge c_4K_q^{-2}\cdot\tfrac a2K_q$ uniformly on $\mathcal D_k$, so $|F_q(p)|\ge c/K_q$.

For the opposite factor, reality of the potential gives $F_q(-\bar p)=\overline{F_q(p)}$, hence $|F_q(-p)|=|F_q(\bar p)|$, where $\bar p$ lies in the closed upper half-plane. By Lemma~\ref{lem:jost-bounds}, $F_q(\bar p)\ne0$. Since every zero $P_q^{(k)}$ lies at distance at least $|\Im P_q^{(k)}|\ge c_5/K_q^2$ below the real axis, the same secant estimate gives $|F_q(\bar p)|\ge c/K_q$ throughout the strip. This proves the rest of (i) and (ii); see \src{MovingLow}{compact_strip}.
\end{proof}

\subsection{The spectral representation}
\begin{proposition}[Green representation of the exact evolution]\label{prop:green-rep}
For all sufficiently large $q$, both preparations, every $t\in\R$ and almost every $x\in(0,a)$,
\[
 u_q(t,x)=\int_0^\infty\e^{-\ii Et}\sqrt E\,B_q(x,E)\,\dd E,
\]
where the integral converges absolutely and uniformly in $x\in[0,a]$.
\end{proposition}
\begin{proof}
Fix $q$ so large that the results of Section~\ref{sec:preparations} hold, and write $\psi=\psi_q$. The potential $V_q$ is nonnegative, bounded and zero beyond $b$, and $F_q(0)>0$ by Lemma~\ref{lem:jost-bounds}. By the boundary-value paragraph of Section~\ref{sec:setting}, the kernel $G_q(p;x,y)$ of $H_q$ is therefore continuous on $\{\Im p\ge0\}\times[0,\infty)^2$. For $\Im p\ge0$, $|p|\le M$, $x\in[0,a]$ and $y\ge0$ it is bounded by a constant $C_M$, because $|f_q(p,y)|=\e^{-(y-b)\Im p}\le1$ for $y\ge b$ and the remaining factors are continuous on compact sets. Both preparations are integrable: the box has compact support and the cap has an exponential tail.

\emph{The tail.} The density $\sqrt E\,B_q(x,E)$ is continuous on $[0,a]\times[0,R]$ for every finite $R$. For $E\ge1$ we have $|s_E(x)|\le\min(x,E^{-1/2})$ on the well, and the flux bound of Lemma~\ref{lem:jost-bounds} bounds $|F_q(\sqrt E)F_q(-\sqrt E)|^{-1}$ by a constant depending on $q$. Moreover $|\mathcal J_q(E)|\le C_qE^{-3/2}$. For the boxed mode this follows from
\[
 \mathcal J_q(p^2)=\sqrt{2/a}\,p^{-1}\int_0^a\sin(py)\sin(p_1y)\,\dd y=\frac{\sqrt{2/a}\,p_1\sin(pa)}{p(p_1^2-p^2)} .
\]
For the cap it follows from \eqref{eq:cap-overlap} and $|\Phi_E|\le C_q(1+\sqrt E)$, which Lemma~\ref{lem:comparison} gives because the Cauchy data $s_E(a)=\sin(\sqrt Ea)/\sqrt E$ and $s_E'(a)=\cos(\sqrt Ea)$ are bounded. Hence $\int_R^\infty\sup_{x\in[0,a]}|\sqrt E B_q(x,E)|\,\dd E\le C_qR^{-1/2}$ for $R\ge1$. In particular the integral in the proposition converges absolutely and uniformly in $x\in[0,a]$ and $t\in\R$.

\emph{The representation.} Let $A\subset(0,a)$ be measurable, and let $J_\eta$ be the function of Lemma~\ref{lem:stone} for $H=H_q$, $\phi=\mathbf1_A$ and $\psi$. By Lemma~\ref{lem:resolvent}(ii) and Fubini's theorem,
\[
 J_\eta(E)=\int_A\int_0^\infty\big[G_q(p_+;x,y)-G_q(p_-;x,y)\big]\psi(y)\,\dd y\,\dd x,\qquad p_\pm=p_\pm(E,\eta).
\]
Dominated convergence, with the majorant $C_M|\psi(y)|$, and the convergence of $p_\pm(E,\eta)$ show that $J_\eta\to J_0$ uniformly on compact energy sets. Here $J_0(E)=0$ for $E\le0$, and by Lemma~\ref{lem:jump}, integrated against $\psi$ in $y$, $J_0(E)=2\pi\ii\int_A\sqrt E\,B_q(x,E)\,\dd x$ for $E>0$. The tail bound gives $J_0\in L^1(\R)$. Lemma~\ref{lem:stone} and Fubini's theorem now give
\[
 \langle\mathbf1_A,\e^{-\ii tH_q}\psi\rangle=\int_A\int_0^\infty\e^{-\ii Et}\sqrt E\,B_q(x,E)\,\dd E\,\dd x .
\]
Since $A$ is arbitrary, the two functions of $x$ agree almost everywhere on $(0,a)$. The Green matrix elements, their boundary continuity and the almost-everywhere identification are \src{MovingBoundaryObservation}{scalarJump_eq_observed}, \src{MovingBoundaryKernel}{observed_boundary_continuous} and \src{MovingUnitaryObservation}{well_ae_from_tests}. The tail estimates and the representation for both normalized states are \src{PaperEvolution}{boxed_uniform_energy}, \src{PaperEvolution}{capped_uniform_energy}, \src{PaperEvolutionSupplement}{boxed_spectral_representation} and \src{PaperEvolutionSupplement}{capped_spectral_representation}.
\end{proof}

\subsection{Shifting the contour}
\begin{lemma}[The horizontal line]\label{lem:bottom}
For all sufficiently large $q$ and both preparations,
\[
 \sup_{x\in[0,a]}\int_0^\infty\big|\sqrt z\,B_q(x,z)\big|_{\,z=E-2\ii\Gamma_q}\,\dd E\le K_q^8 .
\]
\end{lemma}
\begin{proof}
Set $\delta=2\Gamma_q$, $z=E-\ii\delta$ and $p=\sqrt z$. Lemmas~\ref{lem:high-strip} and~\ref{lem:compact-strip} give the common bound $|F_q(\pm p)|^{-1}\le K_q^2$ for $E\ge0$ and large $q$. Fix $R>\max(1,2p_1^2+2)$ large enough for the boxed overlap estimate, and let $m_R(E)=1$ on $[0,R]$ and $m_R(E)=E^{-3/2}$ on $(R,\infty)$. The free-well formulas give $|s_z(x)|+|p s_z(x)|\le C$ uniformly on the well, and the boxed overlap satisfies $|\mathcal J_q(z)|\le C m_R(E)$. Thus the boxed integrand is at most $C' K_q^4 m_R(E)$.

For the cap write $Y=s_z(b)$, $D=s'_z(b)$ and $F_\pm=D\mp\ii pY$. For any well value $u=s_z(x)$ the Robin pairing has the exact form
\[
 \frac{pu(h_qY+D)}{F_+F_-}
 =\frac12\left(\frac{pu-\ii h_q u}{F_+}
                     +\frac{pu+\ii h_q u}{F_-}\right).
\]
With $W_q=(h_q^2+e_q)y(b)/\lVert\tilde\psi_q\rVert=q^2v_cy(b)/\lVert\tilde\psi_q\rVert$, the normalized overlap in \eqref{eq:cap-overlap} has numerator $W_q(h_qY+D)$. Since $y(b)K_q^{\rm cap}\to1$ with $K_q^{\rm cap}\ge K_q$, $\norm{\tilde\psi_q}\to\sqrt{a/2}/p_1$ (Lemma~\ref{lem:cap-mass}) and $h_q\le q\sqrt{v_c}$, we have $|W_q|(1+h_q)\le Cq^3/K_q$. Moreover $q^3/K_q^2\to0$, since $\log K_q/q\to\int_0^d\sqrt U>0$ by Proposition~\ref{prop:action-K}; hence $|W_q|(1+h_q)\le K_q$ eventually. On the horizontal line $|e_q-z|\ge\delta$ and $|h_q^2+z|\ge h_q^2+E\ge1$, while for $E>R$ also $|e_q-z|\ge E-e_q\ge E/2$ and $|h_q^2+z|\ge E$, because $e_q<p_1^2$. Since $E^{-2}\le E^{-3/2}$ for $E\ge1$, this gives
\[
 |(e_q-z)(h_q^2+z)|^{-1}\le (2+\delta^{-1})m_R(E),\qquad
 2+\delta^{-1}\le K_q^3,
\]
the second inequality for large $q$ because $K_q^2\Gamma_q\to c_*$. In the pairing identity, $|(p\mp\ii h_q)u|\le|pu|+h_q|u|\le C(1+h_q)$ and $|F_\pm|^{-1}\le K_q^2$. The cap integrand is therefore at most $C'|W_q|(1+h_q)K_q^5m_R(E)\le C'K_q^6m_R(E)$. Since $\int_0^\infty m_R=R+2R^{-1/2}$, integration and $K_q\to\infty$ give the asserted bound for both states. The pairing and bounds are \src{MovingBottom}{robin_cancel}, \src{MovingBottomSlab}{cap_denominator}, \src{MovingBottomApply}{capWeight_eventually}, \src{MovingBottomResult}{bottom_box} and \src{MovingBottomResult}{bottom_cap}.
\end{proof}

\begin{proposition}[Contour decomposition]\label{prop:decomposition}
For all sufficiently large $q$, all $t\ge0$ and $0\le x\le a$,
\[
 \int_0^\infty\e^{-\ii Et}\sqrt E\,B_q(x,E)\,\dd E=\e^{-\ii P_q^2 t}R_q(x)+V_q(t,x)+H_q^{\rm hor}(t,x),
\]
where
\[
 V_q(t,x)=\e^{-3\pi\ii/4}\int_0^{2\Gamma_q}\e^{-st}\sqrt{s}\,B_q(x,-\ii s)\,\dd s,\qquad |H_q^{\rm hor}(t,x)|\le K_q^8\,\e^{-2\Gamma_qt}.
\]
\end{proposition}
\begin{proof}
The function $z\mapsto\sqrt z\,B_q(x,z)$ is meromorphic on the open strip $\{\Re z>0,\ -2\Gamma_q<\Im z<0\}$ and continuous up to its boundary except at its poles. Indeed, $s_z(x)$ is entire. The boxed transform is entire, and for the cap the decaying exterior makes $\mathcal J_q$ holomorphic on a neighbourhood of the strip: there $|\Im\sqrt z|<h_q$ once $q$ is large. The product $F_q(\sqrt z)F_q(-\sqrt z)$ is an even function of $\sqrt z$, hence entire in $z$. By Lemmas~\ref{lem:high-strip} and~\ref{lem:compact-strip} its only zero in the closed strip is the simple zero $P_q^2$. On the positive axis the function coincides with the density of Proposition~\ref{prop:green-rep}. The branch point at zero lies on the boundary. A quarter-circle indentation of radius $\varepsilon$ contributes $O_q(\varepsilon^{3/2})$ since $B_q$ is bounded there. Apply the residue theorem \cite[Section~V.2]{Conway} to the rectangle with vertices $0,R,R-2\ii\Gamma_q,-2\ii\Gamma_q$, as in the proof of Lemma~\ref{lem:strip}. The right vertical side tends to zero as $R\to\infty$ by Lemma~\ref{lem:high-strip} and the source decay. The left side produces $V_q$, using $\sqrt{-\ii s}=\e^{-\pi\ii/4}\sqrt s$. The lower side is $H^{\rm hor}_q$, which is bounded by Lemma~\ref{lem:bottom} since $|\e^{-\ii(E-2\ii\Gamma_q)t}|=\e^{-2\Gamma_qt}$.

The clockwise residue at $P_q^2$ is $-2\pi\ii$ times the residue of $\e^{-\ii zt}\sqrt zB_q(x,z)$. Since $F_q(\sqrt z)=F_q'(P_q)(z-P_q^2)/(2P_q)+O((z-P_q^2)^2)$, this residue equals
\[
 \e^{-\ii P_q^2t}\,\frac{2P_q^2\,s_{P_q^2}(x)\,\mathcal J_q(P_q^2)}{\pi F_q'(P_q)F_q(-P_q)} .
\] The Wronskian of $f_q(\pm P_q,\cdot)$, evaluated at the wall where $f_q(P_q,0)=0$, gives $H^{\rm out}_qF_q(-P_q)=2\ii P_q$. The pole term is therefore $\e^{-\ii P_q^2t}R_q$ with $R_q$ as in \eqref{eq:pole-factor}. Verified in \src{MovingStrip}{boxed_exact_moving_cut} and \src{PaperEvolution}{capped_closed_well_contour}. The horizontal integral estimate is \src{MovingContour}{norm_horizontal_le}.
\end{proof}

\subsection{The moving threshold cut}
\begin{lemma}\label{lem:moving-vertical}
Uniformly for $x\in[0,a]$ and $\Gamma_qt\ge8S_q$,
\[
 K_q^2\big|t^{3/2}V_q(t,x)-D_q(x)\big|\longrightarrow0 .
\]
\end{lemma}
\begin{proof}
First, $K_q^2B_q(x,z)\to x_*j_0/(\pi a^2)$ when $q\to\infty$, $x\to x_*$ and $z\to0$, where $j_0=\sqrt{2a}/p_1$. Indeed $s_z(x)\to x_*$, and $F_q(\pm\sqrt z)/K_q\to a$ by the locally uniform convergence of $F_q(p)/K_q$ to $\sin(ap)/p$ (proof of Lemma~\ref{lem:compact-strip}). Also $\mathcal J_q(z)\to j_0$: for the boxed mode by continuity, and for the cap by Proposition~\ref{prop:overlaps}. In particular $K_q^2|B_q(x,z)|\le C$ for $x\in[0,a]$, $|z|\le2\Gamma_q$ and large $q$.

Substituting $v=st$,
\[
 t^{3/2}V_q(t,x)=\e^{-3\pi\ii/4}\int_0^{2\Gamma_qt}\e^{-v}\sqrt v\,B_q(x,-\ii v/t)\,\dd v,
\]
with $2\Gamma_qt\ge16S_q\to\infty$ and $|v/t|\le2\Gamma_q\to0$ on the range of integration. Suppose the claim fails. Then there are $\varepsilon>0$ and sequences $q_j\to\infty$, $x_j\in[0,a]$, $t_j$ with $\Gamma_{q_j}t_j\ge8S_{q_j}$, along which the quantity exceeds $\varepsilon$. Passing to a subsequence, $x_j\to x_*$. By dominated convergence, with majorant $C\e^{-v}\sqrt v$, both $K^2t^{3/2}V$ and $K^2D$ converge to $\e^{-3\pi\ii/4}(\sqrt\pi/2)x_*j_0/(\pi a^2)$, a contradiction. Verified in \src{MovingVertical}{moving_vertical_box} and \src{MovingVertical}{moving_vertical_cap}.
\end{proof}

\subsection{Proof of Theorem~\ref{thm:unitary-window}}
\emph{Relative errors.} By Propositions~\ref{prop:green-rep} and~\ref{prop:decomposition}, for $t\ge0$ and almost every $x\in(0,a)$,
\[
 u_q(t,x)-M_q(t,x)=\big(V_q(t,x)-t^{-3/2}D_q(x)\big)+H^{\rm hor}_q(t,x).
\]
From $d_q/\Gamma_q\to c_a$ and $K_q^2\Gamma_q\to c_*$ we get $d_q^{-1}\le C_0K_q^2$ for large $q$. Lemma~\ref{lem:moving-vertical} gives $\sup_x|t^{3/2}V_q-D_q|/d_q\to0$, uniformly for $\Gamma_qt\ge8S_q$. On $I_q$ we have $1\le t\le C_1S_qK_q^2$, since $\Gamma_q\ge c_*/(2K_q^2)$ eventually, and $K_q^{14}\le\e^{15S_q}$ eventually, since $\log K_q/S_q\to1$. Hence, with $S_q,K_q\ge1$,
\[
 \frac{t^{3/2}|H_q^{\rm hor}(t,x)|}{d_q}\le C_0K_q^{10}t^{3/2}\e^{-2\Gamma_qt}
 \le C_0C_1^2S_q^2K_q^{14}\e^{-16S_q}
 \le C_0C_1^2S_q^2\e^{-S_q}.
\]
Combining both estimates with $\norm{f}_{L^2(0,a)}\le\sqrt a\norm{f}_\infty$ proves the first assertion in (ii) and the first assertion in (i).

\emph{The probability.} Write $M_q(t,x)=\gamma\,m_{P_q}(x)+\epsilon\,x$ with complex $\gamma,\epsilon$ depending on $q,t$. The Gram matrix of $m_p$ and $x$ in $L^2(0,a)$ is Hermitian, continuous in $p$, and positive definite at $p=p_1$, since $\sin(p_1x)$ and $x$ are linearly independent. Its smallest eigenvalue is therefore at least some $2c_0>0$ for $p$ near $p_1$, and $\norm{\gamma m_{P_q}+\epsilon x}^2\ge2c_0(|\gamma|^2+|\epsilon|^2)\ge c_0\max(|\gamma|,|\epsilon|)^2$ for all large $q$ (\src{MovingProbability}{coercive}). Since $|\epsilon|\norm{x}=d_qt^{-3/2}>0$, $\norm{M_q(t)}$ is bounded below by a fixed multiple of the threshold envelope, independently of the relative phase. This proves the rest of (i), and the first assertion of (ii) gives $\eta_q:=\sup_{I_q}\norm{u_q-M_q}/\norm{M_q}\to0$. Since $|\norm{u}^2-\norm{M}^2|\le\norm{u-M}(2\norm M+\norm{u-M})$, the relative error in the well probability is at most $2\eta_q+\eta_q^2$. The complex interference term in $\norm{M_q}^2$ is retained.

\emph{The crossing.} By Theorem~\ref{thm:profile} and by Proposition~\ref{prop:overlaps}, $\log(A_q/d_q)/S_q\to2$ and $\log(1/\Gamma_q)/S_q\to2$. Theorem~\ref{thm:action} gives the unique late solution and $X_q/S_q\to10$, and $S_{R,q}/S_q\to1$ gives the second limit. Since $10\in(8,12)$, eventually $8S_q\le X_q\le12S_q$, which is $X_q/\Gamma_q\in I_q$.\qed

\begin{remark}[Fixed height]\label{rem:fixed}
For the box, fix any $q$. For the cap, fix a height on the positive matched branch; this includes every sufficiently large $q$. At each such fixed height the same objects give $t^{3/2}u_q(t)\to D_q$ strongly in $L^2(0,a)$ as $t\to\infty$, with $D_q(x)\ne0$ for $0<x<a$. At fixed height the high-energy bounds and compactness of the remaining positive-energy segment give some zero-free depth $\delta_q>0$ (\src{ProfileActionRay}{axis_strip}). At large heights one may also use the shallow strip of Lemmas~\ref{lem:high-strip} and~\ref{lem:compact-strip}, with depth strictly smaller than $\Gamma_q/2$. Lemma~\ref{lem:strip} then applies to the density with the majorant obtained in the proof of Proposition~\ref{prop:green-rep}, uniformly in $x\in[0,a]$. The Green-representation limits are \src{ProfileActionL2}{source_strong_L2}, \src{ProfileStrongResult}{boxedGreenEvolution_strong} and \src{ProfileStrongResult}{capped_ground_strong}. Their exact-unitary forms are \src{PaperEvolution}{boxed_unitary_strong} and \src{PaperEvolution}{matched_unitary_strong}. Nonvanishing for each positive matched cap follows from the Robin pairing at zero energy, as proved in \src{PaperEvolution}{matched_lead_ne_zero}.
\end{remark}

\section{Application A. The square barrier}\label{sec:square}
\subsection{The model}
In \cite[Appendix~A]{FMT} a particle on the half-line $x>0$ is held by a hard wall at $x=0$ and a rectangular barrier of height $V_0$ on $a<x<b$. The potential vanishes in the well $(0,a)$ and beyond $b$, and the particle starts in the first mode of the well. In units $\hbar=2m=1$ this is the operator $H_q$ of Section~\ref{sec:profile} with $U\equiv1$, $d=b-a$ and $q^2=V_0$. The twilight time is estimated in \cite{FMT} by equating the exponential envelope of the first resonance with the $t^{-3/2}$ envelope of the threshold contribution, under a thick-barrier condition. We test this estimate in the family with fixed well and barrier widths and increasing barrier height, $q\to\infty$ at fixed $a$ and $d$, and compare our results with it below.

\begin{corollary}\label{cor:square}
For $U\equiv1$,
\[
 S_q=qd,\qquad c_q(x)=\cosh(qx),\qquad K_q=q\sinh(qd),\qquad F_q(0)=\cosh(qd)+aq\sinh(qd),
\]
and $\Gamma_q\sim16p_1^3a^{-1}q^{-2}\e^{-2qd}$. For the boxed and the capped preparation the late crossing satisfies $X_q/(qd)\to10$, and all conclusions of Theorem~\ref{thm:unitary-window} hold with $I_q=\{8qd\le\Gamma_qt\le12qd\}$.
\end{corollary}
\begin{proof}
At zero energy $c''=q^2c$ with $c(0)=1$, $c'(0)=0$, so $c_q=\cosh(qx)$ and $K_q=q\sinh(qd)$; the Dirichlet column is $\sinh(qx)/q$, and Lemma~\ref{lem:jost-bounds} gives $F_q(0)=aK_q+\cosh(qd)$. Since $K_q^2\sim q^2\e^{2qd}/4$, Theorem~\ref{thm:profile} gives the width. The remaining assertions are Theorems~\ref{thm:profile} and~\ref{thm:unitary-window}. The explicit columns and width constant are \src{PaperOffsetSquare}{zero_columns}, \src{PaperOffsetSquare}{square_transfer} and \src{PaperOffsetSquare}{width_prefactor}. The specialization of the evolution theorem is in \texttt{verification/SquareWindow.lean}.
\end{proof}

\subsection{Comparison with the leading estimate of \texorpdfstring{\cite{FMT}}{[FMT]}}
For the solution equal to $\sin(px)$ in the well, write its continuation beyond the barrier as $\tfrac12\big(\mathcal C(p)\e^{\ii p(x-b)}+\mathcal D(p)\e^{-\ii p(x-b)}\big)$. Matching at $x=b$ gives
\[
 \mathcal C=Y_q-\ii Z_q/p,\qquad \mathcal D=Y_q+\ii Z_q/p=\ii L_q/p .
\]
With the exit normalization of Section~\ref{sec:setting}, $F_q(p)=Z_q/p-\ii Y_q$, and $Y_q,Z_q$ are odd in $p$. Hence these expressions extend across $p=0$ as $\mathcal C(p)=-\ii F_q(-p)$ and $\mathcal D(p)=\ii F_q(p)$ (\src{PaperSquareMatching}{match_exit}). Thus $\mathcal C(0)\mathcal D(0)=F_q(0)^2$ (\src{PaperOffsetSquare}{exterior_threshold_product}). At $p=P_q$ the outgoing condition gives $Z_q=\ii P_qY_q$, hence $\mathcal C=2Y_q$. On the energy branch with $\sqrt{P_q^2}=P_q$,
\[
 \left.\partial_E\mathcal D(\sqrt E)\right|_{E=P_q^2}
   =\frac{\ii F'_q(P_q)}{2P_q}=\frac{\ii L_q'(P_q)}{2P_q^2}.
\]
Here $F_q=L_q/p$ near $P_q$ and $L_q(P_q)=0$. Consequently $K_qY_q(P_q)\to p_1$ and $L_q'(P_q)/K_q\to-a$ give $\mathcal C(P_q)\left.\partial_E\mathcal D(\sqrt E)\right|_{P_q^2}\to-\ii a/p_1$ (\src{PaperSquareMatching}{incoming_energy_derivative}, \src{PaperSquareMatching}{matched_pole_product}).

The threshold factor $F_q(0)^{-2}$ is asymptotic to $4a^{-2}q^{-2}\e^{-2qd}$ (\src{PaperSquareMatching}{inverse_threshold_prefactor}). For either normalized preparation, the pole amplitude tends to one and $d_q/\Gamma_q\to c_a$ by Proposition~\ref{prop:overlaps}. Multiplying by the width prefactor gives
\[
 \frac{d_q}{A_q}\,q^2\e^{2qd}\longrightarrow
 c_a\,\frac{16p_1^3}{a}=\frac{4a}{\pi\sqrt{6\pi}}.
\]
This limit is \src{PaperSquareMatching}{prepared_ratio_prefactor}.
In these fixed units one can therefore take $T=qd+\log q$ in Corollary~\ref{cor:matching} and a prefactor tending to $4a/(\pi\sqrt{6\pi})$. It follows that $T/S_q\to1$ and $X_q/S_q\to10$. Treating the amplitude ratio as subexponential corresponds to $T/S\to0$, and Corollary~\ref{cor:matching} then gives $X/S\to6$. In \cite[Appendix~A]{FMT} the crossing condition is first written with the ratio $|\mathcal C\,\partial_E\mathcal D|/|\mathcal C(0)\mathcal D(0)|$ included. The coefficient $6$ appears in the closed formula for the twilight time derived from it, where only the exponential scale of $\Gamma_q$ is kept and this ratio is treated as subexponential. By the limits above, the numerator of this ratio tends to $a/p_1$, which is finite and nonzero, while the denominator is $F_q(0)^2$. So the ratio is of order $q^{-2}\e^{-2qd}$ and is not subexponential: its logarithm is of order $S_q=qd$, and keeping it changes the coefficient to $10$. The estimate of \cite[Appendix~A]{FMT} is written for a pointwise propagator kernel, whereas the prefactor $4a/(\pi\sqrt{6\pi})$ above belongs to the normalized well amplitude. The comparison therefore concerns the exponential order of the ratio, which determines the coefficient.

The inverse on the lower real branch is characterized in \src{PaperOffsetSquare}{lambert_lower_characterization}. The late solution of \eqref{eq:crossing} can also be written with the lower real branch $W_{-1}$ of the Lambert function \cite{CGHJK}. Indeed $H(X)=D$ is equivalent to $(-X/3)\e^{-X/3}=-\tfrac13\e^{-D/3}$, so
\[
 X_q=-3\,W_{-1}\Big(-\tfrac13\Gamma_q\Big(\frac{d_q}{A_q}\Big)^{2/3}\Big),
\]
and the logarithm of the absolute value of the argument is $-\tfrac{10}3S_q+o(S_q)$ (\src{PaperSquareMatching}{lambert_argument}, \src{PaperSquareMatching}{lambert_log_scale}).

\subsection{Physical units}
Restore $\hbar$ and the mass $m$. Let $\Gamma_0=-2\Im E_{\rm pole}/\hbar$ be the decay rate of the first resonance, $X=\Gamma_0t$, and $S_{\rm th}=\kappa_{\rm th}(b-a)/\hbar$ with $\kappa_{\rm th}=\sqrt{2mV_0}$. For the first mode in the fixed-width, high-barrier family, $\kappa_R=\sqrt{2m(V_0-\Re E_{\rm pole})}$ satisfies $\kappa_R/\kappa_{\rm th}=\sqrt{q^2-\Re(P_q^2)}/q\to1$ with $q=\kappa_{\rm th}/\hbar$, since $P_q\to p_1$ (\src{PaperSquareMatching}{resonance_momentum_ratio}). Corollary~\ref{cor:square} then reads
\begin{equation}\label{eq:square-physical}
 t_\times\sim\frac{10\,\kappa_{\rm th}(b-a)}{\hbar\,\Gamma_0}
            \sim\frac{10\,\kappa_R(b-a)}{\hbar\,\Gamma_0}.
\end{equation}
The unit conversion in \eqref{eq:square-physical} is \src{PaperOffsetSquare}{physical_time_conversion}. If an energy width $\Gamma_E=\hbar\Gamma_0$ is used instead, the lifetime count is $X=\Gamma_Et/\hbar$.

\section{Application B. A rectangular barrier with an exterior offset}
\label{sec:offset}
\subsection{The model}
In \cite[Appendix~B]{FMT} the potential beyond the barrier lies below the floor of the well. We scale the well length to one and use the Hamiltonian $-\partial_x^2+V$ on $(0,\infty)$ with a Dirichlet condition at zero. The well is $(0,1)$, the barrier is $(1,1+L)$, and the exterior is $(1+L,\infty)$; the potential takes the values $0$, $q^2$ and $-s^2$ there, with $L>0$ and $s\ge0$ fixed. Put
\[
 \beta=\sqrt{q^2+s^2},\qquad w=E+s^2 .
\]
The exterior momentum is $\sqrt w$, so the continuous spectrum starts at $w=0$, that is $E=-s^2$, below the floor of the well when $s>0$. In \cite[Appendix~B]{FMT} the energy integral starts at the floor of the well, $E=0$. For $s>0$ this omits the interval $-s^2<E<0$, whose endpoint produces the oscillating $t^{-3/2}$ term of Proposition~\ref{prop:Bendpoint}. The late-time comparison there is made with a $t^{-2}$ term, which leads to the coefficient $8$ for the fixed-width family. Theorem~\ref{thm:Bcross} shows that the coefficient is $10$.

We use two preparations. The first is the boxed state $\psi_b(x)=\sqrt2\sin(\pi x)\mathbf{1}_{(0,1)}(x)$. For the second, continue the plateau $q^2$ from $x=1$ to infinity before the barrier is opened. Let $\psi_c$ be the normalized lowest bound state of this capped problem, for all sufficiently large $q$. It is $N^{-1}\sin(\alpha x)$ on $(0,1)$ and $N^{-1}\sin\alpha\,\e^{-H(x-1)}$ for $x\ge1$, where
\[
 \alpha\cot\alpha=-H,\qquad H^2=q^2-\alpha^2,\qquad \tfrac\pi2<\alpha<\pi,\qquad N^2=\int_0^1\sin^2(\alpha x)\,\dd x+\frac{\sin^2\alpha}{2H}.
\]
For $q>\pi$, the matching condition on $(\pi/2,\pi)$ is equivalent to $\sin\alpha=\alpha/q$. Indeed, squaring $\alpha\cos\alpha=-H\sin\alpha$ and using $H^2=q^2-\alpha^2$ gives this identity, with the signs fixed by the interval. Equivalently, $\alpha+\arcsin(\alpha/q)=\pi$. The left side increases strictly, so there is a unique root and $\alpha\to\pi$ as $q\to\infty$ (\src{PaperOffsetSupplement}{cap_matching_unique}). The matching condition makes the sine and exponential pieces and their first derivatives agree at $x=1$. The normalized solution is positive on $(0,\infty)$. The proof of Proposition~\ref{prop:cap-ground}, which uses only the positivity of the eigenfunction, gives the lower bound $\alpha^2$ for the Rayleigh quotient on $H^1_0(0,\infty)$. The displayed preparation attains this bound and is an eigenvector of the self-adjoint capped Hamiltonian (\src{PaperOffsetSupplement}{cap_ground_realization}).

\subsection{The threshold}
Write $u_w$ for the regular solution at energy $w$ and $(\mathcal U(w),\mathcal D(w))$ for its value and derivative at $1+L$. On the well, $u_w(x)=\sin(kx)/k$ with $k=\sqrt{w-s^2}$; across the barrier, with $\kappa=\sqrt{\beta^2-w}$,
\begin{equation}\label{eq:offset-transfer}
 \begin{pmatrix}\mathcal U\\ \mathcal D\end{pmatrix}=\begin{pmatrix}\cosh\kappa L&\sinh(\kappa L)/\kappa\\ \kappa\sinh\kappa L&\cosh\kappa L\end{pmatrix}\begin{pmatrix}\sin k/k\\ \cos k\end{pmatrix}.
\end{equation}
Matching the outgoing and incoming logarithmic derivatives $\pm\ii\sqrt w$ at $1+L$ shows that the two Jost factors are $\mathcal D\mp\ii\sqrt w\,\mathcal U$; their product is $\Delta(w)=\mathcal D(w)^2+w\,\mathcal U(w)^2$. At $w=0$, $k=\ii s$ and $u_0(x)=h_s(x)$ on the well, where $h_s(x)=\sinh(sx)/s$ for $s>0$ and $h_0(x)=x$, and
\[
 K_0:=\mathcal D(0)=\beta\sinh(\beta L)h_s(1)+\cosh(\beta L)\cosh s>0,\qquad \Delta(0)=K_0^2 .
\]
Beyond the barrier $u_0$ is affine, $u_0(x)=\mathcal U(0)+K_0(x-1-L)$.

\begin{lemma}\label{lem:offset-basic}
\emph{(i) Jump.} For $w>0$ and $x,y\ge0$ the outgoing and incoming Green kernels satisfy
\[
 \frac{G_+(w;x,y)-G_-(w;x,y)}{2\pi\ii}=\sqrt w\,\frac{u_w(x)u_w(y)}{\pi\Delta(w)} .
\]
This includes $0<w<s^2$, where the well momentum $k$ is imaginary.

\emph{(ii) No real zeros.} $\Delta(w)\ne0$ for $w\ge0$.

\emph{(iii) Capped overlap.} The capped overlap with the zero-energy regular solution is
\[
 NJ_c:=\int_0^\infty u_0\,(N\psi_c)\,\dd x=\frac{\beta^2\sin\alpha\,\e^{-HL}}{\alpha^2+s^2}\Big(\frac{\mathcal U(0)}H+\frac{K_0}{H^2}\Big)>0.
\]
For $w=p^2$ with $|\Im p|<H$, the normalized overlap $I_c(w)=\int_0^\infty u_w\psi_c\,\dd x$ converges absolutely and satisfies
\[
 (\alpha^2+s^2-w)(H^2+w)\,N I_c(w)=\beta^2\sin\alpha\,\e^{-HL}\big(H\mathcal U(w)+\mathcal D(w)\big).
\]
The finite-interval pairing plus the rational exterior term below continues $I_c$ meromorphically in $w$. The displayed identity holds for this continuation away from $w=-H^2$.
\end{lemma}
\begin{proof}
(i) The proof of Lemma~\ref{lem:jump} applies verbatim, with the exterior plane waves $\e^{\pm\ii\sqrt w(x-1-L)}$; it uses only that the exterior momentum $\sqrt w$ is real and nonzero. (ii) At $w>0$, a zero of $\Delta$ would require $\mathcal U(w)=\mathcal D(w)=0$, contrary to uniqueness for the Cauchy problem; at $w=0$, $\Delta(0)=K_0^2>0$ (\src{SquareAxis}{delta_pos_real}). (iii) Let $y=N\psi_c$, which solves $-y''+V^{\rm cap}y=\alpha^2y$, and note that $u_w$ solves $-u''+Vu=(w-s^2)u$ in the original energy variable. Since $V=V^{\rm cap}$ on $(0,1+L)$ and $V-V^{\rm cap}=-\beta^2$ beyond, Lagrange's identity on $(0,\infty)$ gives
\[
 (\alpha^2+s^2-w)\int_0^\infty u_wy\,\dd x=\beta^2\int_{1+L}^\infty u_wy\,\dd x ;
\]
the boundary terms vanish at $0$ by the Dirichlet condition. At infinity the regular solution and its derivative grow at most as $C(1+x)\exp(|\Im p|x)$, while $y$ and $y'$ decay as $\exp(-Hx)$. Beyond $1+L$, $y=\sin\alpha\,\e^{-HL}\e^{-H(x-1-L)}$, and the elementary Laplace integrals of $\cos$, $\sin$ and affine functions give $\int_{1+L}^\infty u_wy\,\dd x=\sin\alpha\,\e^{-HL}(H\mathcal U(w)+\mathcal D(w))/(H^2+w)$, and at $w=0$ the stated value. Positivity follows from $\mathcal U(0),K_0>0$. Verified in \src{PaperOffsetSpectral}{matched_green_jump}, \src{SquareCapped}{capFullOverlap_eq}, \src{CapSpectrumProjection}{capSpectrum_spatial}, \src{CapSpectrumIdentity}{capSpectrum_identity} and \src{CapDoubleGreen}{cap_double_green_positive}.
\end{proof}

\begin{lemma}[High energies]\label{lem:offset-high}
There are $R_0,C$ such that for $\Re w\ge R_0$ and $|\Im w|\le1$
\[
 |\Delta(w)|\ge\tfrac12,\qquad |\sqrt w\,I_b(w)^2|+|\sqrt w\,I_c(w)^2|+|\sqrt w\,u_w(x)I_c(w)|\le C(\Re w)^{-2}\quad(0\le x\le1),
\]
where $I_b(w)=\int_0^1u_w\psi_b\,\dd x$.
\end{lemma}
\begin{proof}
For large $\Re w$ with $|\Im w|\le1$, put $\lambda=\sqrt{w-\beta^2}$. The three momenta $k,\lambda,\sqrt w$ differ by $O(|w|^{-1/2})$ and have imaginary parts $O(|w|^{-1/2})$. Since $\kappa^2=-\lambda^2$, the principal roots satisfy $\kappa=-\ii\lambda$ for $\Im w>0$ and $\kappa=\ii\lambda$ for $\Im w<0$. The combinations $\cosh(\kappa L)$, $\sinh(\kappa L)/\kappa$ and $\kappa\sinh(\kappa L)$ are even in $\kappa$, so on both sides of the real axis the entries of \eqref{eq:offset-transfer} satisfy $\cosh\kappa L=\cos\lambda L$, $\sinh(\kappa L)/\kappa=\sin(\lambda L)/\lambda$ and $\kappa\sinh\kappa L=-\lambda\sin\lambda L$. Hence $\sqrt w\,\mathcal U=\sin(k+\lambda L)+O(|w|^{-1/2})$ and $\mathcal D=\cos(k+\lambda L)+O(|w|^{-1/2})$, and therefore $\Delta=1+O(|w|^{-1/2})$. Next, $I_b(w)=\sqrt2\int_0^1\sin(kx)\sin(\pi x)\,\dd x/k=\sqrt2\,\pi\sin k/(k(\pi^2-k^2))=O(|w|^{-3/2})$. By Lemma~\ref{lem:offset-basic}(iii), $|I_c(w)|\le C|H\mathcal U+\mathcal D|/|w|^2=O(|w|^{-2})$, and $|u_w(x)|=O(|w|^{-1/2})$ on the well. Verified in \src{SquareHigh}{high_strip_control} and \src{PaperOffset}{high_energy_numerators}; the latter uses one constant for all $x\in[0,1]$.
\end{proof}

\begin{proposition}[The true threshold]\label{prop:Bendpoint}
Let $\mathcal U_j(t)=\langle\psi_j,\e^{-\ii tH_{\rm open}}\psi_j\rangle$ be the survival amplitude for the opened barrier in the original energy variable, for $j=b,c$. For every fixed $q>0$ in the boxed case, and every sufficiently large fixed $q$ in the capped case,
\[
 \lim_{t\to\infty}t^{3/2}\e^{-\ii s^2t}\,\mathcal U_j(t)
 =\e^{-3\pi\ii/4}\frac{\sqrt\pi}{2\pi}\frac{J_j^2}{K_0^2}\ne0,\qquad J_j=\int_0^\infty u_0\psi_j\,\dd x .
\]
For every fixed $0<x<1$ and all sufficiently large $q$, the evolved capped state has a continuous representative on the well. At $x$ this representative has the same limit with $J_c^2$ replaced by $u_0(x)J_c$, which is also nonzero.
\end{proposition}
\begin{proof}
\emph{Spectral densities.} Put $r=1+L$. In the variable $w=E+s^2$ the open operator becomes $H_{\rm open}+s^2=H_{V_s}$ with $V_s=V+s^2$, which is nonnegative, bounded and zero beyond $r$. Section~\ref{sec:setting} applies with $R=r$. The Jost function is $F_s(p)=\mathcal D(p^2)-\ii p\,\mathcal U(p^2)$, so $F_s(p)F_s(-p)=\Delta(p^2)$ and $F_s(0)=K_0>0$. For $|p|\le M$ with $\Im p\ge0$ and for $x\ge r$, the regular solution satisfies $|u_{p^2}(x)|\le C_M(1+x)\e^{(x-r)\Im p}$, while $|f(p,x)|=\e^{-(x-r)\Im p}$. As in the proof of Proposition~\ref{prop:green-rep}, the kernel $G_s(p;x,y)$ is therefore continuous on $\{\Im p\ge0\}\times[0,\infty)^2$, and bounded by $C_M(1+\min(x,y))$ for $|p|\le M$. Both preparations are integrable against $1+x$; for $\psi_c$ this uses its exponential tail. Let $J_\eta$ be the function of Lemma~\ref{lem:stone} for $H=H_{V_s}$ and $\phi=\psi=\psi_j$. Lemma~\ref{lem:resolvent}(ii), Fubini's theorem and dominated convergence show that $J_\eta\to J_0$ uniformly on compact sets, where $J_0(w)=0$ for $w\le0$ and, by Lemma~\ref{lem:offset-basic}(i), $J_0(w)=2\pi\ii\rho_j(w)$ for $w>0$ with
\[
 \rho_j(w)=\frac{\sqrt w\,I_j(w)^2}{\pi\Delta(w)},\qquad I_j(w)=\int_0^\infty u_w\psi_j\,\dd x .
\]
The density $\rho_j$ is continuous on $[0,\infty)$ by Lemma~\ref{lem:offset-basic}(ii) and integrable by Lemma~\ref{lem:offset-high}. Since $\e^{-\ii tH_{\rm open}}=\e^{\ii s^2t}\e^{-\ii tH_{V_s}}$, Lemma~\ref{lem:stone} gives, for every real $t$,
\[
 \mathcal U_j(t)=\e^{\ii s^2t}\int_0^\infty\e^{-\ii wt}\rho_j(w)\,\dd w .
\]
The same argument with $\phi=\mathbf 1_S$ for measurable $S\subset(0,1)$ and $\psi=\psi_c$, followed by Fubini's theorem, shows that for almost every $x\in(0,1)$
\[
 \big(\e^{-\ii tH_{V_s}}\psi_c\big)(x)=\int_0^\infty\e^{-\ii wt}\,\frac{\sqrt w\,u_w(x)I_c(w)}{\pi\Delta(w)}\,\dd w .
\]
By Lemma~\ref{lem:offset-high} this integral converges absolutely and uniformly for $x\in[0,1]$, so it is continuous in $x$. It is therefore the continuous representative of the evolved state on the well, which is unique because two continuous functions that agree almost everywhere agree everywhere.

\emph{The threshold.} Near $w=0$, $\rho_j(w)=\sqrt w\,D_j(w)$ with $D_j=I_j^2/(\pi\Delta)$ holomorphic: $I_b$ is entire, and $I_c$ is given by the formula of Lemma~\ref{lem:offset-basic}(iii), whose apparent pole at $w=\alpha^2+s^2$ is removable because $u_{\alpha^2+s^2}$ is a multiple of $y$ on $[0,r]$ and thus satisfies $H\,\mathcal U+\mathcal D=0$. Moreover $D_j(0)=J_j^2/(\pi K_0^2)$. Both overlaps are nonzero: $J_b>0$ because $h_s$ and $\sin(\pi x)$ are positive on the open well, and $J_c>0$ by Lemma~\ref{lem:offset-basic}(iii). The entire function $\Delta$ has no zero on $[0,R_0]$ by Lemma~\ref{lem:offset-basic}(ii), hence none on $\{0\le\Re w\le R_0,\ -h\le\Im w\le0\}$ for some $h\in(0,1]$, and by Lemma~\ref{lem:offset-high} it has none for $\Re w\ge R_0$, $|\Im w|\le1$. On the resulting half-strip $\rho_j$ is continuous, holomorphic in the interior and bounded by $C'/(1+(\Re w)^2)$. Lemma~\ref{lem:strip}, in its local form, gives $t^{3/2}\int_0^\infty\e^{-\ii wt}\rho_j(w)\,\dd w\to\e^{-3\pi\ii/4}(\sqrt\pi/2)D_j(0)$, which is the asserted limit. For the point observation the same argument applies to $\sqrt w\,u_w(x)I_c(w)/(\pi\Delta(w))$, whose majorant from Lemma~\ref{lem:offset-high} is uniform in $x\in[0,1]$, and its threshold value contains $u_0(x)=h_s(x)>0$ in place of $J_c$.

The formal development computes the capped resolvent explicitly instead of using Lemma~\ref{lem:resolvent}. It matches $Ay+Cu_w$ on $[0,r]$ to $By+D\,\e^{\ii p(x-r)}$ beyond $r$, with $y=N\psi_c$, $A=(\alpha^2+s^2-w)^{-1}$, $B=-(H^2+w)^{-1}$ and suitable $C,D$ (\src{PaperOffsetCapResolvent}{actual_resolvent}, \src{PaperOffsetCapPair}{physical_scalar}, \src{PaperOffsetRemoval}{scalar_regularized_jump}). The survival representations are \src{PaperOffsetBoxStone}{boxed_unitary_fourier}, \src{PaperOffsetCapStone}{capped_unitary_survival}, \src{PaperOffsetBoxPhysical}{physical_boxed_survival} and \src{PaperOffsetCapPhysical}{physical_capped_survival}, and the energy translation is \src{PaperEnergyTranslation}{offset_unitary}. The point representative and its limit are \src{PaperOffsetCapTestLimit}{tested_boundary}, \src{PaperPointObservation}{well_representative_unique} and \src{PaperOffsetPointPhysical}{physical_capped_point_endpoint}. The threshold limits are \src{SquareGlobal}{full_ground_survival_endpoint}, \src{CapFullEndpoint}{capped_first_full_endpoints}, \src{PaperOffsetBoxPhysical}{physical_boxed_endpoint} and \src{PaperOffsetCapPhysical}{physical_capped_endpoint}.
\end{proof}

\subsection{The pole and the crossing}
\begin{theorem}[Late envelope for the offset barrier]\label{thm:Bcross}
Keep $s$ and $L$ fixed and let $q\to\infty$. The first outgoing branch has well momentum $k_\beta\to\pi$ and width $\Gamma_\beta=-2\Im(k_\beta^2)>0$ for large $q$. For either preparation let $A_j$ be the modulus of its signed energy-pole coefficient and $d_j$ the modulus of its threshold coefficient in Proposition~\ref{prop:Bendpoint}. The equation
\[
 A_j\e^{-X/2}=d_j(\Gamma_\beta/X)^{3/2}
\]
has exactly one solution $X_j>3$ for all sufficiently large $q$, and
\[
 \frac{X_j}{\beta L}\longrightarrow10,\qquad
 \frac{X_j}{S_R}\longrightarrow10,\qquad
 S_R=L\sqrt{q^2-\Re(k_\beta^2)} .
\]
\end{theorem}
\begin{proof}
\emph{Step 1: the pole.} Near $k=\pi$ put $p=\sqrt{k^2+s^2}$ and $K=\sqrt{q^2-k^2}$, with the branches positive on positive real arguments. Backward propagation of the exterior outgoing solution, normalized to one at $1+L$, gives its wall value
\[
 F(k)=\tfrac12(1-\ii p/K)(\cos k+(K/k)\sin k)\e^{KL}
     +\tfrac12(1+\ii p/K)(\cos k-(K/k)\sin k)\e^{-KL}.
\]
For $\sigma=q^{-1}$ and $r=\sqrt{1-\sigma^2k^2}$ we have $K=r/\sigma$. Multiply $F$ by $2\sigma rk\,\e^{-KL}$. The result $\widetilde W(\sigma,\eta,k)$ extends holomorphically in the independent variables $(\sigma,\eta,k)$ near $(0,0,\pi)$, where $\eta=\e^{-2qL}$ on the physical path, because $\e^{-2KL}=\eta\exp(2L\sigma k^2/(1+r))$. Explicitly, since $K=r/\sigma$,
\[
 \widetilde W=(r-\ii\sigma p)(\sigma k\cos k+r\sin k)+\eta\,\e^{2L\sigma k^2/(1+r)}(r+\ii\sigma p)(\sigma k\cos k-r\sin k),
\]
and $\widetilde W(0,0,k)=\sin k$, whose $k$-derivative at $\pi$ is $-1$. Since $\widetilde W$ is continuous in $(\sigma,\eta,k)$ and holomorphic in $k$, $\widetilde W(\sigma,\eta,\cdot)\to\sin k$ uniformly on a closed disc $\mathcal D$ about $\pi$ of radius less than $\pi$, as $(\sigma,\eta)\to(0,0)$. By Hurwitz's theorem \cite[Section~VII.2]{Conway}, for $(\sigma,\eta)$ near $(0,0)$ the function $\widetilde W(\sigma,\eta,\cdot)$ has exactly one zero $k(\sigma,\eta)$ in $\mathcal D$; it is simple, and $k(\sigma,\eta)\to\pi$. The factor $2\sigma rk\,\e^{-KL}$ does not vanish on $\mathcal D$, so on the physical path $\sigma=q^{-1}$, $\eta=\e^{-2qL}$ this zero is a simple zero $k_\beta\to\pi$ of $F$. Step~2 shows $\Im(k_\beta^2)<0$, so it is an outgoing pole (\src{OffsetBranch}{exists_physical_offset_ground}).

\emph{Step 2: the width.} Let $f$ be the exit-normalized solution at the pole and $E=k_\beta^2$. From $(\bar ff')'=|f'|^2+(V-E)|f|^2$ we get $\Im(\bar ff')'=-\Im E\,|f|^2=\tfrac12\Gamma_\beta|f|^2$. Integrating over $(0,1+L)$, with $f(0)=0$ and $f'(1+L)=\ii p f(1+L)$, $f(1+L)=1$, gives
\[
 \Gamma_\beta\int_0^{1+L}|f|^2\,\dd x=2\Re p .
\]
Backward propagation through the barrier gives
\[
 (f,f')(1)=\big(\cosh KL-\ii p\sinh(KL)/K,\ -K\sinh KL+\ii p\cosh KL\big).
\] Since $f=f'(0)\sin(k_\beta x)/k_\beta$ on the well, $f'(0)=f'(1)/\cos k_\beta$, and $K=\beta+O(\beta^{-1})$, so $\e^{-\beta L}f'(0)/\beta\to\frac12$. Consequently the mass of the well divided by $\beta^2\e^{2\beta L}$ tends to $\frac14\int_0^1\sin^2(\pi x)\,\dd x/\pi^2=1/(8\pi^2)$. On the barrier $|f(x)|\le C\exp(\Re K(1+L-x))$, so the barrier mass is $O(\e^{2\beta L}/\beta)$, negligible after the same division. With $p\to\sqrt{\pi^2+s^2}$ this proves
\[
 \Gamma_\beta\,\beta^2\e^{2\beta L}\longrightarrow16\pi^2\sqrt{\pi^2+s^2}
\]
(\src{OffsetPole}{first_width_rescaled}).

\emph{Step 3: the pole coefficient.} For $\Im w>0$ let $m_j(w)=\langle\psi_j,(H_{V_s}-w)^{-1}\psi_j\rangle$ in the shifted variable of the proof of Proposition~\ref{prop:Bendpoint}. By Lemma~\ref{lem:resolvent}(ii), $m_j(w)=\iint\psi_j(x)G_s(p;x,y)\psi_j(y)\,\dd x\,\dd y$ with $p=\sqrt w$. For $\Re p>0\ge\Im p$ the outgoing kernel satisfies $|G_s(p;x,y)|\le C\e^{|\Im p|(x+y)}|F_s(p)|^{-1}$, locally uniformly in $p$. Hence the same double integral continues $m_j$ across $(0,\infty)$ to a meromorphic function of $p$ whose poles are zeros of $F_s$; for the cap this holds as long as $|\Im p|<H$. The \emph{signed pole coefficient} of $\psi_j$ is $c_j=\lim(w_\beta-w)m_j(w)$ along this continuation, where $w_\beta=k_\beta^2+s^2$, and $A_j=|c_j|$. Since $2\pi\ii\rho_j$ is the difference of the boundary values of $m_j$ from above and below, and the function below the axis is holomorphic at $w_\beta$, $c_j$ is the coefficient of $\e^{-\ii w_\beta t}$ produced by moving the contour of the Fourier integral of Proposition~\ref{prop:Bendpoint} across the pole. The sign corresponds to $E_*-E$ in $(H-E)^{-1}$.

At the pole $p_\beta=\sqrt{w_\beta}$ the outgoing solution is $f(p_\beta,\cdot)=f'(0)\,s_\beta$, where $s_\beta$ is the regular solution at $w_\beta$ and $f'(0)=\partial_xf(p_\beta,0)$. Hence $(w_\beta-w)G_s(p;x,y)\to-2p_\beta f'(0)s_\beta(x)s_\beta(y)/\partial_pF_s(p_\beta)$ as $p\to p_\beta$, and dominated convergence gives
\[
 c_j=-\frac{2p_\beta f'(0)}{\partial_pF_s(p_\beta)}\Big(\int_0^\infty s_\beta\psi_j\,\dd x\Big)^2
 =R_\beta\Big(\int_0^\infty k_\beta s_\beta\,\psi_j\,\dd x\Big)^2,\qquad R_\beta=-\frac{2f'(0)}{k_\beta F'(k_\beta)},
\]
because $p\,\dd p=k\,\dd k$ gives $\partial_pF_s(p_\beta)=p_\beta F'(k_\beta)/k_\beta$, with $F$ the wall value of Step~1 as a function of $k$. In the well $k_\beta s_\beta=\sin(k_\beta x)$. At the zero, $F'=\partial_k\widetilde W/(2\sigma rk\e^{-KL})$, whence
\[
 R_\beta=-\frac{4\sigma r\,f'(0)\e^{-KL}}{\partial_k\widetilde W}\longrightarrow-\frac{4\cdot\frac12}{-1}=2,
\]
where Step~2 gives $\sigma f'(0)\e^{-KL}\to\frac12$ and $r\to1$ (\src{OffsetResidue}{signedResidue_limit}). For the boxed state the overlap $\int_0^1\sqrt2\sin(k_\beta x)\sin(\pi x)\,\dd x$ tends to $1/\sqrt2$, so $c_b\to1$. For the capped state the well part of the overlap is $N^{-1}\int_0^1\sin(k_\beta x)\sin(\alpha x)\,\dd x\to1/\sqrt2$, since $N^2\to1/2$. Outside the well, Step~2 gives $|k_\beta s_\beta|=|k_\beta f/f'(0)|=O(q^{-1})$ on the barrier, and $|k_\beta s_\beta(x)|\le O(q^{-1})\e^{|\Im p_\beta|(x-r)}$ beyond it, while $|\psi_c|\le N^{-1}(\alpha/q)\e^{-H(x-1)}$ on $(1,\infty)$. So the overlap outside the well tends to zero, and $c_c\to1$. Thus $A_j\to1$ for both preparations. The formal statements are \src{CapWave}{outsideOverlap_bound}, \src{PaperOffsetCapPole}{outgoing_scalar_residue}, \src{CapScalarResult}{physical_capped_scalar_twilight}, \src{PaperOffsetBoxPole}{boxedScalar_resolvent} and \src{PaperOffsetBoxPole}{boxedScalar_meromorphic}.

\emph{Step 4: the threshold coefficient and the crossing.} By the explicit formula, $K_0=\tfrac12\e^{\beta L}(\beta h_s(1)+\cosh s)(1+O(\e^{-2\beta L}))$, so $K_0\sim\tfrac12\beta h_s(1)\e^{\beta L}$ as $\beta\to\infty$ at fixed $L$. The boxed overlap $J_b$ is fixed and positive. For the capped state, $\alpha\to\pi$, $N\to1/\sqrt2$, $H/\beta\to1$ and $\beta-H\to0$, and the matching equation gives $\alpha^2\cos^2\alpha=H^2\sin^2\alpha$, hence $\alpha^2=q^2\sin^2\alpha$ and $\sin\alpha=\alpha/q$. The formula of Lemma~\ref{lem:offset-basic}(iii) then gives $NJ_c\to\pi h_s(1)/(\pi^2+s^2)>0$. Thus, with $d_j=\frac{1}{2\sqrt\pi}J_j^2/K_0^2$,
\[
 \frac{\log(A_j/d_j)}{\beta L}\to2,\qquad
 \frac{\log(1/\Gamma_\beta)}{\beta L}\to2 .
\]
Theorem~\ref{thm:action} gives the unique late root and its coefficient. Since $S_R/(\beta L)\to1$, replacing $\beta L$ by $S_R$ preserves the limit (\src{ResonanceAction}{boxed_crossing_per_resonance_action}, \src{CapActionResult}{capped_survival_resonance_action}). The common pole width, both threshold coefficients and both eventual uniqueness statements on the same branch are assembled in \src{PaperOffset}{common_scalar_crossings}. For each actual outgoing scalar, the energy-pole residue, its limiting modulus and both action-normalized crossing limits are combined in \src{PaperOffsetBoxPole}{boxed_physical_pole_crossing} and \src{PaperOffsetCapPole}{capped_physical_pole_crossing}.
\end{proof}

\begin{remark}\label{rem:fixed-width}
The point-kernel version of the threshold coefficient is also nonzero for $0<x,y<1$, since by Lemma~\ref{lem:offset-basic}(i), after removal of the Fourier phase $\e^{-3\pi\ii/4}$, it is a positive multiple of $u_0(x)u_0(y)/K_0^2$ with $u_0=h_s>0$ on the well (\src{SquareCut}{matched_local_cut_limit}); with $s=0$ and unit well length it gives the point-kernel envelope law of the square barrier (\src{OffsetPoint}{point_envelope_ten}). A deformation down the entire vertical ray from the threshold, instead of the finite-depth strip used above, would require the global integrability hypothesis of Theorem~\ref{thm:ray}. Theorem~\ref{thm:Bcross} concerns a fixed width and increasing height. If instead $L\to\infty$ at fixed $\beta$ and $s$, the exact transfer formula gives
\[
 \e^{-\beta L}K_0=\e^{-\beta L}\big[\beta h_s(1)\sinh(\beta L)+\cosh s\,\cosh(\beta L)\big]\longrightarrow\tfrac12\big(\beta h_s(1)+\cosh s\big)
\]
(\src{Square}{wide_slope_limit}). Since $d_b=J_b^2/(2\sqrt\pi K_0^2)$ and $J_b$ is fixed and positive, $\log(1/d_b)/L\to2\beta$. At fixed $\beta$ the term $\cosh s$ contributes at leading order; for $s=0$ and $\beta=1$, for instance, $K_0=\e^L$ for every $L$. In that family, given a positive limiting pole weight and $\log(1/\Gamma)/L\to2\kappa_R>0$, Theorem~\ref{thm:action} yields $X/(\kappa_RL)\to6+4\beta/\kappa_R$ (\src{SquareCut}{width_envelope_of_pole_data}).
\end{remark}

\section{Application C. A displaced P\"oschl--Teller barrier}\label{sec:poschl}
\subsection{The model}
In \cite[Appendix~C]{FMT} the barrier is a P\"oschl--Teller profile in front of a hard wall. In dimensionless units let
\[
 H_{q,B}=-\partial_x^2+q^2\operatorname{sech}^2(x-B)
 \quad (x>0),\qquad u(0)=0 .
\]
Unlike the previous models, the potential is analytic and never vanishes, so the well is bounded by the classical turning point rather than by a jump. Write \(f(k,x)\) for the right outgoing Jost solution, \(F(k)=f(k,0)\), and \(s(k,x)\) for the regular solution at energy \(k^2\) with \(s(k,0)=0\), \(s_x(k,0)=1\). These depend on \(q,B\). The outgoing Green kernel in momentum coordinates is $G(k;x,y)=s(k,\min(x,y))\,f(k,\max(x,y))/F(k)$; its relation to the resolvent is established after Lemma~\ref{lem:c-series}.

In \cite[Appendix~C]{FMT} the continuum density is assembled from cavity standing waves $a\e^{\ii kx}+b\e^{-\ii kx}$, keeping the two diagonal products $|a|^2$ and $|b|^2$. A standing wave that satisfies the Dirichlet condition has $a+b=0$, so the exact kernel vanishes at $x=y=0$, while the diagonal products sum to $|a|^2+|b|^2>0$ there. The density below, \eqref{eq:c-jump}, retains the two cross terms.

\subsection{The Jost solution}
\begin{lemma}[Gauss series]\label{lem:c-series}
Let $w(x)=(1+\e^{2(x-B)})^{-1}$ and let $\lambda$ satisfy $\lambda(1-\lambda)=q^2$. For $\Im k>-1$ and $x>0$,
\[
 f(k,x)=\e^{\ii kx}\,{}_2F_1\big(\lambda,1-\lambda;1-\ii k;w(x)\big)=\e^{\ii kx}\sum_{n\ge0}a_n(k)w(x)^n,
\]
where
\[
 a_0=1,\qquad a_{n+1}=a_n\frac{n^2+n+q^2}{(n+1)(n+1-\ii k)} .
\]
For each integer $j\ge0$, the series weighted by $n^j$ converges locally uniformly in $(k,w)$ for $|w|<1$. In particular the spatial Jost equation holds termwise, $f$ is holomorphic in $k$, and $F(0)\ge1$.
\end{lemma}
\begin{proof}
With $f=\e^{\ii kx}g(w)$ one has $w'=-2w(1-w)$ and $\operatorname{sech}^2(x-B)=4w(1-w)$, and the equation becomes $w(1-w)g''+[(1-\ii k)-2w]g'-q^2g=0$. This is the hypergeometric equation with parameters $a=\lambda$, $b=1-\lambda$, $c=1-\ii k$, since $a+b=1$ and $ab=q^2$ \cite[15.10.1]{DLMF}. Its solution regular at $w=0$ is the Gauss series \cite[15.2.1]{DLMF}, whose coefficient ratio is the stated recurrence. For real $x$, $0<w(x)<1$, and the series converges locally uniformly in $(k,w)$ with $|w|<1$ as long as $1-\ii k\notin\{0,-1,\dots\}$, in particular for $\Im k>-1$. On $1+\Im k\ge\delta>0$ the modulus of the recurrence multiplier is bounded by $(n^2+n+q^2)/((n+1)(n+\delta))$, at most one for $n\ge q^2/\delta$. Thus $|a_n(k)|\le M_{q,\delta}$ there. On $|w|\le r<1$ the $j$th Euler derivative is dominated termwise by $M_{q,\delta}n^j r^n$ for every $j\ge0$. This proves local uniform convergence and justifies termwise differentiation in the differential equation and after composition with $w(x)$. The momentum holomorphy, spatial equation and outgoing normalization on the full half-plane are \src{PaperPoschl}{gauss_uniform_moments}, \src{PaperPoschl}{rightJost_analytic_halfPlane}, \src{PaperPoschl}{gauss_schrodinger_halfPlane} and \src{PaperPoschl}{gauss_outgoing_halfPlane}. As $x\to\infty$, $w\to0$ and $\e^{-\ii kx}f\to1$, so $f$ is the outgoing Jost solution. At $k=0$ the coefficients are nonnegative and $a_0=1$, so $F(0)=\sum a_n(0)w(0)^n\ge1$ (\src{PoschlSeries}{profile_zero_ge_one}).
\end{proof}

\emph{The resolvent.} The potential is bounded and nonnegative, so $H_{q,B}$ is self-adjoint and nonnegative by Section~\ref{sec:setting}. Let $\Im k>0$. First, $F(k)\ne0$. Otherwise $f(k,\cdot)$ vanishes at the wall and decays like $\e^{-x\Im k}$ by Lemma~\ref{lem:c-series}, so it is a nonzero square-integrable Dirichlet eigenfunction of $H_{q,B}$ with eigenvalue $k^2$. Self-adjointness excludes nonreal $k^2$, and $H_{q,B}\ge0$ excludes $k^2<0$, the case of imaginary $k$. Hence $G(k;\cdot,\cdot)$ is defined. For a continuous compactly supported source the Green integral solves the resolvent equation, as in the proof of Lemma~\ref{lem:resolvent}; beyond the support of the source it is a multiple of $f(k,\cdot)$ and decays. For fixed $x>0$ the row $G(k;x,\cdot)$ is continuous on $[0,x]$ and equals $s(k,x)f(k,y)/F(k)$ for $y\ge x$, so it lies in $L^2(0,\infty)$. The density argument in the proof of Lemma~\ref{lem:resolvent} uses only that each row is square integrable. It shows that $(H_{q,B}-k^2)^{-1}$ is the integral operator with kernel $G(k;\cdot,\cdot)$ on all of $L^2(0,\infty)$, for every $\Im k>0$ (\src{PaperPoschlResolvent}{jost_nonreal_physical}, \src{PaperPoschlResolvent}{jost_upper_physical}, \src{PaperPoschlResolvent}{canonical_green_resolvent}, \src{PaperPoschlResolventL2}{canonicalGreen_row_memLp_upper}, \src{PaperPoschlResolventL2}{canonical_green_resolvent_L2_upper}).

For $0<\Im k<\frac12$ both $f(k,\cdot)$ and $f(-k,\cdot)$ are given by Lemma~\ref{lem:c-series}. Since $f(\pm k,x)\e^{\mp\ii kx}\to1$ and $\partial_xf(\pm k,x)\e^{\mp\ii kx}\to\pm\ii k$ as $x\to\infty$, their Wronskian is $-2\ii k$, and the regular solution is
\[
 s(k,x)=\frac{F(-k)f(k,x)-F(k)f(-k,x)}{2\ii k} .
\]
Hence $|s(k,x)|\le C_k\e^{x\Im k}$ and $|f(k,x)|\le C_k\e^{-x\Im k}$ for $x\ge0$, and in this strip $|G(k;x,y)|\le C_k\e^{-\Im k\,|x-y|}$ for all $x,y\ge0$ (\src{PaperPoschlResolvent}{kernel_exponential_bound}).

\begin{proposition}[The regular threshold]\label{prop:c-local}
For every fixed \(q>0\), \(B\in\R\) and \(x,y>0\), the contribution of a sufficiently short downward cut from \(E=0\) has leading term
\begin{equation}\label{eq:c-kernel}
 \frac{\e^{-3\pi\ii/4}}{2\sqrt\pi}\,
 \frac{s(0,x)s(0,y)}{F(0)^2}\,t^{-3/2},
 \end{equation}
and this coefficient is nonzero. The same coefficient occurs in the real-energy Fourier integral with a sufficiently small triangular window \((1-E/L)_+\).
\end{proposition}
\begin{proof}
The zero-energy Volterra equation \(s(0,x)=x+\int_0^x(x-y)V(y)s(0,y)\,\dd y\) has nonnegative kernel, so iteration gives \(s(0,x)\ge x>0\); and $F(0)\ge1$ by Lemma~\ref{lem:c-series}. As $x\to\infty$, $f(\pm k,x)\sim\e^{\pm\ii kx}$, so the Wronskian of $f(k,\cdot)$ and $f(-k,\cdot)$ is $-2\ii k$. The proof of Lemma~\ref{lem:jump} therefore gives, for real $k\ne0$,
\begin{equation}\label{eq:c-jump}
 \frac{G(k;x,y)-G(-k;x,y)}{2\pi\ii}
 =\frac{k}{\pi}\frac{s(k,x)s(k,y)}{F(k)F(-k)} .
 \end{equation}
The right side is an even function of $k$ times $k$, holomorphic near $k=0$. On the cut $E=-\ii r$ take \(k=\e^{-\pi\ii/4}\sqrt r\); the factor from \(k\,\dd E\) is \(\e^{-3\pi\ii/4}\sqrt r\,\dd r\), and $\e^{-\ii Et}=\e^{-rt}$. The finite-segment part of Theorem~\ref{thm:ray} and \(\Gamma(3/2)=\sqrt\pi/2\) give \eqref{eq:c-kernel}. For the triangular window, apply Cauchy's theorem in a sufficiently small rectangle below $[0,L]$, as in Lemma~\ref{lem:strip}. The window vanishes at \(L\), so after one integration by parts the right vertical side is \(O(t^{-2})\). Verified in \src{PoschlPhysicalDensity}{canonical_green_jump}, \src{PoschlCut}{matched_local_cut_limit} and \src{PoschlFourier}{kernel_window_endpoint}.
\end{proof}
For an infinite downward cut the additional one-time integrability hypothesis of Theorem~\ref{thm:ray} would be needed. For the full-energy scalar observable below, a finite-depth contour suffices.

\subsection{A pole and a preparation on the same barrier family}
Choose \(c>0\) sufficiently large, fix it, and set \(B_q=\log(cq)\). Then $q^2\operatorname{sech}^2(x-B_q)\le4q^2\e^{2(x-B_q)}=4\e^{2x}/c^2$ for $x\le B_q$, so near the wall the barrier converges to the fixed exponential potential $4\e^{2x}/c^2$. For the preparation, freeze the potential at its maximum for \(x\ge B_q\):
\[
 V_q^{\rm cap}(x)=q^2\operatorname{sech}^2(\min(x,B_q)-B_q).
\]
Let \(e_q\) and \(\psi_q\) be the ground energy and the positive, real, normalized ground state of this capped problem. The open Hamiltonian is \(H_{q,B_q}\). The allowed left well is
\begin{equation}\label{eq:c-well}
 I_q=(0,x_-(q)),\qquad x_-(q)=B_q-\operatorname{arcosh}(q/\sqrt{e_q}).
 \end{equation}
All limits in \(q\) are taken with this fixed \(c\). The displacement of the barrier matters: at fixed $B\ge0$ the capped potential is bounded below by $q^2\operatorname{sech}^2B$, hence $e_q/q^2\ge\operatorname{sech}^2 B$, whereas the moving family admits bounded $e_q$.

\begin{lemma}[The limiting wall function]\label{lem:c-wall}
For $q>1/2$ put $\mu_q=\sqrt{q^2-1/4}$, $\lambda=1/2+\ii\mu_q$, and define
\[
 \mathcal W_q(k)=4\pi\ii k\,\mu_q^{-2\ii k}\e^{-\pi\mu_q}F_q(k).
\]

For $|k|<\tfrac12$, $\mathcal W_q$ is holomorphic and has the same zeros as $F_q$ in $0<|k|<\frac12$. Locally uniformly on $|k|<\frac12$,
\[
 \mathcal W_q(k)\longrightarrow2\,\Gamma(1-\ii k)^2L_c(k),
\]
where
\[
 L_c(k)=\e^{2\ii k\log c}\frac{\Gamma(1+\ii k)}{\Gamma(1-\ii k)}H_c(k)-H_c(-k),\qquad H_c(k)=\sum_{n\ge0}\frac{c^{-2n}}{n!(1-\ii k)_n},
\]
where $(b)_n$ is the rising factorial.
\end{lemma}
\begin{proof}
Write $g_q(k,w)=\sum_{n\ge0}a_n(k)w^n$, so that $f(k,x)=\e^{\ii kx}g_q(k,w(x))$, and put $Z_q=g_q(0,1/2)\ge1$. Introduce the normalized determinant $\widetilde W_q(k)=2\ii k F_q(k)/(qZ_q^2 q^{2\ii k})$ and the crest quantities
\[
 V_q(k)=\frac{q^{-\ii k}g_q(k,1/2)}{Z_q},\qquad
 D_q(k)=\frac{\ii k}{q}V_q(k)-
 \frac{q^{-\ii k}(w\partial_wg_q)(k,1/2)}{qZ_q}.
\]
Since $w(B_q)=\frac12$ and $w'(B_q)=-\frac12$, these are the value and the slope of $f(k,\cdot)$ at the crest, up to explicit factors: with $\e^{\ii kB_q}=c^{\ii k}q^{\ii k}$,
\begin{equation}\label{eq:crest}
 f(k,B_q)=c^{\ii k}q^{2\ii k}Z_qV_q(k),\qquad \partial_xf(k,B_q)=c^{\ii k}q^{2\ii k}qZ_qD_q(k).
\end{equation}

\emph{Crest limits.} Let $k_q\to k$ with $|k|<\frac12$. The weights $\omega_n=a_n(0)2^{-n}/Z_q$ are positive with sum one, and they concentrate on $n/q\to1$. Indeed, their consecutive ratio is $(n^2+n+q^2)/(2(n+1)^2)$. For a given $\eta\in(0,1)$ it is at most a constant $\theta<1$ for $n\ge(1+\eta/2)q$ and at least $\theta^{-1}$ for $n\le(1-\eta/2)q$, so the weights with $|n/q-1|\ge\eta$ have total mass $O(q\,\theta^{\eta q/2})$. This remains true after multiplication by any fixed polynomial in $(q,n)$. In the central region the Weierstrass product $1/\Gamma(z)=z\e^{\gamma z}\prod_{j\ge1}(1+z/j)\e^{-z/j}$ \cite[5.8.2]{DLMF}, together with $\sum_{j\le n}j^{-1}-\log n\to\gamma$, gives
\[
 q^{-\ii k_q}\frac{a_n(k_q)}{a_n(0)}
 =q^{-\ii k_q}\prod_{j=1}^n\Big(1-\frac{\ii k_q}{j}\Big)^{-1}
 \longrightarrow G:=\Gamma(1-\ii k)
 \qquad\text{whenever }n/q\to1 .
\]
The left side is bounded by a fixed power of $q$ and $n$ uniformly for $|k_q|\le r<\frac12$. Since $V_q(k_q)=\sum_n\omega_n\,q^{-\ii k_q}a_n(k_q)/a_n(0)$, and $D_q(k_q)$ is $\ii k_qV_q(k_q)/q$ minus the same average with the additional factor $n/q$, we obtain $V_q(k_q)\to G$ and $D_q(k_q)\to-G$ (\src{PoschlPhysicalLimit}{crestValue_gamma}, \src{PoschlPhysicalLimit}{crestSlope_gamma}).

\emph{Reflection at the crest.} The potential is even about $B_q$, so $\hat f(\pm k,x)=f(\pm k,2B_q-x)$ are solutions as well, with Wronskian $2\ii k$. For $k\ne0$ write $f(k,\cdot)=\alpha\hat f(k,\cdot)+\beta\hat f(-k,\cdot)$. Put $v_\pm=f(\pm k,B_q)$ and $d_\pm=\partial_xf(\pm k,B_q)$. Then $\hat f(\pm k,B_q)=v_\pm$ and $\partial_x\hat f(\pm k,B_q)=-d_\pm$, and the Wronskians at $B_q$ give
\[
 \alpha=-\frac{v_+d_-+d_+v_-}{2\ii k},\qquad \beta=\frac{v_+d_+}{\ii k}.
\]
Since $w(2B_q)=1-w(0)$, evaluation at $x=0$ gives $F_q(k)=\alpha\,\e^{2\ii kB_q}g_q(k,1-w(0))+\beta\,\e^{-2\ii kB_q}g_q(-k,1-w(0))$. Inserting \eqref{eq:crest} and dividing by $qZ_q^2q^{2\ii k}$, we obtain
\begin{align*}
 \widetilde W_q(k)
 &=-2 V_q(k)D_q(k)
 \big[C_q(k) g_q(k,1-w(0))-g_q(-k,1-w(0))\big],\\
 C_q(k)&=\frac{\e^{2\ii k\log c}}2
 \left(\frac{V_q(-k)}{V_q(k)}+\frac{D_q(-k)}{D_q(k)}\right),
\end{align*}
whenever $V_q(k)D_q(k)\ne0$, which holds for large $q$ near any fixed $k$ by the crest limits. At $1-w(0)=(1+c^2q^2)^{-1}$ the terms $a_n(\pm k_q)(1-w(0))^n$ converge to $c^{-2n}/(n!(1\mp\ii k)_n)$, with the geometric majorant $(3/c^2)^n$ for large $q$ once $c^2>3$, since each factor $(j^2+j+q^2)/\big((1+c^2q^2)(j+1)(j+1\mp\ii k_q)\big)$ is at most $2(1+q^2)/(1+c^2q^2)\le3/c^2$ for large $q$. Hence $g_q(\pm k_q,1-w(0))\to H_c(\pm k)$, and $C_q(k_q)\to\e^{2\ii k\log c}\,\Gamma(1+\ii k)/\Gamma(1-\ii k)$. The bracket therefore tends to $L_c(k)$ and the prefactor to $2G^2$. Since this holds along every sequence $k_q\to k$, the convergence $\widetilde W_q\to2\Gamma(1-\ii k)^2L_c$ is locally uniform on $0<|k|<\frac12$. By the maximum principle on small circles it then holds on $|k|<\frac12$, including $k=0$ and the zeros of $L_c$ (\src{PoschlPhysicalLimit}{finiteWall_factor}, \src{PoschlGroundPole}{physical_wall_local_limit}).

\emph{The absolute normalization.} Write $a_n=a_n(0)$. The recurrence and $\lambda(1-\lambda)=q^2$ give $j^2-j+q^2=(j-1+\lambda)(j-\lambda)$ and hence the exact finite product
\[
 (n+\lambda)a_n=\lambda\prod_{j=1}^n(1-\lambda^2/j^2).
\]
Euler's product $\sin(\pi z)=\pi z\prod_{j\ge1}(1-z^2/j^2)$ \cite[4.22.1]{DLMF} therefore gives $na_n\to\sin(\pi\lambda)/\pi=C_q^0:=\cosh(\pi\mu_q)/\pi$ (\src{PaperGaussLimit}{threshold_coeff_limit}). With $g(w)=g_q(0,w)$ we get $(1-w)g(w)\to0$ and $(1-w)g'(w)\to C_q^0$ as $w\uparrow1$, because $a_n\to0$ and $(n+1)a_{n+1}\to C_q^0$. These are Abel means: $(1-w)\sum_nc_nw^n\to\ell$ whenever $c_n\to\ell$, as one sees by splitting the sum at a large index (\src{PaperGaussLimit}{abel_mean_limit}). At zero energy $f(0,x)=g(w(x))$ and $f(0,2B_q-x)=g(1-w(x))$. Their Wronskian is
\[
 2w(1-w)\big[g(w)g'(1-w)+g'(w)g(1-w)\big],\qquad w=w(x),
\]
and it is independent of $x$. Letting $w\downarrow0$ shows that it equals $2C_q^0$. At the crest it equals $g(\tfrac12)g'(\tfrac12)=-2Z_q\,\partial_xf(0,B_q)$, so $-2Z_q\,\partial_xf(0,B_q)=2C_q^0$ (\src{PaperPoschlWall}{crest_wronskian_exact}). Since $\partial_xf(0,B_q)/(qZ_q)=D_q(0)\to-1$ and $2\e^{-\pi\mu_q}\cosh(\pi\mu_q)\to1$, this implies $2\pi qZ_q^2\e^{-\pi\mu_q}\to1$. Finally,
\[
 \mathcal W_q(k)=
  \big(2\pi q Z_q^2\e^{-\pi\mu_q}\big)
  \exp\!\big(2\ii k\log(q/\mu_q)\big)\,\widetilde W_q(k),
\]
and both additional factors tend to one locally uniformly in $k$. This proves the stated limit. $\mathcal W_q$ is holomorphic on $|k|<\frac12$ because $F_q$ is, and its zeros in $0<|k|<\frac12$ are those of $F_q$ (\src{PaperPoschlWall}{gammaWall_local_limit}, \src{PaperPoschlWall}{gammaWall_zero}, \src{PaperPoschlWall}{gammaWall_analytic}).
\end{proof}

\begin{lemma}[The first limiting mode]\label{lem:c-mode}
For all sufficiently large $c$, $L_c$ has exactly one zero $p_0(c)$ in $(0,3\pi/(2\log c)]$. It is simple, $0<p_0(c)<\frac12$, and $p_0(c)\log c\to\pi$ as $c\to\infty$. The zero of $L_c$ at $k=0$ is simple.
\end{lemma}
\begin{proof}
Put $k=\omega/\log c$ with $\omega$ in a fixed compact set. Then $H_c(\pm k)=1+O(c^{-2})$ and $\Gamma(1+\ii k)/\Gamma(1-\ii k)=1+O(1/\log c)$, so $L_c(\omega/\log c)\to\e^{2\ii\omega}-1$ uniformly on compact $\omega$-sets. On $[0,3\pi/2]$ the limit has the simple zeros $\omega=0$ and $\omega=\pi$ only. Hurwitz's theorem \cite[Section~VII.2]{Conway} gives, for large $c$, exactly one zero $\omega_c\to\pi$ near $\pi$ and exactly one zero near $0$, namely $\omega=0$ itself, since $L_c(0)=H_c(0)-H_c(0)=0$. The zero near $\pi$ is real. Indeed $L_c(\omega/\log c)$ has the same zeros as $D(\omega)=A(\omega)-A(-\omega)$ with $A(\omega)=\e^{\ii\omega}\Gamma(1+\ii k)H_c(k)$ and $k=\omega/\log c$. Conjugating the series gives $\overline{D(\omega)}=-D(\bar\omega)$, so uniqueness in a conjugation-invariant disc gives $\omega_c=\bar\omega_c$. On the rest of $[0,3\pi/2]$ the limit is bounded away from zero. Both zeros are simple, and $p_0(c)=\omega_c/\log c$. Verified in \src{PoschlLowMode}{exists_first_limiting_mode}.
\end{proof}

\begin{lemma}[The capped preparation]\label{lem:c-prep}
For all sufficiently large \(q\) the capped ground state exists, with \(0<e_*\le e_q\le E_c:=\pi^2+4\e^2/c^2\), where $e_*>0$ depends only on $c$. If $c$ is large enough, there are constants \(0<r_c<R_c\) with \(r_c\le x_-(q)\le R_c\). Moreover $\int_T^\infty\psi_q^2\le E_cc^2\e^{-2T}$ for $0\le T\le B_q$.
\end{lemma}
\begin{proof}
Let $s_e$ be the regular solution of the capped equation at energy $e\in[0,E_c]$, and let $\mathcal R(e)=s'_e(B_q)+\sqrt{q^2-e}\,s_e(B_q)$. A solution can be continued beyond the crest by a decreasing exponential exactly when $\mathcal R(e)=0$. At $e=0$ we have $s_0''=V_q^{\rm cap}s_0$ with $s_0(0)=0$ and $s_0'(0)=1$, so $s_0$ and $s_0'$ are positive on $(0,B_q]$ and $\mathcal R(0)>0$. At $e=E_c$, Sturm comparison with $\sin(\pi x)$ on $[0,1]$, where $V^{\rm cap}_q\le4\e^2/c^2=E_c-\pi^2$, shows that $s_{E_c}$ vanishes in $(0,1]$. The slope $(e,x)\mapsto s_e'(x)$ is jointly continuous and equals one on the compact set $[0,E_c]\times\{0\}$. Compactness gives $\delta>0$ with $s_e'(x)\ge\frac12$ on $[0,E_c]\times[0,\delta]$, hence $s_e(x)\ge x/2>0$ for $0<x\le\delta$ and every $e\in[0,E_c]$ (\src{CapGroundExist}{uniform_wall_positive}). Let $e_1$ be the infimum of the $e\in[0,E_c]$ for which $s_e$ vanishes somewhere in $[\delta,B_q]$. By continuity $s_{e_1}\ge0$ on $[0,B_q]$, and it has a zero $x_0\in[\delta,B_q]$. If $x_0<B_q$, then $x_0$ would be an interior minimum, so $s_{e_1}'(x_0)=0$ and $s_{e_1}\equiv0$ by uniqueness for the initial-value problem, which is impossible. Hence $s_{e_1}>0$ on $(0,B_q)$, $s_{e_1}(B_q)=0$, and $s_{e_1}'(B_q)<0$, so $\mathcal R(e_1)<0$. By the intermediate value theorem $\mathcal R(e_q)=0$ for some $e_q\in(0,e_1)$, and $s_{e_q}>0$ on $(0,B_q]$. Extending $s_{e_q}$ beyond $B_q$ by $s_{e_q}(B_q)\e^{-\sqrt{q^2-e_q}\,(x-B_q)}$ and normalizing gives a positive $C^1$ eigenfunction $\psi_q\in D(H^{\rm cap}_q)$. The proof of Proposition~\ref{prop:cap-ground} used only the positivity of the eigenfunction. It therefore shows that $\psi_q$ minimizes the Rayleigh quotient over $H^1_0(0,\infty)$. Integration of the equation yields $\int(|\psi'_q|^2+V_q^{\rm cap}\psi_q^2)=e_q$ (\src{PoschlCappedExistence}{exists_capped_preparation}, \src{PaperPoschlGroundDomain}{exists_capped_ground_realization}). The passage from the form domain to $D(H^{\rm cap}_q)$ and Lemma~\ref{lem:spectral-bottom} then give $e_q=\min\sigma(H^{\rm cap}_q)$ as in Proposition~\ref{prop:cap-ground}, so $\psi_q$ is a ground state (\src{PaperSpectralMinimum}{crest_ground_spectrum_min}, \src{PaperSpectralMinimum}{exists_crest_ground_spectrum_min}).

For $0\le T\le B_q$, $x\ge T$ implies $V_q^{\rm cap}(x)\ge(\e^T/c)^2$, by $\operatorname{sech}y\ge\e^y$ on the rising flank and $V^{\rm cap}_q=q^2$ beyond the crest. Integration yields the asserted tail bound, and $T=0$ gives $e_q\ge c^{-2}$ (\src{PaperPoschl}{capped_mass_tail}, \src{PaperPoschl}{capped_energy_lower}). To bound the turning point from below, put $t=\max(0,x_-)$. On $[t,B_q]$ the positive state is convex with negative slope at the crest; it is decreasing there. A positive maximum is attained by $t$. Since $-\psi_q''\le E_c\max\psi_q$, integrating backwards from that maximum to the wall gives $1\le E_c t^2/2$. Thus $t=x_->0$. At the turning point $\e^{2x_-}/c^2\le e_q\le E_c$, giving the upper bound. The interval bounds are \src{PoschlTurning}{capped_allowed_edge_bounds}.
\end{proof}

\begin{lemma}[Pole width and the allowed interval]\label{lem:c-width}
For all sufficiently large \(q\), the open problem has a simple pole \(p_q\to p_0(c)\in(0,1/2)\), with positive real part and negative imaginary part. Every \(k\in[0,p_0(c))\) has a neighborhood eventually free of outgoing zeros. For \(\gamma_q=-2\operatorname{Im}(p_q^2)\),
\begin{equation}\label{eq:c-width}
 \lim_{q\to\infty}\frac{\log(1/\gamma_q)}{\pi q}=2 .
 \end{equation}
\end{lemma}
\begin{proof}
\emph{The pole.} $\Gamma(1-\ii k)\ne0$ for $|k|<\frac12$. By Lemmas~\ref{lem:c-wall} and~\ref{lem:c-mode} and Hurwitz's theorem, a small disc about $p_0(c)$ contains exactly one zero $p_q$ of $\mathcal W_q$ for large $q$; it is simple and $p_q\to p_0(c)$. Near every point of $[0,p_0(c))$ the limit has no zero except the simple zero at $k=0$. That zero comes from the factor $\ii k$ in $\mathcal W_q$, while $F_q(0)\ge1$; hence such neighbourhoods are eventually free of zeros of $F_q$ (\src{PoschlGroundPole}{physical_lowest_near_real_width}).

\emph{The current identity.} Let $v=f(p_q,\cdot)$, $R=B_q+2\log q$, $M_q=\int_0^R|v|^2$. From $(\bar vv')'=|v'|^2+(V-p_q^2)|v|^2$ and $v(0)=0$,
\[
 \gamma_qM_q=2\Im\big(\overline{v(R)}v'(R)\big).
\]

At $R$ the Gauss argument is $(1+q^4)^{-1}$. Dividing the expansion and its derivative by the same plane wave gives $v'(R)/v(R)\to\ii p_0(c)$ and $\log|v(R)|^2=o(q)$, since $R=O(\log q)$ and $p_q$ stays bounded. Thus $\gamma_q M_q/|v(R)|^2\to2p_0(c)>0$ (\src{PoschlExterior}{width_relative_mass}, \src{PoschlExterior}{exterior_normSq_action}).

\emph{Upper bound for the mass.} For $|p|\le1/2$ induction gives $|a_n(p)|\le(n+1)a_n(0)$. The recurrence at zero and Euler's product give $|a_n(p)|\le(1+2q^2)\e^{\pi q}$ for $q\ge1$. Since $1/(1-w(0))=1+c^2q^2$ and $\e^R=cq^3$, summing the geometric series and integrating gives $M_q\le C_c q^{17}\e^{2\pi q}$ (\src{PoschlMassUpper}{rawMass_bound}).

\emph{Lower bound for the mass.} Put $l=B_q+\log(q/\sqrt{1/8})$. At $l$ the Gauss series and its first Euler derivative tend, after removing the plane wave, to the corresponding limiting series at argument $1/8$. Estimating the tails after the first terms gives $|v(l)/\e^{\ii p_q l}|\ge1/2$ and $\Re(-v'(l)/v(l))>0$ eventually (\src{PoschlLaunch}{launch_bounds}). In the inward coordinate $y=B_q-x$ let $u(y)=|v(B_q-y)|$. The radius satisfies $u''\ge (V-\Re p_q^2)u$ wherever $u>0$, by Cauchy--Schwarz. The initial positive radius and nonnegative inward derivative keep $u>0$ and $u'\ge0$ over the forbidden segment. For every fixed $D>0$ and large $q$ this segment extends from the launch to $y=D+2$. Indeed, $V(B_q-y)=q^2\operatorname{sech}^2y$, which tends to $1/2>p_0(c)^2$ at the launch, is larger between the launch and the crest, and is at least $q^2\operatorname{sech}^2(D+2)\to\infty$ for $0\le y\le D+2$.

On $[-D,D]$ set $h(y)=(1-\eta)q\operatorname{sech}y$, $0<\eta<1$. There $h^2\le V-\Re p_q^2$ eventually and $h'\ge-h$. Therefore $Y=u'+hu$ satisfies $Y'\ge(h-1)Y$. Integrate from $-D$ to $D$, using $Y(-D)\ge h(-D)|v(l)|$. Convexity gives $Y(D)\le(q+1)u(r)$ on the entire unit interval $D+1\le r\le D+2$. Integration on that interval yields
\[
 M_q\ge\left(\frac{1-\eta}{2\cosh D}\right)^2 |v(l)|^2
 \exp\!\left(2(1-\eta)q\int_{-D}^{D}\operatorname{sech}y\,\dd y-4D\right).
\]
The logarithm of the launch amplitude is bounded below by $-O(\log q)$. Taking the lower limit in $q$, then $D\to\infty$ and $\eta\downarrow0$, gives $\log M_q/(\pi q)\to2$, since $\int_\R\operatorname{sech}y\,\dd y=\pi$ (\src{PoschlMassResult}{cavity_mass_action}).

\emph{Conclusion.} The current identity gives $\gamma_q>0$ eventually and \eqref{eq:c-width}. Since $\gamma_q=-4\Re p_q\Im p_q$ and $\Re p_q\to p_0(c)>0$, \(\Im p_q<0\) eventually.
\end{proof}

\subsection{Threshold and pole weights in the allowed well}
For each fixed \(q\) write \(s_k(x)=s(k,x)\), \(F_q(k)=f(k,0)\), and define
\[
 J_q(k)=\int_0^\infty s_k(y)\psi_q(y)\,\dd y,\qquad
 A_q=-\frac{2p_q\,\partial_x f(p_q,0)}{F_q'(p_q)},\qquad
 h=\frac{\e^{-3\pi\ii/4}}{2\sqrt\pi}.
\]
Let \(d_I,a_I\) denote the norms in \(L^2(I_q)\) of the leading threshold vector and of the pole vector, and \(d_s,a_s\) their scalar counterparts after pairing with \(\psi_q\) on the entire half-line.

\begin{proposition}[Threshold and residue at fixed height]\label{prop:c-weights}
For all sufficiently large \(q\) the four positive weights are
\begin{align*}
 d_I&=|h|\frac{J_q(0)\,\norm{s_0}_{L^2(I_q)}}{F_q(0)^2},
 &d_s&=|h|\frac{J_q(0)^2}{F_q(0)^2},\\
 a_I&=|A_qJ_q(p_q)|\,\norm{s_{p_q}}_{L^2(I_q)},
 &a_s&=|A_q|\,|J_q(p_q)|^2 .
\end{align*}
For the open Dirichlet Hamiltonian $H_{q,B_q}$ the exact scalar survival amplitude, at each fixed admissible height, satisfies
\[
 \langle\psi_q,\e^{-\ii t H_{q,B_q}}\psi_q\rangle
 =\int_0^\infty \e^{-\ii tE}\rho_{\psi_q}(E)\,\dd E
 = hJ_q(0)^2F_q(0)^{-2}t^{-3/2}+o_q(t^{-3/2}),
\]
where $\rho_{\psi_q}$ is the double spatial projection of the jump in \eqref{eq:c-jump}. For the spatial observation, at every such fixed \(q\), the norm of the threshold contribution with a sufficiently small triangular energy window satisfies \(t^{3/2}\norm{u_{q,L}(t)}_{L^2(I_q)}\to d_I\).
\end{proposition}
\begin{proof}
Insert \eqref{eq:c-jump} and integrate in the source variable; this gives the rank-one coefficient \(h s_0(x)J_q(0)/F_q(0)^2\), and projecting in the second variable gives \(hJ_q(0)^2/F_q(0)^2\). Positivity of \(s_0\) and \(\psi_q\) gives \(J_q(0)>0\).

For the identification with the unitary group we use the resolvent paragraph after Lemma~\ref{lem:c-series} and Lemma~\ref{lem:stone}. The exponential tail of the cap gives $\int_0^\infty\e^x|\psi_q(x)|\,\dd x<\infty$. For $0\le\Im k\le\frac14$ and $|k|\le M$ the kernel satisfies $|G(k;x,y)|\le C\e^{x+y}$, since $|f(k,y)|\le C$ there and $|s(k,x)|\le C\e^{x}$. For $k$ away from $0$ the last bound follows from the representation of $s$ by the two Jost waves. Near $k=0$ it follows from the maximum principle, applied to the entire function $k\mapsto s(k,x)$ on a small circle on which that representation holds. Moreover $F$ has no zero in the closed strip $0\le\Im k\le\frac14$. There is none with $\Im k>0$ by the resolvent paragraph; for $k=\ii\tau$ this is also direct, since the Gauss recurrence then has positive coefficients and $F(\ii\tau)\ge1$. There is none on the real axis away from $0$, because $F(-k)=\overline{F(k)}$ there and the Wronskian $-2\ii k$ of $f(\pm k,\cdot)$ is nonzero, and $F(0)\ge1$. Hence the double integral $\iint\psi_q(x)G(k;x,y)\psi_q(y)\,\dd x\,\dd y$ is continuous in $k$ on $\{0\le\Im k\le\frac14\}$, by dominated convergence. For $\phi=\psi=\psi_q$, let $J_\eta$ be the function of Lemma~\ref{lem:stone}, fix a compact set $K\subset\R$ and choose $0<\delta<1/16$. For $E\in K\cap[-\delta,\infty)$ both limiting physical momenta have imaginary part at most $\sqrt\delta<\frac14$. There $J_\eta(E)$ is the double integral at $p_+(E,\eta)$ minus its value at $p_-(E,\eta)$, and the uniform convergence of the momenta together with the uniform continuity of the double integral on a compact part of the strip give uniform convergence of $J_\eta$. For $E\in K$ with $E\le-\delta$, the nonnegativity of $H_{q,B_q}$ and the resolvent identity give
\[
 |J_\eta(E)|=2\eta\,\big|\langle\psi_q,(H_{q,B_q}-E-\ii\eta)^{-1}(H_{q,B_q}-E+\ii\eta)^{-1}\psi_q\rangle\big|\le\frac{2\eta\norm{\psi_q}^2}{|E|^2}\le\frac{2\eta}{\delta^2}
\]
(\src{PaperDirichletFamily}{negative_jump_bound}). The two limiting momenta agree for $E\le0$. Thus $J_\eta$ converges uniformly on $K$ to $J_0$, where $J_0=0$ on $(-\infty,0]$ and $J_0=2\pi\ii\rho_{\psi_q}$ on $(0,\infty)$ by \eqref{eq:c-jump}. The high-energy bound below shows $\rho_{\psi_q}\in L^1$, and Lemma~\ref{lem:stone} gives the first equality of the proposition for every real $t$. The formal proof checks the resolvent equation for the full source directly and inverts the damped Fourier transform (\src{PaperPoschlResolvent}{canonical_green_integrable_resolvent}, \src{PaperPoschlSurvivalResolvent}{regular_strip_bound}, \src{PaperPoschlSurvivalResolvent}{projected_continuousAt}, \src{PaperPoschlSurvivalResolvent}{projected_actual_resolvent}, \src{PaperPoschlUnitary}{full_survival_unitary}).

For the full scalar Fourier assertion, write $f(k,y)=\e^{\ii ky}g(k,y)$ with $g=1+O_q(1/|k|)$ and $\partial_yg=O_q(1/|k|)$ for $|\Im k|\le\frac14$, from the Gauss series. One integration by parts, using $\psi_q(0)=0$ and the exponential decay of $\psi_q$, gives $\int_0^\infty f(k,y)\psi_q(y)\,\dd y=O_q(1/|\Re k|)$ there (\src{PoschlCapTransform}{fullWaveProjection_high}). For real $k>0$ the Wronskian of the outgoing solution with its conjugate excludes a zero of $F_q(k)$, and $F_q(0)\ge1$. On each compact energy interval continuity therefore gives a common zero-free depth. At high energy $F_q(\pm k)=1+O_q(|k|^{-1})$ on the stated momentum strip, because $F_q(k)-1=\sum_{n\ge1}a_n(k)w(0)^n$ and $a_n(k)=a_n(0)\prod_{j<n}(j+1)/(j+1-\ii k)$ carries the factor $(1-\ii k)^{-1}$, while the remaining products grow at most like $n^{1/4}$ (\src{PoschlAxis}{jost_compact_energy_strip}). Together with the Jost denominator bounds, this gives an integrable horizontal majorant there. Lemma~\ref{lem:strip} then gives the stated coefficient (\src{PoschlFullFourier}{pair_full_endpoint}, \src{PoschlCapGreenFourier}{fullCapFourier}). For the spatial observable, the projected overlap and Jost denominators admit a common neighbourhood of zero, independent of the detector point. On a sufficiently small energy rectangle $[0,L]+\ii[-L,0]$ the density after removal of $\sqrt E$ is jointly continuous in energy and position and holomorphic in the interior for each position. Compactness of $[0,x_-(q)]$ therefore gives uniform endpoint estimates there. Applying Proposition~\ref{prop:c-local} on this interval and taking the spatial norm identifies its coefficient with \(d_I\) (\src{PoschlCapDetector}{capped_detector_fourier_endpoint}).

At the pole, \(F_q(p_q)=0\) gives \(f(p_q,x)=\partial_x f(p_q,0)s_{p_q}(x)\). Multiplying \(G(k;x,y)\) by \(p_q^2-k^2\) and letting \(k\to p_q\) gives \(A_qs_{p_q}(x)s_{p_q}(y)\). Dominated convergence, with $|f(k,y)|\le C\e^{|\Im k|y}$ and the exponential decay of $\psi_q$, justifies this passage under the spatial projections (\src{PoschlFullResidue}{full_projected_source_residue}, \src{PoschlPhysicalObservables}{capped_resolvent_residue}). For the full scalar pairing, the same physical-sheet matrix element continues meromorphically to $|\Im k|<1/2$, and the residue of this continuation gives the stated coefficient (\src{PaperPoschlMeromorphic}{projected_meromorphic}, \src{PaperPoschlMeromorphic}{projected_capped_residue}). Its two projected magnitudes are $a_I,a_s$. Their positivity for large $q$ follows from the bounds below.
\end{proof}

\begin{theorem}[Twilight of the capped ground preparation]\label{thm:c-application}
For each observable \(j\in\{I,s\}\), let \(X_j=\gamma_q t_j>3\) be the late solution of \(a_j\e^{-X_j/2}=d_j(\gamma_q/X_j)^{3/2}\). Both solutions exist uniquely for all sufficiently large \(q\). Writing \(k_R=\sqrt{\operatorname{Re}(p_q^2)}\), define
\[
 b_\pm=B_q\pm\operatorname{arcosh}(q/k_R),\qquad
 S_R(q)=\int_{b_-}^{b_+}\sqrt{V(x)-k_R^2}\,\dd x .
\]
Then \(0<b_-<b_+\) eventually, and
\[
 \frac{X_I}{S_R(q)}\longrightarrow10,\qquad
 \frac{X_s}{S_R(q)}\longrightarrow10 .
\]
\end{theorem}
\begin{proof}
\emph{Step 1: the threshold denominator.} Let $L_q=\sinh(\pi q)/(\pi q)=\prod_{j\ge1}(1+q^2/j^2)$ \cite[4.36.1]{DLMF}. Then $a_n(0)=\prod_{j=1}^n(1+(q^2-j)/j^2)\le L_q$, so $F_q(0)\le L_q/(1-w(0))\le(1+c^2q^2)L_q$. 
For the lower bound let $m=\lfloor q^2\rfloor+1$ and $P_m=\prod_{j=1}^m(1+q^2/j^2)$. The ratio $ma_m(0)/P_m$ equals $q^2/(1+q^2)$ for $m=1$, and it does not decrease with $m$: passing from $m$ to $m+1$ multiplies it by $(m+1)(m^2+m+q^2)/\big(m((m+1)^2+q^2)\big)$, whose numerator exceeds its denominator by $q^2$. Moreover $L_q/P_m=\prod_{j>m}(1+q^2/j^2)\le\exp\big(q^2\sum_{j>m}j^{-2}\big)\le\e^{q^2/m}\le\e$. Hence $a_m(0)\ge q^2L_q/(\e(1+q^2)m)\ge L_q/(4\e q^2)$ for $q\ge1$, since $m\le2q^2$. Finally $\log w(0)=-\log(1+(cq)^{-2})\ge-(cq)^{-2}$, so $w(0)^m\ge\e^{-2/c^2}$, and $F_q(0)\ge a_m(0)w(0)^m\ge L_q\e^{-2/c^2}/(4\e q^2)$. Hence $\log F_q(0)/(\pi q)\to1$ (\src{PoschlCavity}{cavity_wall_lower}, \src{PoschlCavity}{cavity_wall_log_limit}).

\emph{Step 2: the threshold overlap.} Since $s_0(y)\ge y$, it suffices for the lower bound to bound $\int y\psi_q(y)\,\dd y$ from below on a compact interval. From the Dirichlet condition and $2|\psi_q\psi'_q|\le\psi_q^2+|\psi'_q|^2$ we have $\|\psi_q\|_\infty^2\le1+E_c$. The tail estimate in Lemma~\ref{lem:c-prep} and this pointwise bound leave at least half the probability on a fixed $[\delta,T_0]$ for $T_0$ large and $\delta>0$ small. There $\int\psi_q\ge(2\sqrt{1+E_c})^{-1}$.

For an upper bound put $u=s_0$ and $W=u'\psi_q-u\psi'_q$. Up to the crest $W'=e_q u\psi_q$ and $W(0)=0$. On the outer part of the rising flank $\psi_q'\le0$. Put $h=c\e^{1-x}\le1$ there. The bound $V\ge h^{-2}$ on $[x-h,x]$ and monotonicity of $u,u'$ give $u(x-h)\le h u'(x)$ and $u(x)-u(x-h)\le h u'(x)$. Hence $u(x)\psi_q(x)\le 2c\e^{1-x}W(x)$. Integration of $W'\le2c\e E_c\e^{-x}W$ bounds $W$ uniformly and gives $u\psi_q\le C\e^{-x}$ up to the crest, since the data on a fixed initial interval are uniformly bounded (\src{CapTightModel}{cap_tight_bounds}). Beyond the crest $\psi_q$ is exactly exponential. Comparison on $[B_q,B_q+2]$ with the constant potential $q^2$, followed on $[B_q+2,\infty)$ by comparison with $(q/2)^2$, bounds $\int_{B_q}^\infty u\psi_q$ by $2\e^4 W(B_q)$ (\src{PoschlCapExterior}{cap_exterior_overlap}). Thus $J_q(0)$ is bounded and $\log J_q(0)=o(q)$ (\src{PoschlCapOverlap}{capped_overlap_log_cost}).

\emph{Step 3: the observed zero-energy profile.} On \([0,R_c]\) the open potential is bounded uniformly, since \(q^2\operatorname{sech}^2(x-B_q)\le4\e^{2x}/c^2\). The Volterra equation therefore bounds \(s_0\) uniformly there, while \(s_0(x)\ge x\) and \(x_-(q)\ge r_c\) give a positive lower bound for its norm on $I_q$. Proposition~\ref{prop:c-weights} and Steps~1--2 give \(\log d_I/(\pi q)\to-2\) and \(\log d_s/(\pi q)\to-2\).

\emph{Step 4: the pole factor.} Write $\Lambda_q(k)=\partial_x f(k,0)$ and $r=\Re p_q$. Since $f(-r,\cdot)=\overline{f(r,\cdot)}$, the Wronskian $-2\ii r$ of $f(\pm r,\cdot)$ at the wall gives $2|F_q(r)\Lambda_q(r)|\ge2r$. On each closed disc $|k|\le r_0<1/2$ the series bound and Cauchy estimates give upper bounds $\exp(\pi q+o(q))$ for $F_q,\Lambda_q$ and their first two derivatives. Since $F_q(p_q)=0$, the secant estimate gives $|F_q(r)|\le |\Im p_q|\exp(\pi q+o(q))=\exp(-\pi q+o(q))$. The Wronskian then forces $|\Lambda_q(r)|=\exp(\pi q+o(q))$, and the derivative bound transfers this to $\Lambda_q(p_q)$. Conversely, the upper bound on $\Lambda_q(r)$ gives $|F_q(r)|\ge\exp(-\pi q-o(q))$. Taylor expansion from $p_q$ to $r$ has second-order error $O(|\Im p_q|^2\exp(\pi q+o(q)))$, so $|F_q'(p_q)|=\exp(\pi q+o(q))$. Consequently $\log|A_q|=o(q)$ (\src{PoschlSlopeResult}{cavity_pole_slope_actions}, \src{PoschlSlopeResult}{cavity_pole_factor_action}).

\emph{Step 5: the pole coupling.} On compact intervals, $V_q\to4\e^{2x}/c^2$ uniformly, so $s_{p_q}\to u_\infty$ locally uniformly, where $u_\infty$ is the regular solution for the potential $4\e^{2x}/c^2$ at energy $p_0(c)^2$. 
This solution is positive on $(0,\infty)$. For real $p$, $\Gamma(1-\ii p)=\overline{\Gamma(1+\ii p)}$ and $H_c(-p)=\overline{H_c(p)}$, so the equation $L_c(p_0)=0$ says $p_0\log c+\theta_c(p_0)\in\pi\mathbb Z$, where $\theta_c(p)$ is the continuous argument of $\Gamma(1+\ii p)H_c(p)$ with $\theta_c(0)=0$. For the first positive zero the value is $\pi$, by the proof of Lemma~\ref{lem:c-mode}. Since $|\theta_c(p)|\le Ap$ for $0\le p\le\frac12$, with $A$ independent of large $c$, we get $p_0\log c\le\pi+Ap_0$. Choose $R=\log c-(A+1)$. Then $p_0R\le\pi-p_0<\pi$, and $p_0<\e^{-(A+1)}=\e^R/c$ for large $c$, since $p_0\to0$. On $[0,R]$ the potential is nonnegative, so Sturm comparison with $\sin(p_0x)$ excludes a zero of $u_\infty$ in $(0,R]$. On $[R,\infty)$ we have $4\e^{2x}/c^2>p_0^2$, and for large $q$ also $V_q>\Re p_q^2$ on $[R,B_q]$, since $V_q(x)\ge\e^{2x}/c^2$ there. On this forbidden segment $|s_{p_q}|''\ge(V_q-\Re p_q^2)|s_{p_q}|$ wherever $s_{p_q}\ne0$, so $|s_{p_q}(y)|\le\max(|s_{p_q}(x)|,|s_{p_q}(B_q)|)$ for $R\le x\le y\le B_q$. At the pole $f(p_q,\cdot)=\partial_xf(p_q,0)\,s_{p_q}$, so by \eqref{eq:crest}, $Z_q=\e^{\pi q/2+o(q)}$ and Step~4, $|s_{p_q}(B_q)|=|f(p_q,B_q)|/|\partial_xf(p_q,0)|=\e^{-\pi q/2+o(q)}\to0$. In the limit $|u_\infty(y)|\le|u_\infty(x)|$ for $R\le x\le y$. A zero beyond $R$ would therefore force $u_\infty$ to vanish on a half-line, contradicting uniqueness for the initial-value problem (\src{PoschlGroundSign}{first_mode_nodeless}).

The pole overlap has a uniform tail estimate as well. On the rising flank $|s_{p_q}(x)|\le\e^{|\Im p_q|x}s_0(x)$ and $|p_q|\le1/2$ bound the integrand on $[T,B_q]$ by $C\e^{-x/2}$. On $[B_q,\infty)$ the exponential tail of the cap and the preceding exterior comparison, now applied after the factor $\e^{|\Im p_q|x}$ is included, give an integral bounded by $C \e^{B_q/2}W(B_q)/q=O(q^{-1/2})$ (\src{CapPoleTightTail}{capped_full_pole_tight}). For fixed $T\ge T_0$ the integral on $[0,T]$ has real part at least $\min_{[\delta,T_0]}u_\infty\int_\delta^{T_0}\psi_q-o_T(1)$ by compact convergence. The lower bound uses the fixed $T_0$ from Step~2, so $T$ can now be enlarged until the tail is smaller than half this bound. Thus $0<m_c\le|J_q(p_q)|\le M_c$ eventually (\src{PoschlPhysical}{capped_first_mode_coupling}). Compact convergence and $(0,r_c)\subset I_q\subset(0,R_c)$ bound $\|s_{p_q}\|_{L^2(I_q)}$ above and away from zero. Hence $\log a_j=o(q)$ for both observables.

\emph{Step 6: the crossing.} By \eqref{eq:c-width}, the two action hypotheses of Theorem~\ref{thm:action} hold with \(S=\pi q\). This proves eventual existence, uniqueness and \(X_j/(\pi q)\to10\). For the same normalized capped ground state and the same pole, the two unique envelope equations and the two limits are \src{PaperPoschlCrossing}{physical_allowed_and_survival_crossings}.

\emph{Step 7: the resonance action.} Since \(p_0(c)\log c\to\pi\), we have \(p_0(c)>2/c\) for all sufficiently large \(c\). As \(k_R\to p_0(c)\) and \(q/\cosh B_q<2/c\), \(0<b_-\) eventually. Put $A=(q^2/k_R^2-1)^{1/2}$ and set $\sinh(x-B_q)=A\sin\theta$. The integral becomes
\[
 S_R=k_R\int_{-\pi/2}^{\pi/2}
       \left(\frac{1+A^2}{1+A^2\sin^2\theta}-1\right)\dd\theta
     =\pi(q-k_R),
\]
where the last integral follows by $v=\tan\theta$. Thus $S_R/(\pi q)\to1$, in agreement with \src{PoschlTeller}{action_exact}, and both limits follow (\src{PhysicalActionResult}{ground_twilight_actions}).
\end{proof}
\section{Application D. Degenerate and thermal Fermi gases}\label{sec:fermi}

Keep the barrier of Assumption~\ref{ass:profile} and put $I=(0,a)$.
Before release the one-body orbitals are the Dirichlet modes of the closed well,
\[
 p_n=\frac{n\pi}{a},\qquad E_n=p_n^2,\qquad
 \phi_n(x)=\mathbf1_I(x)\sqrt{2/a}\,\sin(p_nx),\qquad n\ge1 .
\]
After release each mode evolves under the same half-line Hamiltonian $H_q$.
Write $u_{q,n}(t)=\mathbf1_I\e^{-\ii tH_q}\phi_n$ and use $\norm{\cdot}$ for
the norm in $L^2(I)$. Fix the occupations as $q\to\infty$ and assume
\begin{equation}\label{eq:fermi-weights}
 w_n\ge0,\qquad w_1>0,\qquad
 M_6=\sum_{n\ge1} n^6w_n<\infty,\qquad W=\sum_{n\ge1}\frac{w_n}{n^2}.
\end{equation}
In particular $0<w_1\le W\le\sum_n w_n\le M_6$. The mean number in the well is
\begin{equation}\label{eq:fermi-observable}
 N_{q,w}(t)=\sum_{n\ge1}w_n\norm{u_{q,n}(t)}^2 .
\end{equation}
Indeed, for a diagonal one-body density matrix
$\gamma_w=\sum_n w_n|\phi_n\rangle\langle\phi_n|$ the number is
$\operatorname{Tr}(\gamma_w\,\e^{\ii tH_q}\mathbf1_I\e^{-\ii tH_q})$.
For finite rank the trace gives the corresponding partial sum. By orthonormality the discarded
positive operator has trace norm $\sum_{n>L}w_n$, and the conjugated well projection has norm one.
This proves \eqref{eq:fermi-observable} by trace-norm convergence. A filled set of orbitals gives the
one-body density matrix of its Slater determinant. Lean indexes orbital $n$ by $n-1$. It takes the diagonal series
as the observable and proves its summability for every $q,t$
(\src{FermiGas}{meanWellNumber_summable}). The zero-extended Hilbert vectors,
their inner products and the identification of $n=1$ with the boxed preparation of
Section~\ref{sec:preparations} are \src{FermiGas}{modeVector_zero_extended},
\src{FermiGas}{modeVector_inner} and \src{FermiGas}{modeVector_ground}.

For the ground resonance of Theorem~\ref{thm:profile}, write $z_q=P_q^2$,
$\Gamma_q=-2\Im z_q$, $S_q=q\int_0^d\sqrt{U(x)}\,\dd x$ and $X=\Gamma_qt$.
We use the same window $I_q=\{t:8S_q\le X\le12S_q\}$ as in Section~\ref{sec:window}.
For each orbital define its source in the energy variable by
\[
 J_n(z)=\int_0^a s_z(y)\phi_n(y)\,\dd y,\qquad
 s_z(y)=\frac{\sin(\sqrt z\,y)}{\sqrt z},\qquad s_0(y)=y .
\]
Let $R_{q,n}$ denote \eqref{eq:pole-factor} with source $p\mapsto J_n(p^2)$, and put
\[
 B_{q,n}(x,z)=\frac{s_z(x)J_n(z)}{\pi F_q(\sqrt z)F_q(-\sqrt z)},\qquad
 D_{q,n}=\e^{-3\pi\ii/4}\frac{\sqrt\pi}{2}B_{q,n}(\cdot,0),\qquad
 d_{q,1}=\norm{D_{q,1}} .
\]
Thus the two-term approximation and its error are
\[
 M_{q,n}(t)=\e^{-\ii z_qt}R_{q,n}+t^{-3/2}D_{q,n},\qquad
 e_{q,n}(t)=u_{q,n}(t)-M_{q,n}(t).
\]

\begin{proposition}[Box sources and diagonal occupations]\label{prop:fermi-sources}
Each $J_n$ is entire. With $b_n=(-1)^{n+1}/n$ one has
\begin{equation}\label{eq:fermi-wronskian}
 (E_n-z)J_n(z)=(-1)^{n+1}\sqrt{2/a}\,p_n s_z(a),\qquad
 J_n(0)=b_nJ_1(0),\qquad D_{q,n}=b_nD_{q,1}.
\end{equation}
At the limiting first-pole energy,
$J_1(E_1)=\sqrt{a/2}/p_1$ and $J_n(E_1)=0$ for $n\ge2$.
For $n\ge2$ and $z\ne E_n$,
\begin{equation}\label{eq:fermi-ratio}
 J_n(z)=b_nL_n(z)J_1(z),\qquad L_n(z)=\frac{1-z/E_1}{1-z/E_n}.
\end{equation}
With $L_1=1$, the same relation holds for $n=1$. In particular, for large $q$,
$R_{q,n}=b_nL_n(z_q)R_{q,1}$. On the horizontal energy lines,
\begin{equation}\label{eq:fermi-strip-source}
 |J_n(E-\ii\delta)|\le C n^3(1+E)^{-3/2}
 \qquad(n\ge1,\ E\ge0,\ 0\le\delta\le1),
\end{equation}
with $C$ independent of $n,E,\delta$.
\end{proposition}
\begin{proof}
The power series for $s_z(y)$ converges locally uniformly in $z$ for $0\le y\le a$.
Since $s_z''=-zs_z$ and $\phi_n''=-E_n\phi_n$ in the well, the derivative of
$s_z'\phi_n-s_z\phi_n'$ is $(E_n-z)s_z\phi_n$. Its endpoint values give
\eqref{eq:fermi-wronskian} and $J_1(0)=\sqrt{2a}/p_1$. At $E_1$ the regular
solution is $\sin(p_1y)/p_1$, so orthogonality gives the two values above.
Eliminating $s_z(a)$ between the two Wronskians gives \eqref{eq:fermi-ratio},
including at zeros of $J_1$. For $|z|\le E_1/2$ one has $|1-z/E_n|\ge1/2$,
so $|L_n(z)-1|\le 2|z|/E_1$ uniformly in $n$. The integral defines $J_n$ at its removable
singularity $E_n$. These identities are \src{FermiGas}{modeSource_analytic},
\src{FermiGas}{modeSource_wronskian}, \src{FermiGas}{modeSource_zero},
\src{FermiGas}{modeSource_ratio} and \src{FermiGas}{modeSource_first_energy}. In particular the overlaps $|J_n(0)|$ are bounded uniformly in $n$ \src{FermiGas}{modeSource_zero_norm_le}.

For a single orbital on a momentum strip, $|\Im p|\le1$ gives
$|\sin(ap)|\le\e^a$. Once $|p|\ge2p_n$, one has
$|p^2-E_n|\ge3|p|^2/4$, so \eqref{eq:fermi-wronskian} gives
$|p|^3|J_n(p^2)|\le Cn$. The threshold in $|p|$ may depend on the orbital
(\src{FermiGas}{modeSource_high}).
For \eqref{eq:fermi-strip-source} write $p=\sqrt{E-\ii\delta}$.
Then $|\Im p|^2=(|E-\ii\delta|-E)/2\le1/2$. The representation
$s_z(y)=\int_0^y\cos(pv)\,\dd v$ gives a uniform bound for $J_n(z)$.
When $E\le2E_n$ this suffices since $(1+E)^{3/2}\le Cn^3$.
When $E>2E_n$, $|E_n-z|\ge E/2$ and $|p|\ge\sqrt E$ give
$|J_n(z)|\le CnE^{-3/2}$ by the Wronskian. Here $E>2E_1>0$, so replacing
$E$ by $1+E$ costs a fixed factor. The formal bound uses the equivalent
integrable weight $m_R$ of Section~\ref{sec:window}
(\src{FermiGas}{modeSource_strip_bound}).
\end{proof}

\begin{proposition}[Fixed-height number tail]\label{prop:fermi-fixed}
For each fixed height $q$, as $t\to\infty$,
\[
 \sum_{n\ge1}w_n\norm{t^{3/2}u_{q,n}(t)-D_{q,n}}^2\longrightarrow0,
 \qquad t^3N_{q,w}(t)\longrightarrow d_{q,1}^2 W .
\]
\end{proposition}
\begin{proof}
Fix $q$. The Jost product $F_q(\sqrt z)F_q(-\sqrt z)$ has a bounded inverse on a strip $\Re z\ge0$, $|\Im z|\le\delta_q$, with $0<\delta_q\le1$. On a bounded energy interval this follows from continuity and nonvanishing on the real axis. At high energy the fixed-profile transfer estimate bounds each inverse factor. The depth $\delta_q$ is common to all the orbitals.

Write $G_{q,n}(t,x)$ for the Fourier representative of $u_{q,n}(t)$ on the well. Divide its density by $n^3$ and shift to the lower edge of this strip. The free-well bounds on $s_z(x)$ and $\sqrt z\,s_z(x)$, together with the strip estimate for $J_n(z)/n^3$, give an integrable majorant $C_q(1+E)^{-3/2}$ on $z=E-\ii\delta_q$, uniformly in $x\in[0,a]$ and $n$. The divided density on $z=-\ii s$ is bounded by $C_q\sqrt{s}$ for $0\le s\le\delta_q$. Thus the two pieces are bounded in modulus by $C_q\e^{-\delta_q t}$ and $C_q\int_0^{\delta_q}\e^{-st}\sqrt{s}\,\dd s\le C_q(\sqrt\pi/2)t^{-3/2}$. Restoring $n^3$ gives constants $C_q',T_q$ such that
\[
 t^{3/2}|G_{q,n}(t,x)|\le C_q' n^3
 \qquad(t\ge T_q,\ x\in[0,a],\ n\ge1).
\]
This is \src{FermiGas}{fixed_scaled_majorant}.

For each $n$ the fixed-profile endpoint theorem gives $t^{3/2}G_{q,n}(t,x)\to D_{q,n}(x)$ pointwise, and $t^{3/2}u_{q,n}(t)\to D_{q,n}$ in $L^2(0,a)$ (\src{FermiGas}{fixed_mode_strong}). Taking the pointwise limit in the bound above gives $|D_{q,n}(x)|\le C_q' n^3$. Consequently the squared spatial error, after multiplication by $w_n$, is bounded by $4aC_q'^2w_n n^6$ for $t\ge T_q$. The scaled number summand $w_n t^3\norm{u_{q,n}(t)}^2$ is bounded by $aC_q'^2w_n n^6$. Both majorants are summable since $M_6<\infty$. Dominated convergence for series now gives the two limits, using $\norm{D_{q,n}}=d_{q,1}/n$ for the second. The respective statements are \src{FermiGas}{weighted_fixed_height_wave} and \src{FermiGas}{weighted_fixed_height}.
\end{proof}

\begin{theorem}[Weighted moving-window remainder]\label{thm:fermi-window}
Let the barrier satisfy Assumption~\ref{ass:profile}, and let the occupations be fixed and satisfy \eqref{eq:fermi-weights}. Take the ground pole of Theorem~\ref{thm:profile} and the window $I_q$ defined above. Put $Q_q(t)=\sum_{n\ge1}w_n\norm{u_{q,n}(t)-M_{q,n}(t)}^2$ and $N^{\rm lead}_{q,w}(t)=\sum_{n\ge1}w_n\norm{M_{q,n}(t)}^2$, with the norm in $L^2(0,a)$. For all sufficiently large $q$, both sums converge on $I_q$, all denominators below are positive, and
\begin{align}
 \sup_{t\in I_q}\frac{Q_q(t)}{d_{q,1}^2 W t^{-3}}&\longrightarrow0 ,
     \label{eq:fermi-wave}\\
 \sup_{t\in I_q}\frac{|N_{q,w}(t)-N^{\rm lead}_{q,w}(t)|}{N^{\rm lead}_{q,w}(t)}
     &\longrightarrow0 . \label{eq:fermi-number}
\end{align}
\end{theorem}
\begin{proof}
\emph{The common contour.} Testing the real-axis resolvent jump against an integrable detector in the well gives the Fourier integral of $\sqrt E\,B_{q,n}(x,E)$. The compact-energy Jost bound and the high-energy estimate of Proposition~\ref{prop:fermi-sources} give joint absolute integrability in detector position and energy. The argument of Proposition~\ref{prop:green-rep} therefore identifies this integral with $u_{q,n}(t)$ in $L^2(0,a)$ \src{FermiGas}{mode_evolution_eq_green}. The strip of Proposition~\ref{prop:decomposition} is selected by the barrier alone. Applying its contour shift to each entire source gives on this strip
\[
 u_{q,n}(t)=\e^{-\ii z_qt}R_{q,n}+V_{q,n}(t)+H_{q,n}(t).
\]
Here $V_{q,n}$ is the descending segment and $H_{q,n}$ the horizontal ray at depth $2\Gamma_q$. The equality holds for all modes at the same barrier heights \src{FermiGas}{mode_unitary_contour}. In particular every exact residue, including an excited orbital's residue, enters $M_{q,n}$ throughout the window.

\emph{The descending segment.} Normalize the energy source by $j_n(z)=J_n(z)/J_n(0)$. The denominator-cleared identity in Proposition~\ref{prop:fermi-sources} gives
\[
 (1-z/E_n)j_n(z)=s_z(a)/a .
\]
Since $E_n\ge E_1>0$, $j_{n(q)}(Z(q))\to1$ for every choice of $n(q)$ and every $Z(q)\to0$ \src{FermiGas}{unitSource_path}. Apply the proof of Lemma~\ref{lem:moving-vertical} to this normalized source. The convergence of the scaled denominator at the shrinking cut and the integrable weight $\e^{-v}\sqrt v$ after $v=st$ give the normalized cut estimate uniformly in $x$ and in $\Gamma_qt\ge8S_q$. It is uniform in $n$ as well. Indeed, a failure at arbitrarily large heights would select a mode $n(q)$ violating that same estimate there. The cut integral and its endpoint coefficient are linear in the source. Restoring $|J_n(0)|=|J_1(0)|/n$ thus gives
\begin{equation}\label{eq:fermi-cut}
 \sup_{\substack{n\ge1,\;0\le x\le a\\t\in I_q}}
 nK_q^2\,\big|t^{3/2}V_{q,n}(t,x)-D_{q,n}(x)\big|\longrightarrow0
 \qquad\src{FermiGas}{mode_cut_compare}.
\end{equation}

\emph{The horizontal ray.} Write $z=E-2\ii\Gamma_q$. Each inverse Jost factor on this ray is bounded by $K_q^2$ for large $q$. Also $|\sqrt z\,s_z(x)|\le C$ on the well, and $|J_n(z)|\le Cn^3(1+E)^{-3/2}$. Integrating in $E$ and taking the modulus of the Fourier phase gives, uniformly in $x$ and $n$,
\[
 |H_{q,n}(t,x)|\le Cn^3 K_q^4\e^{-2X},\qquad X=\Gamma_qt
 \qquad\src{FermiGas}{mode_bottom_bound}.
\]
To see that the exponential is sufficient, use $K_q^2\Gamma_q\to4p_1^3/a$ and $X\le12S_q$ to get $t\le C S_qK_q^2$. The other edge $X\ge8S_q$ now gives
\[
 K_q^{12} t^3\e^{-4X}\le C S_q^3 K_q^{18}\e^{-32S_q}\longrightarrow0
\]
by $\log K_q/S_q\to1$. Equivalently, $K_q^2t^{3/2}|H_{q,n}|/n^3$ tends to zero uniformly. The formal proof applies the time-window estimate of Section~\ref{sec:window} with $K_q^6\le K_q^{10}$ for $K_q\ge1$ \src{FermiGas}{mode_horizontal_small}.

\emph{The weighted sum.} We have $\liminf_{q\to\infty} K_q^2d_{q,1}>0$ by Proposition~\ref{prop:overlaps} and Theorem~\ref{thm:profile}. The passage to the well norm costs at most $\sqrt a$. Hence each $\eta>0$ admits one height threshold for which
\[
 \norm{u_{q,n}(t)-M_{q,n}(t)}
 \le d_{q,1}t^{-3/2}\eta(n^{-1}+n^3)
 \quad(n\ge1,\ t\in I_q)
 \qquad\src{FermiGas}{uniform_orbital_window}.
\]
After squaring, every partial sum for $Q_q(t)$ is bounded by
$2\eta^2 d_{q,1}^2t^{-3}(W+M_6)$. The nonnegative full series converges by comparison. The normalized sum is at most $2\eta^2(1+M_6/W)$ on the entire window. More generally, bounds $a_q/n+b_qn^3$ for the normalized orbital errors give $2a_q^2+2b_q^2M_6/W$, which tends to zero if $a_q,b_q\to0$ \src{FermiGas}{weighted_window_limit}. Taking $\eta$ arbitrarily small proves \eqref{eq:fermi-wave} \src{FermiGas}{weighted_window_estimate}, \src{FermiGas}{weighted_window_wave}. The width is positive for large $q$, so $8S_q/\Gamma_q$ lies in $I_q$, and $d_{q,1}^2Wt^{-3}>0$ there and throughout the window \src{FermiGas}{weighted_window_domain}.

\emph{The number observable.} Each $M_{q,n}$ is a linear combination of $s_{z_q}(x)$ and $x$. Their spatial Gram bound in Section~\ref{sec:window} is uniform over both complex coefficients. Since $D_{q,n}=(-1)^{n+1}D_{q,1}/n$, applying that bound before summation gives $N^{\rm lead}_{q,w}(t)\ge c\,d_{q,1}^2Wt^{-3}$, with $c>0$ independent of $q,n,t$. The leading series converges since $\norm{M_{q,n}}^2\le2\norm{u_{q,n}}^2+2\norm{u_{q,n}-M_{q,n}}^2$ \src{FermiGas}{weighted_model_lower}. For any $\alpha>0$, the reverse triangle inequality and $2ab\le\alpha a^2+\alpha^{-1}b^2$ give
\[
 |N_{q,w}-N^{\rm lead}_{q,w}|
 \le \alpha N^{\rm lead}_{q,w}+(1+\alpha^{-1})Q_q .
\]
Divide by $N^{\rm lead}_{q,w}$, use \eqref{eq:fermi-wave}, and send $\alpha$ to zero. This proves \eqref{eq:fermi-number}, retaining the pole--threshold interference within each orbital \src{FermiGas}{weighted_window_number_estimate}, \src{FermiGas}{weighted_window_number}.
\end{proof}

\begin{corollary}[Degenerate and thermal occupations]\label{cor:fermi-crossing}
Put $A_{q,w}^2=\sum_{n\ge1}w_n\norm{R_{q,n}}^2$, $d_{q,w}=d_{q,1}\sqrt W$ and $\mathcal B=W/w_1$. For all sufficiently large $q$ the number envelopes have a unique crossing $X_{q,w}>3$,
\[
 A_{q,w}^2\e^{-X_{q,w}}=d_{q,w}^2(\Gamma_q/X_{q,w})^3 .
\]
If $X_{q,\mathrm{box}}$ denotes the late crossing for one boxed ground orbital of unit weight on the same barrier, then
\[
 \frac{X_{q,w}^3\e^{-X_{q,w}}}{(\Gamma_q/E_1)^5}\longrightarrow\frac{\pi}{96}\,\mathcal B,
 \qquad \frac{X_{q,w}}{S_q}\longrightarrow10,
 \qquad X_{q,w}-X_{q,\mathrm{box}}\longrightarrow-\log\mathcal B .
\]
In particular $X_{q,w}/\Gamma_q\in I_q$ eventually. For $N\ge1$ filled box orbitals per spin species, $\mathcal B=\sum_{n=1}^N n^{-2}$. For fixed Fermi--Dirac occupations, $1\le\mathcal B\le\pi^2/6$.
\end{corollary}
\begin{proof}
The residue formula gives $\norm{R_{q,n}}=b_q|J_n(z_q)|$ with the same $b_q$ for all $n$, as in \eqref{eq:profile-weights}. On each closed energy disk $|J_n(z)|$ has a common bound, since $s_z(y)$ is bounded on the product of the disk and $[0,a]$ and $|\phi_n(y)|\le\sqrt{2/a}$. Thus the squared residue series is summable at each fixed height \src{FermiGas}{pole_summable}. As $\sum_n w_n<\infty$, the intensity $\sum_n w_n|J_n(z)|^2$ is continuous (\src{FermiGas}{sourceIntensity_continuous}). At $E_1$ only the ground overlap contributes. Since $z_q\to E_1$ and $b_q|J_1(z_q)|\to1$ by Proposition~\ref{prop:overlaps}, we obtain $A_{q,w}^2\to w_1$. At threshold the exact source ratios give $\sum_n w_n\norm{D_{q,n}}^2=d_{q,1}^2W$. These two coefficients are computed in \src{FermiGas}{weighted_pole_square}, \src{FermiGas}{weighted_pole_limit} and \src{FermiGas}{weighted_tail}.

Both coefficients are eventually positive. Proposition~\ref{prop:overlaps} gives $d_{q,1}/\Gamma_q\to c_a$. Hence the constant on the right in $X^3\e^{-X}=\Gamma_q^3d_{q,w}^2/A_{q,w}^2$ tends to zero through positive values. The left side decreases strictly from $27\e^{-3}$ to zero on $[3,\infty)$, proving existence and uniqueness of the late root. Dividing this identity by $(\Gamma_q/E_1)^5$ gives the limit $E_1^5 c_a^2 W/w_1$. Substitution of $E_1=(\pi/a)^2$ and $c_a=a^5/(4\sqrt{6\pi}\,\pi^4)$ gives $E_1^5 c_a^2=\pi/96$ (\src{FermiGas}{fifth_power_crossing}).

Write $L_{q,w}=2\log(A_{q,w}/d_{q,w})+3\log(1/\Gamma_q)$ and use $L_{q,\mathrm{box}}$ for the one-orbital balance data. The prefactor limits give $L_{q,w}-L_{q,\mathrm{box}}\to-\log\mathcal B$. Both quantities diverge and their ratio tends to one. Subtracting the two expansions $X=L+3\log L+o(1)$ from \eqref{eq:rootrefine} yields the asserted shift, including its sign. The boxed limit $X_{q,\mathrm{box}}/S_q\to10$ and $S_q\to\infty$ give the same coefficient for $X_{q,w}$. These conclusions and membership in the moving window are \src{FermiGas}{weighted_twilight}.

For $w_n=\mathbf1_{\{n\le N\}}$ the factor is the finite sum stated above \src{FermiGas}{filled_factor}, and the weighted wave estimate specializes to \src{FermiGas}{filled_window_wave}. A single orbital recovers the boxed result. Two filled orbitals multiply the fixed-height number-tail coefficient by $5/4$ and advance the late crossing by $\log(5/4)+o(1)$ in lifetime units (\src{FermiGas}{single_thresholdMass}, \src{FermiGas}{two_thresholdMass}, \src{FermiGas}{filled_box_twilight}). For $\beta>0$, $\mu\in\R$ and spin multiplicity $g_s\ge1$, the closed box gives
\[
 w_n=\frac{g_s}{1+\exp\{\beta(E_1n^2-\mu)\}}
 \le g_s\e^{\beta\mu}\e^{-\beta E_1 n^2}.
\]
The sixth moment is finite by comparison with $\sum_{n\ge1}n^6\e^{-\beta E_1 n}$. The factor $g_s$ cancels from $W/w_1$. Since $0<w_n\le w_1$, the ground summand gives the lower bound $1$, and summing $n^{-2}$ gives the upper bound $\pi^2/6$. Thus the limiting advance is at most $\log(\pi^2/6)$ in lifetime units. The occupation and crossing are \src{FermiGas}{fermiDirac_isOccupation} and \src{FermiGas}{fermi_dirac_twilight}. The corresponding unitary wave and number estimates are \src{FermiGas}{fermi_dirac_window_wave} and \src{FermiGas}{fermi_dirac_window_number}.
\end{proof}

\subsection*{Acknowledgments}
I thank Dr.\ Micha\l{} Wrochna for valuable discussions and suggestions concerning the mathematical theorems of this work, and for his support in their development.

\subsection*{AI use}
Claude Fable~5.2 (Anthropic) and \mbox{GPT-6.2}~Astra (OpenAI) were used to construct and compile the Lean~4 code of the companion formalization~\cite{Lean}. The paper was prepared with AI assistance.

\clearpage
\section*{Index of formal results}
The entries identify compiled declarations by source module and name. The citation audit of the companion project writes the file \nolinkurl{verification/statement-types.txt}, which gives their Lean types for each numbered statement, including its quantified hypotheses.
\par\begingroup\small\raggedright
\smallskip\noindent\textit{The operator and its Green kernel}\par
\leanentry{PaperGreen}{hamiltonian_eq_closure}
\leanentry{PaperGreen}{hamiltonian_selfAdjoint}
\leanentry{PaperGreen}{hamiltonian_nonnegative}
\leanentry{SobolevDomain}{hamiltonian_domain_eq}
\leanentry{SobolevDomain}{integral_deriv_mul_primitive}
\leanentry{SobolevDomain}{core_interpolation}
\leanentry{SobolevDomain}{rep_of_free_closure}
\leanentry{SobolevDomain}{free_graph_of_rep}
\leanentry{SobolevDomain}{H2Rep.boundary_unique}
\leanentry{SobolevDomain}{hamiltonian_graph_iff}
\leanentry{SobolevWeak}{IsPrimitive.hasWeakDeriv}
\leanentry{SobolevWeak}{eq_const_of_hasWeakDeriv_zero}
\leanentry{SobolevWeak}{hasWeakDeriv_rep}
\leanentry{SobolevWeak}{h2weak_eq}
\leanentry{SobolevWeak}{hamiltonian_domain_eq_weak}
\leanentry{OperatorSpectrum}{mem_opResolventSet_of_shiftBound}
\leanentry{OperatorSpectrum}{opSpectrum_im}
\leanentry{OperatorSpectrum}{opSpectrum_ge}
\leanentry{OperatorSpectrum}{opSpectrum_min}
\leanentry{OperatorSpectrum}{opSpectrum_isLeast}
\leanentry{MovingUnitaryGroup}{integerYosidaFlow_tendsto}
\leanentry{PaperUnitaryGroup}{unitary_time_add}
\leanentry{PaperUnitaryGroup}{unitary_time}
\leanentry{PaperUnitaryGroup}{unitary_generator_graph}
\leanentry{PaperDirichletFamily}{hamiltonian_eq}
\leanentry{PaperMeasurablePrimitive}{ae_hasDerivAt_primitive}
\leanentry{PaperMeasurableTransfer}{State.schrodinger_ae}
\leanentry{PaperAnalyticTransfer}{column_entire}
\leanentry{PaperMeasurableTransfer}{column_det}
\leanentry{PaperMeasurableGreen}{jost_data}
\leanentry{PaperMeasurableGreen}{jost_exterior}
\leanentry{PaperMeasurableGreen}{jost_wronskian}
\leanentry{PaperMeasurableResolvent}{measurable_kernel_graph}
\leanentry{PaperPhysicalResolvent}{jost_nonreal_ne_zero}
\leanentry{PaperPhysicalResolvent}{jost_upper_ne_zero}
\leanentry{PaperPhysicalResolvent}{measurable_resolvent_kernel}
\leanentry{PaperSignedResolvent}{signed_negative_resolvent_kernel}
\leanentry{PaperSignedResolvent}{physical_inverse_iff}
\leanentry{PaperNegativeResolvent}{negative_resolvent_kernel}
\leanentry{PaperResolventL2}{measurable_resolvent_kernel_L2}
\leanentry{PaperKernelDensity}{kernel_rep_of_dense}
\leanentry{PaperMeasurableKernelBound}{kernel_exponential_bound}
\leanentry{PaperAnalyticTransfer}{ordered_kernel_meromorphic}
\leanentry{PaperMeasurableTransfer}{measurable_jump}
\leanentry{PaperGreenAlgebra}{pair_nonzero}
\leanentry{PaperKernelBoundary}{jost_real_ne_zero}
\leanentry{PaperGreen}{finite_profile_jump}
\leanentry{PaperKernelBoundary}{physical_boundary_jump}
\leanentry{PaperLocalStone}{compact_energy_stone}
\leanentry{MovingUnitaryDampedStone}{fourierInv_dampedEvolutionMatrixElement}
\leanentry{MovingUnitaryStoneBoundary}{evolution_eq_boundary_jump}
\leanentry{AbstractStone}{fourierInv_dampedMatrixElement}
\leanentry{AbstractStone}{evolution_eq_boundary_jump}
\leanentry{PaperPhysicalResolvent}{physical_kernel_jump}
\smallskip\noindent\textit{The threshold criterion}\par
\leanentry{PaperCriteria}{whole_ray_integrable}
\leanentry{PaperThresholdSupplement}{local_rank_one_threshold}
\leanentry{OrthogonalPreparation}{ABCFormal.exists_boxed_zero_overlap}
\leanentry{PaperCriteria}{overlap_barycenter_mem}
\leanentry{StripFourier}{fullFourier_strip_endpoint}
\leanentry{PaperThresholdSupplement}{strip_local_sqrt_endpoint}
\leanentry{PaperThresholdSupplement}{fourier_from_threshold}
\leanentry{WholeRay}{whole_cut_of_local_continuity}
\leanentry{Criteria}{leading_ne_zero_iff}
\leanentry{FourierEndpoint}{fourierLead_phase}
\smallskip\noindent\textit{The envelope crossing}\par
\leanentry{PaperCriteria}{late_envelope_iff}
\leanentry{Action}{lateRoot_refined}
\leanentry{Action}{lateRoot_ratio}
\leanentry{Action}{coefficient_ten_iff}
\leanentry{Action}{coefficient_of_two_actions}
\leanentry{Action}{eventually_unique_envelope}
\leanentry{PaperThresholdSupplement}{exists_crossing_ten_iff}
\leanentry{ProfileUniversality}{action_matching_iff}
\leanentry{PaperThresholdSupplement}{family_local_threshold_crossing}
\leanentry{WholeCriteria}{whole_ray_twilight}
\smallskip\noindent\textit{Barrier profiles and preparations}\par
\leanentry{PaperCriteriaProfile}{finiteProfile_of_cells}
\leanentry{PaperProfileRealization}{barrier_of_cells}
\leanentry{ProfileTransferGrowth}{positive_monotone}
\leanentry{PaperCriteriaProfile}{column_growth_weighted}
\leanentry{ProfileAction}{cell_estimate}
\leanentry{ProfileTerminal}{slope_profile_action}
\leanentry{ProfileTerminal}{terminal_inverse_impedance}
\leanentry{ProfileModel}{K_top}
\leanentry{ProfileModel}{log_transfer}
\leanentry{ProfileEnergyLimits}{uniform_energy}
\leanentry{ProfileEnergyCompanion}{four_paths}
\leanentry{ProfilePropagation}{actual_asymptotic}
\leanentry{ProfilePole}{normalizedWall_uniform}
\leanentry{ProfilePole}{select_first}
\leanentry{ProfilePole}{secant_limit}
\leanentry{ProfilePole}{width_limit}
\leanentry{ProfilePole}{physical_first_pole}
\leanentry{ProfileModel}{exists_ground_pole}
\leanentry{ProfileModel}{pole_weight_limit}
\leanentry{ProfileResonanceAction}{action_gap}
\leanentry{ProfileModel}{source_twilight}
\leanentry{PaperProfileRealization}{unitary_twilight_of_cells}
\leanentry{ProfileWellSource}{well_supported_twilight}
\leanentry{ProfileWellSource}{positive_well_twilight}
\leanentry{PaperProfileRealization}{robin_column_bounds}
\leanentry{ProfilePoleCap}{cap_endpoint}
\leanentry{PaperCriteriaProfile}{robin_reduction}
\leanentry{PaperGreenCap}{capped_eigenvector}
\leanentry{PaperCriteriaForm}{cap_rayleigh_complex_form_domain}
\leanentry{PaperCriteriaDomain}{positive_mode_mem_dirichletFormDomain}
\leanentry{ProfileCapVariational}{finite_profile_rayleigh_core}
\leanentry{ProfilePoleCapExpectation}{physical_expectation}
\leanentry{PaperCriteriaForm}{cap_rayleigh_form_domain}
\leanentry{PaperCriteriaDomain}{physical_form_minimizer}
\leanentry{PaperSpectralMinimum}{vanishing_mem_dirichletFormDomain}
\leanentry{PaperSpectralMinimum}{hamiltonian_form_lower_bound}
\leanentry{PaperSpectralMinimum}{capped_ground_spectrum_min}
\leanentry{ProfileCapResult}{exists_capped_ground}
\leanentry{ProfilePoleCapGround}{actual_ground}
\leanentry{ProfileCapMass}{inverse_integral}
\leanentry{ProfileCapMass}{uniform_barrier}
\leanentry{ProfileCapTotalMass}{physical_cap_mass_limit}
\leanentry{PaperCriteriaCap}{cappedVector_tendsto_boxedVector}
\leanentry{ProfileCap}{full_pairing}
\leanentry{MovingCapEnergy}{moving_capEnergy_path}
\leanentry{ProfileCapStrength}{capped_prefactors}
\leanentry{ProfileCapExact}{matched_prefactors}
\leanentry{ProfileCommon}{common_twilight}
\smallskip\noindent\textit{The moving unitary window}\par
\leanentry{MovingTwilight}{exact_unitary_twilight}
\leanentry{MovingHighVolterra}{wave_compare}
\leanentry{PaperVolterra}{outgoing_compare_sharp}
\leanentry{MovingHighFlux}{jost_slope_upper}
\leanentry{MovingHighFlux}{jost_flux}
\leanentry{MovingPhysicalSheet}{jost_physical_ne_zero}
\leanentry{ProfilePositiveThreshold}{threshold_wall_pos}
\leanentry{MovingHighStrip}{jost_strip}
\leanentry{MovingLow}{compact_strip}
\leanentry{MovingBoundaryObservation}{scalarJump_eq_observed}
\leanentry{MovingBoundaryKernel}{observed_boundary_continuous}
\leanentry{MovingUnitaryObservation}{well_ae_from_tests}
\leanentry{PaperEvolutionSupplement}{boxed_spectral_representation}
\leanentry{PaperEvolutionSupplement}{capped_spectral_representation}
\leanentry{PaperEvolution}{boxed_uniform_energy}
\leanentry{PaperEvolution}{capped_uniform_energy}
\leanentry{MovingBottom}{robin_cancel}
\leanentry{MovingBottomSlab}{cap_denominator}
\leanentry{MovingBottomApply}{capWeight_eventually}
\leanentry{MovingBottomResult}{bottom_box}
\leanentry{MovingBottomResult}{bottom_cap}
\leanentry{MovingStrip}{boxed_exact_moving_cut}
\leanentry{PaperEvolution}{capped_closed_well_contour}
\leanentry{MovingContour}{norm_horizontal_le}
\leanentry{MovingVertical}{moving_vertical_box}
\leanentry{MovingVertical}{moving_vertical_cap}
\leanentry{MovingProbability}{coercive}
\leanentry{ProfileActionRay}{axis_strip}
\leanentry{ProfileActionL2}{source_strong_L2}
\leanentry{ProfileStrongResult}{boxedGreenEvolution_strong}
\leanentry{ProfileStrongResult}{capped_ground_strong}
\leanentry{PaperEvolution}{boxed_unitary_strong}
\leanentry{PaperEvolution}{matched_unitary_strong}
\leanentry{PaperEvolution}{matched_lead_ne_zero}
\leanentry{MovingUnitaryPhysical}{boxed_evolution_eq_green}
\leanentry{MovingUnitaryPhysical}{capped_evolution_eq_green}
\leanentry{PaperEvolution}{capped_unitary_strong}
\smallskip\noindent\textit{The square barrier}\par
\leanentry{PaperOffsetSquare}{zero_columns}
\leanentry{PaperOffsetSquare}{square_transfer}
\leanentry{PaperOffsetSquare}{width_prefactor}
\leanentry{PaperSquareMatching}{match_exit}
\leanentry{PaperOffsetSquare}{exterior_threshold_product}
\leanentry{PaperSquareMatching}{incoming_energy_derivative}
\leanentry{PaperSquareMatching}{matched_pole_product}
\leanentry{PaperSquareMatching}{inverse_threshold_prefactor}
\leanentry{PaperSquareMatching}{prepared_ratio_prefactor}
\leanentry{PaperOffsetSquare}{lambert_lower_characterization}
\leanentry{PaperSquareMatching}{lambert_argument}
\leanentry{PaperSquareMatching}{lambert_log_scale}
\leanentry{PaperSquareMatching}{resonance_momentum_ratio}
\leanentry{PaperOffsetSquare}{physical_time_conversion}
\smallskip\noindent\textit{The offset square barrier}\par
\leanentry{PaperOffsetSupplement}{cap_matching_unique}
\leanentry{PaperOffsetSupplement}{cap_ground_realization}
\leanentry{PaperOffsetSpectral}{matched_green_jump}
\leanentry{SquareAxis}{delta_pos_real}
\leanentry{SquareCapped}{capFullOverlap_eq}
\leanentry{CapSpectrumProjection}{capSpectrum_spatial}
\leanentry{CapSpectrumIdentity}{capSpectrum_identity}
\leanentry{CapDoubleGreen}{cap_double_green_positive}
\leanentry{SquareHigh}{high_strip_control}
\leanentry{PaperOffset}{high_energy_numerators}
\leanentry{PaperOffsetCapResolvent}{actual_resolvent}
\leanentry{PaperOffsetCapPair}{physical_scalar}
\leanentry{PaperOffsetRemoval}{scalar_regularized_jump}
\leanentry{PaperOffsetBoxStone}{boxed_unitary_fourier}
\leanentry{PaperOffsetCapStone}{capped_unitary_survival}
\leanentry{PaperOffsetBoxPhysical}{physical_boxed_survival}
\leanentry{PaperOffsetCapPhysical}{physical_capped_survival}
\leanentry{PaperPointObservation}{well_representative_unique}
\leanentry{PaperOffsetCapTestLimit}{tested_boundary}
\leanentry{PaperOffsetPointPhysical}{physical_capped_point_endpoint}
\leanentry{SquareGlobal}{full_ground_survival_endpoint}
\leanentry{CapFullEndpoint}{capped_first_full_endpoints}
\leanentry{PaperEnergyTranslation}{offset_unitary}
\leanentry{PaperOffsetBoxPhysical}{physical_boxed_endpoint}
\leanentry{PaperOffsetCapPhysical}{physical_capped_endpoint}
\leanentry{OffsetBranch}{exists_physical_offset_ground}
\leanentry{OffsetPole}{first_width_rescaled}
\leanentry{OffsetResidue}{signedResidue_limit}
\leanentry{CapWave}{outsideOverlap_bound}
\leanentry{PaperOffsetCapPole}{outgoing_scalar_residue}
\leanentry{CapScalarResult}{physical_capped_scalar_twilight}
\leanentry{PaperOffsetBoxPole}{boxedScalar_resolvent}
\leanentry{PaperOffsetBoxPole}{boxedScalar_meromorphic}
\leanentry{ResonanceAction}{boxed_crossing_per_resonance_action}
\leanentry{CapActionResult}{capped_survival_resonance_action}
\leanentry{PaperOffset}{common_scalar_crossings}
\leanentry{PaperOffsetBoxPole}{boxed_physical_pole_crossing}
\leanentry{PaperOffsetCapPole}{capped_physical_pole_crossing}
\leanentry{SquareCut}{matched_local_cut_limit}
\leanentry{OffsetPoint}{point_envelope_ten}
\leanentry{SquareCut}{width_envelope_of_pole_data}
\leanentry{Square}{wide_slope_limit}
\leanentry{PaperOffsetColumns}{kernel_at_sites}
\leanentry{PaperOffsetEvolution}{below_floor_resolvent}
\leanentry{PaperOffsetSpectral}{physical_endpoint}
\leanentry{PaperOffsetCapScalar}{scalar_jump}
\leanentry{PaperOffsetRemoval}{scalar_regularized}
\smallskip\noindent\textit{The displaced P\"oschl--Teller barrier}\par
\leanentry{PaperPoschlResolvent}{jost_nonreal_physical}
\leanentry{PaperPoschlResolvent}{canonical_green_resolvent}
\leanentry{PaperPoschlResolvent}{jost_upper_physical}
\leanentry{PaperPoschlResolvent}{kernel_exponential_bound}
\leanentry{PaperPoschlResolventL2}{canonicalGreen_row_memLp_upper}
\leanentry{PaperPoschlResolventL2}{canonical_green_resolvent_L2_upper}
\leanentry{PaperPoschl}{gauss_uniform_moments}
\leanentry{PaperPoschl}{rightJost_analytic_halfPlane}
\leanentry{PaperPoschl}{gauss_schrodinger_halfPlane}
\leanentry{PaperPoschl}{gauss_outgoing_halfPlane}
\leanentry{PoschlSeries}{profile_zero_ge_one}
\leanentry{PoschlPhysicalDensity}{canonical_green_jump}
\leanentry{PoschlCut}{matched_local_cut_limit}
\leanentry{PoschlFourier}{kernel_window_endpoint}
\leanentry{PoschlPhysicalLimit}{crestValue_gamma}
\leanentry{PoschlPhysicalLimit}{crestSlope_gamma}
\leanentry{PoschlPhysicalLimit}{finiteWall_factor}
\leanentry{PoschlGroundPole}{physical_wall_local_limit}
\leanentry{PaperGaussLimit}{threshold_coeff_limit}
\leanentry{PaperGaussLimit}{abel_mean_limit}
\leanentry{PaperPoschlWall}{crest_wronskian_exact}
\leanentry{PaperPoschlWall}{gammaWall_local_limit}
\leanentry{PaperPoschlWall}{gammaWall_zero}
\leanentry{PaperPoschlWall}{gammaWall_analytic}
\leanentry{PoschlLowMode}{exists_first_limiting_mode}
\leanentry{PoschlCappedExistence}{exists_capped_preparation}
\leanentry{CapGroundExist}{uniform_wall_positive}
\leanentry{PaperPoschlGroundDomain}{exists_capped_ground_realization}
\leanentry{PaperSpectralMinimum}{crest_ground_spectrum_min}
\leanentry{PaperSpectralMinimum}{exists_crest_ground_spectrum_min}
\leanentry{PaperPoschl}{capped_mass_tail}
\leanentry{PaperPoschl}{capped_energy_lower}
\leanentry{PoschlTurning}{capped_allowed_edge_bounds}
\leanentry{PoschlGroundPole}{physical_lowest_near_real_width}
\leanentry{PoschlExterior}{width_relative_mass}
\leanentry{PoschlExterior}{exterior_normSq_action}
\leanentry{PoschlMassUpper}{rawMass_bound}
\leanentry{PoschlLaunch}{launch_bounds}
\leanentry{PoschlMassResult}{cavity_mass_action}
\leanentry{PaperPoschlResolvent}{canonical_green_integrable_resolvent}
\leanentry{PaperPoschlSurvivalResolvent}{regular_strip_bound}
\leanentry{PaperPoschlSurvivalResolvent}{projected_continuousAt}
\leanentry{PaperPoschlSurvivalResolvent}{projected_actual_resolvent}
\leanentry{PaperDirichletFamily}{negative_jump_bound}
\leanentry{PaperPoschlUnitary}{full_survival_unitary}
\leanentry{PoschlCapTransform}{fullWaveProjection_high}
\leanentry{PoschlAxis}{jost_compact_energy_strip}
\leanentry{PoschlFullFourier}{pair_full_endpoint}
\leanentry{PoschlCapGreenFourier}{fullCapFourier}
\leanentry{PoschlCapDetector}{capped_detector_fourier_endpoint}
\leanentry{PoschlFullResidue}{full_projected_source_residue}
\leanentry{PoschlPhysicalObservables}{capped_resolvent_residue}
\leanentry{PaperPoschlMeromorphic}{projected_meromorphic}
\leanentry{PaperPoschlMeromorphic}{projected_capped_residue}
\leanentry{PoschlCavity}{cavity_wall_lower}
\leanentry{PoschlCavity}{cavity_wall_log_limit}
\leanentry{CapTightModel}{cap_tight_bounds}
\leanentry{PoschlCapExterior}{cap_exterior_overlap}
\leanentry{PoschlCapOverlap}{capped_overlap_log_cost}
\leanentry{PoschlSlopeResult}{cavity_pole_slope_actions}
\leanentry{PoschlSlopeResult}{cavity_pole_factor_action}
\leanentry{PoschlGroundSign}{first_mode_nodeless}
\leanentry{CapPoleTightTail}{capped_full_pole_tight}
\leanentry{PoschlPhysical}{capped_first_mode_coupling}
\leanentry{PaperPoschlCrossing}{physical_allowed_and_survival_crossings}
\leanentry{PoschlTeller}{action_exact}
\leanentry{PhysicalActionResult}{ground_twilight_actions}
\medskip\noindent\textit{Application D.}\par
\leanentry{FermiGas}{meanWellNumber_summable}
\leanentry{FermiGas}{modeVector_zero_extended}
\leanentry{FermiGas}{modeVector_inner}
\leanentry{FermiGas}{modeVector_ground}
\leanentry{FermiGas}{modeSource_analytic}
\leanentry{FermiGas}{modeSource_wronskian}
\leanentry{FermiGas}{modeSource_zero}
\leanentry{FermiGas}{modeSource_ratio}
\leanentry{FermiGas}{modeSource_first_energy}
\leanentry{FermiGas}{modeSource_zero_norm_le}
\leanentry{FermiGas}{modeSource_high}
\leanentry{FermiGas}{modeSource_strip_bound}
\leanentry{FermiGas}{fixed_scaled_majorant}
\leanentry{FermiGas}{fixed_mode_strong}
\leanentry{FermiGas}{weighted_fixed_height_wave}
\leanentry{FermiGas}{weighted_fixed_height}
\leanentry{FermiGas}{mode_evolution_eq_green}
\leanentry{FermiGas}{mode_unitary_contour}
\leanentry{FermiGas}{unitSource_path}
\leanentry{FermiGas}{mode_cut_compare}
\leanentry{FermiGas}{mode_bottom_bound}
\leanentry{FermiGas}{mode_horizontal_small}
\leanentry{FermiGas}{uniform_orbital_window}
\leanentry{FermiGas}{weighted_window_limit}
\leanentry{FermiGas}{weighted_window_estimate}
\leanentry{FermiGas}{weighted_window_wave}
\leanentry{FermiGas}{weighted_window_domain}
\leanentry{FermiGas}{weighted_model_lower}
\leanentry{FermiGas}{weighted_window_number_estimate}
\leanentry{FermiGas}{weighted_window_number}
\leanentry{FermiGas}{pole_summable}
\leanentry{FermiGas}{sourceIntensity_continuous}
\leanentry{FermiGas}{weighted_pole_square}
\leanentry{FermiGas}{weighted_pole_limit}
\leanentry{FermiGas}{weighted_tail}
\leanentry{FermiGas}{fifth_power_crossing}
\leanentry{FermiGas}{weighted_twilight}
\leanentry{FermiGas}{filled_factor}
\leanentry{FermiGas}{filled_window_wave}
\leanentry{FermiGas}{single_thresholdMass}
\leanentry{FermiGas}{two_thresholdMass}
\leanentry{FermiGas}{filled_box_twilight}
\leanentry{FermiGas}{fermiDirac_isOccupation}
\leanentry{FermiGas}{fermi_dirac_twilight}
\leanentry{FermiGas}{fermi_dirac_window_wave}
\leanentry{FermiGas}{fermi_dirac_window_number}
\endgroup
\end{document}